\documentclass[aps,prd,nofootinbib,floatfix,showpacs,notitlepage,eqsecnum,superscriptaddress,preprintnumbers,longbibliography]{revtex4-2}
\usepackage{graphicx,wrapfig,float,slashed,bbold,bm}
\usepackage{amsmath,amssymb,epsfig,graphicx}
\usepackage[dvipsnames]{xcolor}
\usepackage{epstopdf}
\usepackage{booktabs}
\usepackage{ragged2e}
\usepackage{mciteplus}
\usepackage[colorlinks=true,linkcolor=blue,urlcolor=blue,citecolor=blue]{hyperref}
\usepackage{cleveref}
\usepackage{simpler-wick}
\usepackage{tikz} 
\usetikzlibrary{shapes,arrows,positioning,automata,backgrounds,calc,er,patterns}
\usepackage{tikz-feynman}
\tikzfeynmanset{compat=1.1.0}

\usepackage{cancel}

\usepackage{makecell}
\usepackage{tikz}
\newcommand*\circled[1]{\tikz[baseline=(char.base)]{
            \node[shape=circle,draw,inner sep=1pt] (char) {#1};}}

\definecolor{maroon1}{rgb}{1.000,0.203,0.701}
\newcommand{\nc}{\newcommand}
\nc{\non}{\nonumber}
\nc{\hc}{\hbox {H.c.}}
\nc{\noi}{\noindent}
\nc{\barx}{\bar{x}}
\nc{\pbarn}{\;\hbox {pb}}
\nc{\fbarn}{\;\hbox {fb}}
\nc{\cone}{{\scriptsize \textcolor{orange}{\circled{1}}}}
\nc{\ctwo}{{\scriptsize \textcolor{orange}{\circled{2}}}}
\nc{\cthr}{{\scriptsize \textcolor{orange}{\circled{3}}}}

\nc{\hsp}{\hspace{0.5cm}}
\nc{\lsp}{\hspace{1cm}}
\nc{\Lsp}{\hspace{2cm}}
\nc{\LLsp}{\lsp\lsp}
\nc{\lra}{\longrightarrow}
\nc{\p}{\prime}
\nc{\sgn}{\text{sgn}}
\nc{\ph}{\varphi}
\nc{\op}{{\cal O}}
\nc{\tr}{\mathrm{tr}}
\nc{\eff}{\mathrm{eff}}
\nc{\sqM}{\sqrt{M}}
\nc{\NL}{\mathrm{NL}}
\nc{\moc}{\mathcal{M}} %Meson octet
\nc{\rd}[1]{\textcolor{red}{#1}}
\nc{\bl}[1]{\textcolor{blue}{#1}}

\nc{\ora}[1]{\overrightarrow{#1}}
\nc{\ola}[1]{\overleftarrow{#1}}
\nc{\olra}[1]{\overleftrightarrow{#1}}
\nc{\mb}[1]{\mathbf{#1}}

\nc{\pbar}{\bar{\psi}}
\newcommand{\Nc}{N_c}
\newcommand{\ub}{\bar u}
\newcommand{\db}{\bar d}
\newcommand{\Dub}{\Delta\bar u}
\newcommand{\Ddb}{\Delta\bar d}
\newcommand{\MeV}{\,\mathrm{MeV}}
\newcommand{\GeV}{\,\mathrm{GeV}}
\newcommand{\fm}{\,\mathrm{fm}}
\newcommand{\Elev}{E_{\rm lev}}
\newcommand{\Econt}{E_{\rm cont}}

\newcommand{\Tr}{{\rm Tr}}

\definecolor{lime}{HTML}{A6CE39}
\DeclareRobustCommand{\orcidicon}{%
	\begin{tikzpicture}
	\draw[lime, fill=lime] (0,0) 
	circle [radius=0.16] 
	node[white] {{\fontfamily{qag}\selectfont \tiny ID}};
	\draw[white, fill=white] (-0.0625,0.095) 
	circle [radius=0.007];
	\end{tikzpicture}
	\hspace{-2mm}
}

\foreach \x in {A, ..., Z}{%
	\expandafter\xdef\csname orcid\x\endcsname{\noexpand\href{https://orcid.org/\csname orcidauthor\x\endcsname}{\noexpand\orcidicon}}
}

\begin{document}

\preprint{INHA-NTG-13/2026}

\title{Unpolarized and polarized quark distributions of the nucleon \\
from the instanton vacuum in the large $\Nc$ limit}

\author{Hyeon-Dong Son\orcidA}
\email{hdson@inha.ac.kr}
\affiliation{Department of Physics,
 Inha University, Incheon 22212, Republic of Korea}
 \affiliation{Institute for Basic Science, Inha University, Incheon 22212, Republic of Korea}

\author{Hui-Jae Lee\orcidB}
\email{hjlee6674@inha.edu}
\affiliation{Department of Physics,
 Inha University, Incheon 22212, Republic of Korea}

\author{Hyun-Chul Kim\orcidC}
\email{hchkim@inha.ac.kr}
\affiliation{Department of Physics,
 Inha University, Incheon 22212, Republic of Korea}
\affiliation{Institute of Quantum Science, Inha University, Incheon 22212, Republic of Korea}
\affiliation{School of Physics, Korea Institute for Advanced Study (KIAS), Seoul 02455, Republic of Korea}

\date{\today}

\begin{abstract}
We investigate the isoscalar unpolarized and isovector polarized
twist-2 quark and antiquark distributions of the nucleon at a low
normalization point in the large $\Nc$ limit. The nucleon is described
as a bound state of $\Nc$ quarks in the pion mean field within the
effective chiral theory derived from the instanton vacuum. Since the
dynamical quark mass depends on the quark momentum in this theory, no
regularization is required. We develop a numerical method that
computes the contribution of the Dirac continuum as an integral over
the Euclidean frequency at a fixed plus component of the quark
momentum. This method requires neither an energy cutoff nor a smearing
in the quark momentum fraction $x$, in contrast to the sums over the
discrete quark levels in a finite box. The computed distributions
satisfy the baryon-number, momentum, and Bjorken sum rules, and the
positivity condition holds for $x>0.01$. We compare the results with
those of the chiral quark-soliton model, in which the dynamical quark
mass is constant and the Pauli--Villars regularization is employed.
The momentum-dependent dynamical quark mass suppresses the Dirac
continuum at small $x$. In the unpolarized quark distribution, the
Dirac continuum also decreases faster at large $x$ than in the chiral
quark-soliton model. The integral of the polarized antiquark
distribution, $\Delta\bar u-\Delta\bar d$, reaches only about half of
the value obtained in the chiral quark-soliton model.
\end{abstract}


\maketitle

% ===============================================
\section{Introduction}
\label{sec:intro}
The parton distribution functions (PDFs) describe how the momentum and
the spin of the nucleon are carried by its quarks and gluons in the
infinite-momentum frame. Through QCD factorization~\cite{Collins:1989gx}, they contribute to the cross sections of
inclusive hard processes with nucleons, from deep-inelastic scattering
and the Drell--Yan process to the production of $W$ bosons and jets at
hadron colliders. Since the PDFs do not depend on the
process, they can be determined by global analyses of the experimental
data on the inclusive processes to which they
contribute~\cite{Hou:2019efy, Bailey:2020ooq, NNPDF:2021njg,
  Borsa:2024mss, Cocuzza:2025qvf, Cruz-Martinez:2025ahf} (see also
the reviews~\cite{Gao:2017yyd, Ethier:2020way,
  Aidala:2012mv}). Perturbative QCD determines how the PDFs
evolve with the renormalization scale. Their form at a low
normalization point,
the initial condition of this evolution, contains the nonperturbative 
information on how the quarks in the nucleon are distributed in
longitudinal momentum. The valence quark and gluon distributions are
well constrained by the data at moderate values of the parton momentum
fraction $x$. Much less is known about the flavor asymmetry of the
sea, which was observed in the violation of the Gottfried sum
rule~\cite{NewMuon:1991hlj} and in the Drell--Yan measurements of 
$\bar d/\bar u$~\cite{NuSea:2001idv, SeaQuest:2021zxb}. The same holds
for the helicity distributions of the antiquarks~\cite{HERMES:2004zsh,
  COMPASS:2010hwr, STAR:2014afm, STAR:2018fty} and for the PDFs at
large and small $x$. 

Lattice QCD was long restricted to the lowest Mellin moments of the
PDFs~\cite{Lin:2017snn}, because the operators of the higher moments
mix with operators of lower dimension, whose coefficients diverge as
inverse powers of the lattice spacing. The gradient
flow~\cite{Narayanan:2006rf, Luscher:2010iy, Luscher:2013cpa} avoids
this mixing, so that moments of any order can be
computed~\cite{Shindler:2023xpd, Harlander:2025qsa}. It has been used
to obtain the ratios of the moments of the pion valence PDF up to
$\langle x^5\rangle$~\cite{Francis:2025rya, Francis:2025pgf} and the
gluon momentum fraction of the nucleon~\cite{Edwards:2026ixr}.
The dependence of the PDFs on $x$ can be accessed in the large-momentum effective theory
(LaMET)~\cite{Ji:2013dva, Ji:2014gla, Ji:2020ect} and in related
approaches~\cite{Radyushkin:2017cyf, Ma:2017pxb} (see the recent
reviews~\cite{Lin:2025hka, Zhao:2025oto, Constantinou:2026wii}). In
LaMET, quasi-distributions in a nucleon with a large momentum are
matched to the light-cone distributions. The isovector unpolarized,
helicity, and transversity distributions of the nucleon have been
computed at the physical pion mass on a single lattice
spacing~\cite{Gao:2022uhg, Gao:2023ktu, Gao:2026wlz, Gao:2026jkl}.
In these calculations the matching is performed at next-to-leading or
next-to-next-to-leading order, with the large logarithms resummed in
Refs.~\cite{Gao:2023ktu, Gao:2026wlz, Gao:2026jkl}. The transversity
has also been extrapolated to the continuum limit and to the physical
pion mass~\cite{LatticeParton:2022xsd}. The flavor decomposition of
the three distributions, including the disconnected contributions,
has been carried out in Ref.~\cite{Alexandrou:2021oih}. The same
approach yields the PDFs of the $\Delta$ baryon~\cite{Chai:2020nxw}
and the generalized parton distributions (GPDs) of the nucleon, at
zero~\cite{Lin:2020rxa, Bhattacharya:2022aob} and recently at nonzero
skewness~\cite{Holligan:2023jqh, Chu:2025kew}. The systematic
uncertainties, however, are substantial. The matching holds up to
corrections suppressed by inverse powers of the nucleon momentum.
Since these corrections grow at both small and large $x$, the
distributions obtained at the momenta reached so far are reliable
only at moderate $x$. The flavor decomposition and some of the GPD
calculations still use unphysical pion masses. Many quantities thus
remain difficult to access both in the global analyses and on the
lattice. Among them are the flavor and spin
structure of the antiquark distributions, the transversity and the
GPDs, and the distributions of baryons other than the
nucleon. Information on such quantities can be provided by a
description of baryons in which all these distributions follow from
the same dynamics and satisfy the sum rules of QCD.

Since the PDFs depend on the normalization point, their description
requires a theory in which such a scale appears naturally. The
effective chiral theory derived from the instanton vacuum of
QCD~\cite{Diakonov:1983hh, Diakonov:1985eg} is of this kind (see the
reviews~\cite{Schafer:1996wv, Diakonov:2002fq}). The instanton vacuum
is characterized by two parameters, the average size of the
instantons, $\rho$, and their average separation, $R$. They were first
estimated phenomenologically as $\rho\simeq 1/3\fm$ and
$R\simeq 1\fm$~\cite{Shuryak:1981ff}. A calculation based on the
Feynman variational principle then showed that an effective repulsion
between the instantons stabilizes the ensemble at $R/\rho\simeq 3$,
with $\rho$ and $R$ determined once $\Lambda_{\rm QCD}$ is
given~\cite{Diakonov:1983hh}. With these parameters the instanton
vacuum reproduces the phenomenological values of the gluon
condensate~\cite{Diakonov:1983hh} and of the quark
condensate~\cite{Diakonov:1985eg}, the basic properties of the
nonperturbative QCD vacuum.

The instanton vacuum also realizes the spontaneous breaking of chiral
symmetry~\cite{Diakonov:1985eg}. The quark zero modes of the
individual instantons are delocalized in the instanton medium, which
gives the quarks a dynamical mass. The pions then arise as the
pseudo-Nambu--Goldstone (pNG) bosons of the broken chiral symmetry and
interact with the dynamical quarks. The dynamical quark mass depends 
on the quark momentum $k$ and decreases as $(k\rho)^{-6}$ for
$k\gg\rho^{-1}$~\cite{Diakonov:1985eg}. It acts as a natural
ultraviolet regulator at the scale $\rho^{-1}$, which makes any
additional regularization unnecessary. The distributions computed in
the effective theory therefore refer to a normalization point of the
order of $\rho^{-1}\simeq 600\MeV$~\cite{Diakonov:1995qy,
  Diakonov:1996sr}, the scale set by the instanton vacuum. At
this normalization point the gluon distribution is
suppressed by the small packing fraction of the
instantons~\cite{Diakonov:1995qy, Diakonov:1996sr}, so that the
momentum of the nucleon is carried almost entirely by the quarks and
antiquarks. The quark and antiquark distributions can thus be computed
in this theory, with no parameters adjusted.

The instanton vacuum induces a nonlocal interaction among $2N_f$
quarks, where $N_f$ is the number of flavors~\cite{tHooft:1976snw,
  Diakonov:1985eg}. The dynamical quark mass at zero virtuality is not
a free parameter but follows from the gap equation of the instanton
vacuum~\cite{Diakonov:1985eg}. After bosonization the dynamical quarks
interact with the pNG boson fields~\cite{Diakonov:1985eg,
  Musakhanov:1998wp, Musakhanov:2002vu}. The integration over the
quark fields then yields the effective chiral action for these fields.
Witten showed that in the limit of a large number of colors, $\Nc$,
the mass of a baryon is proportional to $\Nc$, whereas the meson
fluctuations are suppressed by
$1/\Nc$~\cite{Witten:1979kh, Witten:1983tw, Witten:1983tx}. A baryon
can therefore be described as $\Nc$ quarks bound by the pion mean
field~\cite{Diakonov:1987ty}. The $\Nc$ quarks polarize the vacuum and
create this mean field, which in turn binds them self-consistently.
This description is known as the chiral quark-soliton model
($\chi$QSM)~\cite{Diakonov:1987ty} (see the
review~\cite{Christov:1995vm}). In this model the momentum dependence
of the dynamical quark mass was turned off for simplicity, which
requires a regularization of the quark loops.

It was shown in Refs.~\cite{Diakonov:1996sr, Diakonov:1997vc} that the
$\chi$QSM is suited for the calculation of the twist-2
PDFs at a low normalization point, because the quark and antiquark
distributions in this relativistic field-theoretic description of the
nucleon satisfy the sum rules and the positivity conditions. The isoscalar unpolarized distribution, 
$u(x)+d(x)$, and the isovector polarized one, 
$\Delta u(x)-\Delta d(x)$, appear in the leading order of the $1/\Nc$
expansion, whereas the isovector unpolarized and isoscalar polarized
distributions appear only in the next-to-leading order. The leading
distributions were computed in Refs.~\cite{Diakonov:1996sr,
  Diakonov:1997vc, Weiss:1997rt, Wakamatsu:1998rx}. Of the
distributions suppressed in $1/\Nc$, the isovector unpolarized one was
obtained in Ref.~\cite{Pobylitsa:1998tk} and the isoscalar polarized
one in Ref.~\cite{Goeke:2000wv}. The model was applied further to the
flavor asymmetry of the polarized antiquarks~\cite{Dressler:1998zi,
  Dressler:1999zg}, the transversity
distributions~\cite{Schweitzer:2001sr}, the twist-3 distribution 
$e(x)$~\cite{Schweitzer:2003uy}, the quark
quasi-distributions~\cite{Son:2019ghf, Son:2022qro}, and the
light-quark distributions in singly heavy
baryons~\cite{Son:2022aue}. For the
GPDs~\cite{Diehl:2003ny, Goeke:2001tz}, the
unpolarized~\cite{Petrov:1998kf, Ossmann:2004bp, Wakamatsu:2005vk,
  Minamiguchi:2026qcb} and helicity~\cite{Penttinen:1999th,
  Minamiguchi:2026bbs} ones were computed together with the
$D$-term~\cite{Polyakov:1999gs, Schweitzer:2002nm} and the
gravitational form factors of the nucleon and the 
hyperons~\cite{Goeke:2007fp, Won:2022cyy, Won:2023cyd, Won:2023ial, 
  Won:2023zmf}. The large $\Nc$ limit was also used to determine the
spin-flavor structure of the chiral-odd GPDs~\cite{Schweitzer:2016jmd,
  Kim:2024ibz, Kim:2025mol} and to relate the $N\to\Delta$ transition
GPDs to those of the nucleon~\cite{Frankfurt:1999xe,
  Kim:2024hhd}. Since the flavor asymmetry of the polarized
antiquarks, $\Delta\bar u-\Delta\bar d$, is part of a leading
distribution, the $\chi$QSM predicted that it is sizable and larger
than the unpolarized one~\cite{Diakonov:1996sr, Diakonov:1997vc,
  Dressler:1998zi, Dressler:1999zg}. The spin asymmetries of
$W$-boson production at RHIC later indicated $\Delta\bar u>\Delta\bar
d$ for $0.05<x<0.25$~\cite{STAR:2014afm, STAR:2018fty}. 

As mentioned previously, all these results were obtained with a
constant dynamical quark mass. In this case the distributions contain
an ultraviolet-divergent contribution from the Dirac continuum of
quark levels, whose regularization must preserve the completeness of
the quark states in the pion mean field~\cite{Diakonov:1997vc}. Since
this condition strongly restricts the choice of the scheme, the
Pauli--Villars subtraction has been used. However, the regularization
then determines the behavior of the distributions at small $x$.

The nucleon can be described without any regularization if the
dynamical quark mass has the momentum dependence derived from the
instanton vacuum, as was shown recently~\cite{Choi:2025xha,
  Lee:2026zgo}. Its electromagnetic form factors were computed in
Ref.~\cite{Lee:2026zgo}, whereas its PDFs have not yet been computed
self-consistently. Since the distributions fix the plus component of
the quark momentum, $k^+=k^0+k^3$, they were computed in the
$\chi$QSM as sums over the stationary quark levels in a box, with the
energy of each level in place of $k^0$~\cite{Diakonov:1997vc}. When
the mass is a function of the four-momentum, the quark Hamiltonian
depends on the energy and has no single set of stationary levels, so
that this method cannot be applied.

In the present work we propose a method of computation that does not
rely on stationary levels and can therefore be used with the
momentum-dependent dynamical quark mass. We then compute the leading
distributions in the $1/\Nc$ expansion, namely the isoscalar
unpolarized and the isovector polarized quark and antiquark
distributions. The contribution of the bound-state level of the $\Nc$
quarks is finite and is therefore not regularized in the $\chi$QSM.
In addition, the momentum-dependent mass is derived in Euclidean
space and is not defined at the time-like momenta required for this
level. No method is available yet to determine the level with this
mass. We therefore compute it with a constant mass, as in
Ref.~\cite{Lee:2026zgo}, and take the momentum dependence into
account in the Dirac continuum. The same distributions are also
evaluated in the $\chi$QSM with the Pauli--Villars regularization.
The comparison shows how the momentum dependence of the mass changes
the contribution of the continuum. The aim of the paper is threefold.

First, we derive the expressions for the distribution functions in
this theory. Since the interaction is nonlocal, the vector and
axial-vector currents contain terms in addition to the local quark
bilinears. The conserved vector current is obtained by gauging the
effective chiral action~\cite{Musakhanov:2002xa, Kim:2004hd}. It
gives the correct baryon number of the nucleon~\cite{Choi:2025xha}
and was used to compute its electromagnetic form
factors~\cite{Lee:2026zgo}. We obtain the operators of the
unpolarized and polarized distributions in the same way and show that
the baryon-number, momentum, and Bjorken sum rules are then
fulfilled.

Second, we develop the numerical method. The contribution of the
Dirac continuum is computed as the integral of the quark propagator
in the pion mean field over the Euclidean frequency at fixed $k^+$.
The distributions are thus obtained at each value of $x$, whereas the
sums over the levels in a box require a smearing in $x$ and an energy
cutoff~\cite{Diakonov:1997vc}. For a constant mass we compare the two
methods in Section~\ref{sec:comparison}. The present method applies
in the same form to the distributions suppressed in $1/\Nc$ and to
the GPDs, which will be discussed elsewhere.

Third, we report the results for the distributions in the chiral
limit. At small $x$ the quark virtualities grow as $1/x$, as shown in
Section~\ref{sec:results}. Since the momentum-dependent mass
decreases at large virtualities, the contribution of the Dirac
continuum is suppressed there, whereas with the Pauli--Villars
subtraction it remains sizable at $x\to 0$ and is determined by the
regularization. The present effective chiral theory, however, is not
expected to be accurate at virtualities well above $\rho^{-2}$, and
it contains no explicit gluons, whose contribution becomes important
at small $x$~\cite{Kuraev:1977fs, Balitsky:1978ic, Gribov:1983ivg,
  H1:1993jmo, ZEUS:1993ppj, Hou:2019efy, Bailey:2020ooq,
  NNPDF:2021njg}. It therefore applies only at intermediate and large
$x$. In this range the ratio of the polarized to the unpolarized
antiquark distribution stays close to $1/3$, the bound of the large
$\Nc$ limit. With the Pauli--Villars subtraction it exceeds unity at
large $x$, which violates positivity. The integral of
$\Delta\bar u-\Delta\bar d$ over $x$ is about half of that obtained
with a constant mass. For $x<0.009$, outside the range of the theory,
the antiquark distribution $\bar u+\bar d$ is negative, since the
contribution of the bound-state level is not compensated by that of
the continuum.

The paper is organized as follows. In Section~\ref{sec:model}, we
recall the effective chiral theory derived from the instanton vacuum
and the description of the nucleon by the pion mean field. In
Section~\ref{sec:dist}, we derive the expressions for the quark and
antiquark distribution functions and show that they satisfy the sum
rules. The numerical method is explained in
Section~\ref{sec:method}, and the results are discussed in
Section~\ref{sec:results}. Section~\ref{sec:summary} contains the
summary and conclusions. The main part of the contribution of the
Dirac continuum is given explicitly in Appendix~\ref{app:second}.

\section{Effective chiral theory from the QCD instanton vacuum}
\label{sec:model}

We start from the effective low-energy QCD partition function in
Euclidean space, obtained after bosonization of the $2N_f$-quark
interactions induced by the instantons~\cite{Diakonov:1985eg,
  Diakonov:2002fq, Musakhanov:1998wp, Musakhanov:2002vu}:
\begin{align}
\mathcal{Z}_{\rm eff} =& \int\!\mathcal{D}\pi^a \! \int \! \mathcal{D}
                         \psi^\dagger\mathcal{D}\psi\;
\exp\left[\int\! d^4x\left\{ \psi_f^\dagger(x)
                         \,(i\slashed{\partial})\, \psi^f(x) +
                         i\,\psi_f^\dagger(x)\, m\,\psi^f(x)
\right.\right. \nonumber\\
&\left.\left. +\; iM\!\int\!\frac{d^4k\,d^4l}{(2\pi)^8} \;
                             e^{i(k-l)\cdot x}\, F(k)F(l)\,
\psi_f^\dagger(k)\left(U^f_g(x) P_L + U^{\dagger f}_g(x) P_R \right)
                             \psi^g(l) \right\}\right] ,
\label{eq:Zeff}
\end{align}
where $\pi^a$ denote the pNG boson fields, $\psi_f(x)$ is the quark
field with flavor $f$, and $m$ is the current quark mass. We assume
isospin symmetry, $m_{\rm u}=m_{\rm d}=m$. The chiral field is defined
as $U(x)=\exp[i\pi^a(x)\tau^a]$ with $a=1,2,3$, and
$P_L=(1-\gamma_5)/2$ and $P_R=(1+\gamma_5)/2$ are the left- and
right-handed chirality projection operators. The combination of $U$
and $U^\dagger$ in Eq.~\eqref{eq:Zeff} can be written in the compact
form
\begin{align}
U^{\gamma_5}(x) = U(x)P_L+U^\dagger(x)P_R =
  \exp\left[-i\gamma_5\,\pi^a(x)\tau^a\right] . 
\label{eq:Ugamma5}
\end{align}

The quark form factor $F(k)$ arises from the Fourier transform of the
fermionic zero mode in the instanton background
field~\cite{tHooft:1976snw, Diakonov:1985eg},
\begin{align}
F(k) = -z\,\frac{d}{dz}\Big[I_0(z)K_0(z)-I_1(z)K_1(z)\Big]\bigg|_{z=k\rho/2} ,
\label{eq:formfactor}
\end{align}
where $I_n(z)$ and $K_n(z)$ denote the modified Bessel functions of
the first and second kinds, and $\rho$ is the average size of the
instantons. The argument of the form factor is the Euclidean
four-momentum of the quark, $k^2=\bm{k}^2+k_4^2$. The form factor is
normalized to $F(0)=1$ and behaves as $F(k)\to 6/(k\rho)^3$ for
$k\rho\gg 1$. The dynamical quark mass, $M(k)=MF^2(k)$, thus depends
on the momentum and decreases as $(k\rho)^{-6}$ at large $k$. Its
value at zero virtuality, $M$, is not a free parameter but follows
from the saddle-point equation, which for a finite current quark mass
reads~\cite{Diakonov:1985eg, Musakhanov:2001pc, Musakhanov:2002vu}
\begin{align}
4\Nc\int\!\frac{d^4k}{(2\pi)^4}\,\frac{MF^2(k)\, [m+MF^2(k)]}{k^2 +
  [m+MF^2(k)]^2} = \frac{N}{V} = R^{-4} , 
\label{eq:gap}
\end{align}
where $N/V$ is the density of the instantons and $R$ their average
separation. We use $\rho=1/3\fm$ and $R=0.979\fm$, i.e.,
$N/V=(202\MeV)^4$. All results are presented in the chiral limit,
$m=0$, where Eq.~\eqref{eq:gap} reduces to the gap equation of
Ref.~\cite{Choi:2025xha} and gives $M=359\MeV$.

Integrating over the quark fields, we obtain the effective partition
function
\begin{align}
\mathcal{Z}_{\rm eff} = \int\!\mathcal{D}\pi^a \;\mathrm{Det} \left[
  i\slashed{\partial}+im + iM\,\overleftarrow{F}(i\partial)\,
  U^{\gamma_5}\, \overrightarrow{F}(i\partial)\right] .
\end{align}
The determinant defines the nonlocal effective chiral action for the
pNG boson fields as 
\begin{align}
S_{\rm eff}[U] = -\Nc\,\Tr\log D[U] ,
\label{eq:action}
\end{align}
where the Dirac operator $D[U]$ is given by
\begin{align}
D[U] = i\slashed{\partial}+im+iM\, \overleftarrow{F}(i\partial) \,
  U^{\gamma_5}\, \overrightarrow{F}(i\partial)
= i\gamma_4\left(\partial_4+H\right),
\label{eq:dirac}
\end{align}
with the single-particle Dirac Hamiltonian
\begin{equation}
	\hspace{2em}
H = \gamma_4\gamma_k\partial_k+ \gamma_4 m + M\, \overleftarrow{F}\,
\gamma_4U^{\gamma_5}\, \overrightarrow{F}.
\end{equation}
A static pion field does not change the Euclidean frequency $\omega$
of the quark. The form factors are then given by
$F(\sqrt{\bm{p}^2+\omega^2})$ with the momentum operator
$\bm{p}=-i\nabla$, so that the Hamiltonian depends on $\omega$. It
reads
\begin{align}
H(\omega) = \gamma^0\bm{\gamma}\cdot\bm{p} + \gamma^0 m + M\,F\,
  \gamma^0U^{\gamma_5}F ,
\label{eq:hamiltonian}
\end{align}
where $\gamma^0=\gamma_4$ and $\gamma^k=i\gamma_k$. The real energy is 
$E=i\omega$. Where it is needed, we write $H(E)$ for the
Hamiltonian~\eqref{eq:hamiltonian} at $\omega=-iE$, in which the form
factors depend on $k^2=\bm{p}^2-E^2$. In what follows $k^2$ always
denotes this virtuality, which is positive for space-like momenta.

The form factors in Eq.~\eqref{eq:Zeff} cause the coupling of the pNG
boson fields to the quarks to decrease rapidly once the quark momenta
exceed $\rho^{-1}\simeq 600\MeV$. The momentum-dependent dynamical
quark mass thus acts as a regulator, and no additional regularization
is required~\cite{Choi:2025xha, Lee:2026zgo}. The theory is not
expected to be accurate for quark momenta well above $\rho^{-1}$, and
the matrix elements computed in it refer to a normalization point of
this order~\cite{Diakonov:1995qy, Diakonov:1996sr}.

In the large $\Nc$ limit the meson fluctuations are suppressed by
$1/\Nc$, so that the integral over the pNG boson fields can be
evaluated in the saddle-point approximation~\cite{Witten:1979kh,
  Witten:1983tw, Witten:1983tx}. The saddle point, i.e., the solution
of the classical equation of motion, is the pion mean field. The
nucleon then consists of $\Nc$ quarks bound self-consistently by this
field~\cite{Diakonov:1987ty, Christov:1995vm, Diakonov:1997sj}. The
nucleon mass follows from the correlation function of the nucleon
currents at large Euclidean time $\mathcal{T}$~\cite{Choi:2025xha},
\begin{align}
\Pi_N(\mathcal{T}) = \langle 0|J_N(\bm{0},\mathcal{T}/2) \,J_N^\dagger
  (\bm{0},-\mathcal{T}/2)|0\rangle
= \frac{1}{\mathcal{Z}_{\rm eff}}\int\!\mathcal{D}U\;e^{-S_{\rm eff}[U]}\;
\Gamma^{\{f\}}\Gamma^{\{g\}*}\prod_{i=1}^{\Nc} G_{f_ig_i}(\bm{0},
  \mathcal{T}/2| \bm{0},-\mathcal{T}/2) ,
\label{eq:corr}
\end{align}
where $J_N$ is the Ioffe-type current made of $\Nc$ quark fields with
the spin and isospin of the nucleon~\cite{Diakonov:1987ty}, the
matrices $\Gamma^{\{f\}}$ carry these quantum numbers, and $G_{fg}$
denotes the quark propagator in the field $U$. At the saddle point it
becomes the propagator in the background pion mean
field~\cite{Choi:2025xha},
\begin{align}
G_{fg}(\bm{0},\mathcal{T}/2|\bm{0},-\mathcal{T}/2) =
\langle\bm{0},\mathcal{T}/2,f|\,D[U]^{-1}i\gamma_4\,|\bm{0}, -
  \mathcal{T}/2, g\rangle
= \int_{-\infty}^{\infty}\!\frac{d\omega}{2\pi}\left\langle \bm{0},
  f\left| \frac{1}{-i\omega+H(\omega)}\right|\bm{0},g\right\rangle
e^{-i\omega\mathcal{T}} ,
\label{eq:propagator}
\end{align}
where the second equality holds since the pion mean field is static
and $\partial_4+H$ is therefore diagonal in the Euclidean frequency
$\omega$. At each frequency the Hamiltonian is diagonalized as
$H(\omega)|n_\omega\rangle=E_n(\omega)|n_\omega\rangle$, so that its
eigenvalues are functions of $\omega$.

The hedgehog ansatz~\cite{Diakonov:1987ty} is employed for the pion
mean field, $\bm{\pi}(\bm{r})=\hat{\bm{n}}\,P(r)$ with
$\hat{\bm{n}}=\bm{r}/r$, i.e.,
\begin{align}
U(\bm{r}) = \exp\left[i(\bm{\tau}\cdot\hat{\bm{n}})P(r)\right] = \cos
  P(r)+i(\bm{\tau}\cdot\hat{\bm{n}})\sin P(r) , 
\label{eq:hedgehog}
\end{align}
where the profile function satisfies $P(0)=\pi$ and $P(r)\to 0$ for
$r\to\infty$. The Hamiltonian then commutes neither with the isospin
$\bm{T}$ nor with the angular momentum $\bm{J}$ of the quark, but with
the grand spin $\bm{K}=\bm{J}+\bm{T}$ and with the parity. The $\Nc$
quarks occupy a discrete bound-state level in the sector $K^P=0^+$,
and the pion mean field distorts the upper and lower Dirac continua.

The bound-state level is a pole of the
propagator~\eqref{eq:propagator} at $\omega=-i\Elev$, i.e., at the
real energy $E=\Elev$. Its contribution is finite and requires no
regularization~\cite{Lee:2026zgo}, which is why the level is not
regularized in the $\chi$QSM either. The momentum-dependent dynamical
quark mass can be used for the level only if the form
factor~\eqref{eq:formfactor} is continued analytically from Euclidean
to Minkowski space. No method for this continuation is available yet,
since the form factor has a branch point at $k^2=0$. We therefore
follow Ref.~\cite{Lee:2026zgo} and compute the level with a constant
mass, i.e., with $F\equiv 1$ in Eq.~\eqref{eq:hamiltonian},
\begin{align}
H_{\rm lev}\,|{\rm lev}\rangle = \Elev\,|{\rm lev}\rangle,
\label{eq:level}
\end{align}
with
\begin{align}
H_{\rm lev} = \gamma^0\bm{\gamma}\cdot\bm{p} + \gamma^0 m +
  M\,\gamma^0\,U^{\gamma_5}. 
\end{align}
The momentum dependence of the mass is taken into account in the Dirac
continuum. The results of the present theory are labeled IV (instanton
vacuum) in the figures and tables.

Since $H_{\rm lev}$ does not depend on the energy, the $\Nc$ quark
propagators in Eq.~\eqref{eq:corr} have the usual spectral
representation~\cite{Diakonov:1987ty, Christov:1995vm}. The level is
an eigenstate of a Hermitian Hamiltonian, normalized to unity, and for
$\mathcal{T}\to\infty$ the product of the $\Nc$ propagators behaves as
$[\psi_{\rm lev}(\bm{0})\psi^\dagger_{\rm
  lev}(\bm{0})]^{\Nc}\,e^{-\Nc\Elev\mathcal{T}}$, 
where $\psi_{\rm lev}(\bm{0})=\langle\bm{0}|{\rm lev}\rangle$. The
effective action~\eqref{eq:action} of a static pion field is
proportional to the Euclidean time,
$S_{\rm eff}[U]-S_{\rm eff}[1]=\Econt\,\mathcal{T}$, where $\Econt$ is
the energy of the Dirac continuum. The correlation
function~\eqref{eq:corr} therefore decreases as
$e^{-M_{\rm cl}\mathcal{T}}$ for $\mathcal{T}\to\infty$, with the
classical mass~\cite{Diakonov:1987ty, Christov:1995vm,
  Choi:2025xha} 
\begin{align}
M_{\rm cl} = \Nc\, \Elev + \Econt , \hspace{2em}
\Econt = \frac{\Nc}{\pi}\int_0^\infty\! d\omega \sum_n
\left[ \frac{\omega^2 + \omega\,E_n\,\partial_\omega E_n}{\omega^2 + E_n^2} - (U\to 1) \right] ,
\label{eq:mass}
\end{align}
where $E_n(\omega)$ are the eigenvalues of $H(\omega)$. In the present
theory $\Econt$ is finite without regularization. We identify the
nucleon mass with the minimum of the classical one,
$M_N=\min_{P}M_{\rm cl}$, which determines the profile function $P(r)$ 
of the pion mean field.

We are now in a position to compute the self-consistent profile
function. The minimum of $M_{\rm cl}$ is given by the classical
equation of motion, $\delta M_{\rm cl}/\delta P(r)=0$, which relates
the profile function to the scalar and pseudoscalar densities of the
quarks in the bound-state level and in the Dirac
continuum~\cite{Diakonov:1987ty, Christov:1995vm, Choi:2025xha}. These
densities are computed with the Hamiltonians $H_{\rm lev}$ and
$H(\omega)$, which themselves contain the profile function. The
equation is therefore solved by iteration. Starting from a trial
profile function, we diagonalize $H_{\rm lev}$ and $H(\omega)$,
compute the densities, and obtain a new profile function from the
equation of motion. This procedure is repeated until $M_{\rm cl}$
reaches its minimum. It is the Hartree approximation, which is
justified in the large $\Nc$ limit~\cite{Witten:1979kh}. The
single-particle Dirac equations are solved in the basis of Kahana and
Ripka~\cite{Kahana:1984be}, which consists of the eigenstates of the
free Hamiltonian in a spherical box. In this basis $H(\omega)$ is a
finite matrix in each sector of the grand spin. We use a box of radius
$D=11\fm$ and, in the present theory, the basis states with momenta up
to $3\GeV$.

For comparison, we use the $\chi$QSM, which is obtained when the
momentum dependence of the dynamical quark mass is turned
off~\cite{Diakonov:1987ty, Christov:1995vm}. Its quark loops 
are ultraviolet divergent and are regularized by the Pauli--Villars
method with a single subtraction~\cite{Diakonov:1996sr,
  Diakonov:1997vc, Weiss:1997rt}. We take $M=350\MeV$ and the regulator
mass $M_{\rm PV}=\sqrt{2.52}\,M=556\MeV$, which corresponds to the
pion decay constant $F_\pi=92.8\MeV$. Note that in the present theory
$F_\pi$ is not a parameter but is computed from the effective chiral  
action~\eqref{eq:action}, which gives $92.9\MeV$. The classical mass
of the $\chi$QSM converges only slowly, like the inverse of the
momentum cutoff of the basis. We therefore extrapolate it to an
infinite cutoff by a quadratic function of the inverse cutoff, which
is fixed by the bases with momenta up to $6$, $8$, and $10\GeV$, and
solve the equation of motion for the extrapolated mass. Other forms of
the extrapolation change $M_N$ by less than $0.5\MeV$. The
distributions of the $\chi$QSM are given below as functions of
$x=k^+/M_N$ with this value of $M_N$.

\begin{figure}[htp]
\centering
\includegraphics[width=8.cm]{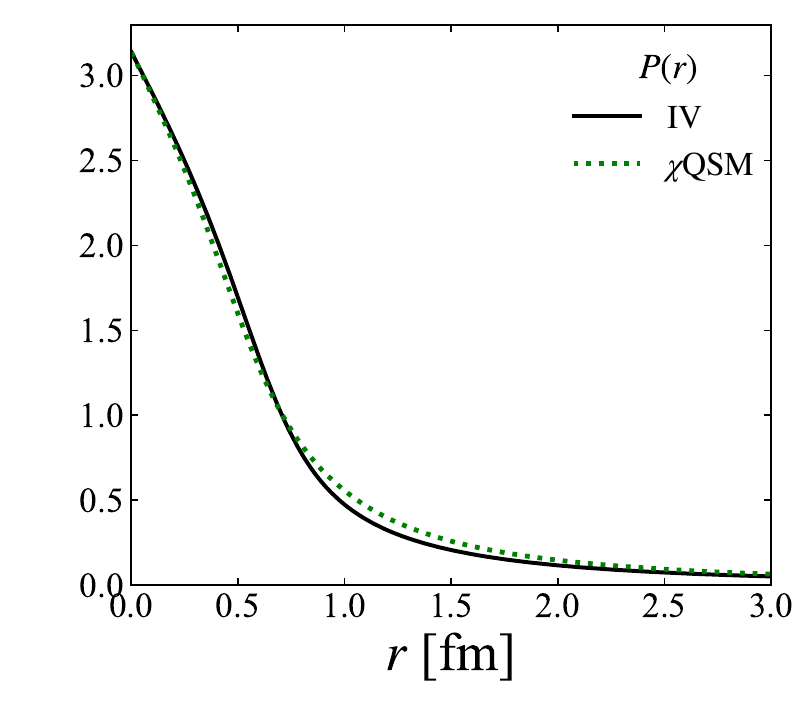}
\caption{Self-consistent profile functions of the pion mean field in
  the chiral limit: IV (solid curve) and $\chi$QSM (dotted curve).}
\label{fig:profile}
\end{figure}

The profile function falls off at large distances as
$P(r)\to A/r^2$, since the pion is massless in the chiral limit. The
constant $A$ is related to the isovector axial coupling constant by
the Goldberger--Treiman relation, Eq.~\eqref{eq:gt}. The finite box
distorts this behavior near its boundary. We therefore read off $A$
from the self-consistent profile function at $r=4$--$9\fm$ and obtain
$A=0.470\fm^2$ in the present theory and $0.593\fm^2$ in the
$\chi$QSM. We replace the profile function beyond $r\simeq6\fm$ by
$A/r^2$ in the computation of the distributions. This replacement
changes them only at $|x|<0.03$, where the pion field at large
distances contributes, by up to $7\,\%$ of their maxima near $x=0$.
The same profile function is used for the sum rules of
Section~\ref{sec:results}. Since the tail carries only a negligible
part of the energy of the pion mean field, the nucleon mass and the
momentum sum rule are hardly affected by this replacement. The
distributions at small $x$, in contrast, receive contributions from
the pion mean field at small momenta and thus depend on its behavior
at large distances. The value of $A$ is tested independently by the
Goldberger--Treiman relation, as will be shown in
Section~\ref{sec:results}.
The parameters and the resulting properties of the nucleon are
collected in Table~\ref{tab:meanfield}, and the profile functions are
shown in Fig.~\ref{fig:profile}. The present theory gives
$\Elev=152\MeV$ and $M_N=992\MeV$.

\begin{table}[htp]
\caption{Parameters of the present theory (IV) and of the $\chi$QSM,
  together with the resulting properties of the nucleon in the chiral
  limit. All quantities except $\rho$ and $R$ are given in MeV.}
\label{tab:meanfield}
\centering
\renewcommand{\arraystretch}{1.2}\setlength{\tabcolsep}{7pt}
\begin{tabular}{lcccccccc}
\hline\hline
 & $\rho$ [fm] & $R$ [fm] & $M$ & $M_{\rm PV}$ & $F_\pi$ & $\Elev$ & $\Econt$ & $M_N$ \\
\hline
IV  & $1/3$ & $0.979$ & $359$ & -- & $92.9$ & $152.4$ & $534.9$ & $992.1$ \\
$\chi$QSM  & --     & --      & $350$ & $556$ & $92.8$ & $156.0$ & $621.6$ & $1089.6$ \\
\hline\hline
\end{tabular}
\end{table}

\section{Quark distribution functions in the large $\Nc$ limit}
\label{sec:dist} 

In this section, we derive the expressions for the quark and antiquark
distribution functions in the present theory. We first recall the
definition of the twist-2 distributions, their properties in the large
$\Nc$ limit, and their representation in the $\chi$QSM as sums over
the stationary quark levels. The momentum dependence of the dynamical
quark mass changes this representation. The Hamiltonian depends on the
energy, so that the Dirac continuum is given by an integral of the
quark propagator over the Euclidean frequency, whereas the bound-state
level contributes by its matrix element. In addition, the Ward
identities of the effective chiral theory from the instanton
vacuum~\cite{Musakhanov:2002xa, Kim:2004hd} require terms with the
derivative of the form factor in the operators of the
distributions. We then show that the baryon-number, momentum, and
Bjorken sum rules are fulfilled. 

\subsection{Quark and antiquark distribution functions}
\label{sec:distdef}

The twist-2 quark distributions are defined as the matrix elements of
quark bilinears separated by a light-like
distance~\cite{Collins:1981uw, Jaffe:1983hp},
\begin{align}
q_f(x) &= \int_{-\infty}^{\infty}\!\frac{d\lambda}{4\pi}\;e^{i\lambda x}\,
\langle P,S|\,\bar\psi_f(0)\,\slashed{n}\,\psi_f(\lambda n)\,|P,S\rangle ,
\label{eq:def_unpol} \\
\Delta q_f(x) &= \int_{-\infty}^{\infty}\!\frac{d\lambda}{4\pi}\;e^{i\lambda x}\,
\langle P,S|\,\bar\psi_f(0)\,\slashed{n}\gamma_5\,\psi_f(\lambda n)\,|P,S\rangle ,
\label{eq:def_pol}
\end{align}
for the unpolarized and the longitudinally polarized distributions of
quarks of flavor $f$, respectively. Here $n$ is a light-like vector,
$n^2=0$, normalized by $n\cdot P=1$, and
$\slashed{n}=n_\mu\gamma^\mu$. The nucleon state $|P,S\rangle$ with
the momentum $P$ and the spin $S$ is normalized covariantly as
$\langle P',S'|P,S\rangle=2P^0(2\pi)^3\delta^{(3)}(\bm{P}'-\bm{P})\,\delta_{S'S}$.
We choose the light-cone gauge, $n\cdot A=0$, in which the gauge link
between the quark fields reduces to unity. In QCD the functions are
nonzero only for $-1<x<1$. At positive $x$ these functions are the
distributions of quarks, whereas at negative $x$ they give the
distributions of antiquarks,
\begin{align}
\bar q_f(x) = -\,q_f(-x) , \hspace{2em}
\Delta\bar q_f(x) = \Delta q_f(-x) , \hspace{2em} x>0 .
\label{eq:antiquarks}
\end{align}
The unpolarized distribution thus changes its sign, whereas the
polarized one does not. We take the rest frame of the nucleon with its
spin along the third axis, in which $n=(1,0,0,-1)/M_N$. The operators
in Eqs.~\eqref{eq:def_unpol} and \eqref{eq:def_pol} then select quarks
with the plus component of the momentum $k^+=k^0+k^3=xM_N$.

The distributions are computed in the rest frame with the Hamiltonians
$H(\omega)$ and $H_{\rm lev}$ of Eqs.~\eqref{eq:hamiltonian} and
\eqref{eq:level}. The plus component $k^+$ is then merely a
combination of the components of the quark momentum, and neither
light-front quantization nor a boost to the infinite-momentum frame is
involved. The definitions in Eqs.~\eqref{eq:def_unpol} and
\eqref{eq:def_pol} are nevertheless equivalent to those of the
distributions as the numbers of partons that carry the fraction $x$ of
the nucleon momentum in the infinite-momentum frame, as was shown
explicitly in the large $\Nc$ limit~\cite{Diakonov:1997vc}.

The distributions depend on $x$ through $k^+=xM_N$. The quark momenta
in the pion mean field are of order $\Nc^0$, whereas the nucleon mass
is of order $\Nc$, so that the distributions are functions of $\Nc x$
and are sizable only at $x\sim 1/\Nc$. At fixed $\Nc x$ the isoscalar
and isovector combinations of the unpolarized and polarized
distributions scale as~\cite{Diakonov:1996sr, Diakonov:1997vc}
\begin{align}
u(x)+d(x),\;\; \Delta u(x)-\Delta d(x) &\sim \Nc^2 ,
\nonumber \\
u(x)-d(x),\;\; \Delta u(x)+\Delta d(x) &\sim \Nc .
\end{align}
The isoscalar unpolarized and isovector polarized distributions in the
first line are the leading ones. Those in the second line are
suppressed by $1/\Nc$, since they appear only when the rotation of the
pion mean field is taken into account. They are not considered in this
paper. The restriction to $|x|<1$, which holds in QCD, does not apply
at leading order in $1/\Nc$, where the recoil of the nucleon is
neglected. The integrals over $x$ in the sum rules therefore extend
from $-\infty$ to $\infty$.

In the large $\Nc$ limit, the quark propagator in the pion mean field
yields the nucleon matrix element of the time-ordered product of two
quark fields~\cite{Diakonov:1997vc}. Since the distributions are
matrix elements of quark bilinears, they become traces of this
propagator with the Dirac and isospin matrices of the operators in
Eqs.~\eqref{eq:def_unpol} and \eqref{eq:def_pol}. In the $\chi$QSM,
the Hamiltonian does not depend on the energy, so that the propagator
can be written in terms of its eigenstates $|n\rangle$ with the
energies $E_n$, the stationary quark levels. The distributions then
become sums over the occupied levels~\cite{Diakonov:1996sr,
  Diakonov:1997vc}, 
\begin{align}
u(x)+d(x) &= \Nc M_N \sum_{n\,{\rm occ.}} 
\langle n|\,(1+\gamma^0\gamma^3)\, \delta(E_n+p^3-xM_N)\,|n\rangle , 
\label{eq:local_unpol} \\
\Delta u(x)-\Delta d(x) &= -\frac{1}{3}\,\Nc M_N \sum_{n\,{\rm occ.}}
\langle n|\,\tau^3(1+\gamma^0\gamma^3)\gamma_5\,
                          \delta(E_n+p^3-xM_N)\,|n\rangle , 
\label{eq:local}
\end{align}
where the contribution of the vacuum ($U\to 1$) is subtracted. The
delta function fixes the plus component of the quark momentum,
$k^+=E_n+p^3$, at $xM_N$. The completeness of the quark states allows
one to replace the sums over the occupied levels by minus the sums
over the non-occupied ones, provided that the regularization preserves
it, as the Pauli--Villars subtraction does~\cite{Diakonov:1997vc}.

In the effective chiral theory from the instanton vacuum, the
Hamiltonian of the Dirac continuum depends on the energy. Its
eigenstates change with the energy, so that the propagator,
$[E-H(E)]^{-1}$, cannot be written in terms of one set of stationary
levels. The
contribution of the Dirac continuum is therefore obtained from the 
trace of the propagator itself, integrated over the Euclidean
frequency. The bound-state level, in contrast, is an eigenstate of the
energy-independent Hamiltonian $H_{\rm lev}$ in Eq.~\eqref{eq:level}
and thus contributes a matrix element as in the $\chi$QSM. Both
distributions then have the form
\begin{align}
f(x) = \mathcal{N}\,\langle{\rm lev}|\,\Gamma^{(0)}(x)\,|{\rm lev}\rangle
\;+\; \mathcal{N}\!\int_{-\infty}^{\infty}\!\frac{d\omega}{2\pi}\;
\left[ \Tr\left\{ \Gamma(x)\,G(i\omega)\right\} - (U\to 1)\right] ,
\label{eq:levelcont}
\end{align}
where $f(x)$ denotes $u(x)+d(x)$ or $\Delta u(x)-\Delta d(x)$ with
$\mathcal{N}=\Nc M_N$ or $\mathcal{N}=-\Nc M_N/3$, respectively.
We call the operator in the matrix elements of
Eqs.~\eqref{eq:local_unpol} and \eqref{eq:local} the local vertex,
$\Gamma^{(0)}(x)$. The second term contains the quark propagator in
the pion mean field, $G(i\omega)=[i\omega-H(\omega)]^{-1}$. Its vertex
$\Gamma(x)$ differs from the local one by terms with the derivative of
the form factor, which are given in Eqs.~\eqref{eq:vertexV} and
\eqref{eq:vertexA}. Since these terms contain the pion field,
$(U\to 1)$ denotes the same trace with $U=1$ in the vertex and with
the vacuum propagator $G_0$ in place of $G$.

Equation~\eqref{eq:levelcont} coincides with the expressions of the
$\chi$QSM, Eqs.~\eqref{eq:local_unpol} and \eqref{eq:local}, when the
momentum dependence of the dynamical quark mass is turned off, i.e.,
for $F\equiv 1$. The vertex $\Gamma(x)$ is then the local one, since
the derivative of the form factor vanishes. The Hamiltonian
$H(\omega)$ becomes $H_{\rm lev}$, which does not depend on the
energy, so that the propagator has poles at the energies of the
stationary levels. The integral over the frequency at fixed $k^+$
(Section~\ref{sec:method}) can therefore be done by closing the
contour around these poles. Since the energy of the bound-state level
is positive, this level counts as non-occupied. The integral thus
becomes the average of the sum over the occupied levels and minus the
sum over the non-occupied ones. Together with the matrix element of
the level, it equals Eqs.~\eqref{eq:local_unpol} and \eqref{eq:local}
by the completeness of the states.

The momentum dependence of the dynamical quark mass changes the
vertices as well as the propagator. The coupling of the quarks to the
pion field in Eq.~\eqref{eq:Zeff} is nonlocal because of the form
factors. The bilinears $\bar\psi\slashed{n}\psi$ and
$\bar\psi\slashed{n}\gamma_5\tau^3\psi$ are therefore not the
conserved vector current and the partially conserved axial-vector
current. The vertices of these currents are obtained from the
derivative of the inverse propagator with respect to the quark
momentum at fixed $k^+$, with $\gamma_5\tau^3$ inserted for the
axial-vector current. The form factors depend on $k^2=\bm{p}^2-E^2$,
so that their derivatives add terms proportional to $F'=dF/dk^2$ to
the local vertex. We thus obtain the following expressions for the
vertices of the unpolarized and polarized distributions, respectively:
\begin{align}
\Gamma(x) &= (1+\gamma^0\gamma^3)\,\delta(k^+-xM_N) 
+ 2M\left[ \delta(k^+-xM_N)\,k^+F'\,\gamma^0U^{\gamma_5}F
+ F\,\gamma^0U^{\gamma_5}\,F'k^+\,\delta(k^+-xM_N)\right] ,
\label{eq:vertexV} \\
\Gamma_5(x) &= \tau^3(1+\gamma^0\gamma^3) \gamma_5\, \delta(k^+-xM_N)  
              \nonumber \\ 
&\quad + 2M\left[ \delta(k^+-xM_N)\,k^+F'\, \gamma_5 \tau^3
                              \gamma^0U^{\gamma_5}F 
+ F\,\gamma^0U^{\gamma_5} \gamma_5 \tau^3 \,F'k^+\, \delta(k^+-xM_N) 
                              \right] .
\label{eq:vertexA}
\end{align}
With the additional terms, the vertices satisfy the Ward identities.
These identities apply to the vertices integrated over $x$ and
therefore do not determine the position of the delta function in these
terms. The additional terms depend on this position, since the
argument of the delta function, $k^+=E+p^3$, contains the momentum
operator, which does not commute with $U^{\gamma_5}$. In
Eq.~\eqref{eq:vertexV}, the delta function is on the same side of
$U^{\gamma_5}$ as the differentiated form factor $F'$, which the
momentum sum rule requires. The Bjorken sum rule involves only the
integral over $x$ and thus does not determine the position in
Eq.~\eqref{eq:vertexA}, for which we make the same choice. The Ward
identities and the sum rules will be derived in
Section~\ref{sec:sumrules}.

\subsection{Sum rules}
\label{sec:sumrules}

The sum rules are obtained from the moments of the vertices in
Eqs.~\eqref{eq:vertexV} and \eqref{eq:vertexA} with respect to $x$. We
denote by $\langle O\rangle$ the expectation value of a one-particle
operator $O$, i.e., the sum of the contributions of the level and of
the Dirac continuum as in Eq.~\eqref{eq:levelcont}. The commutator of
the Hamiltonian with a one-particle operator $X$ satisfies the
identity
\begin{align}
\big\langle [H,X] \big\rangle = 0 ,
\label{eq:commutator}
\end{align}
provided that the expectation values of $HX$ and $XH$ exist. The two
terms of the commutator cancel in the level, since
$|{\rm lev}\rangle$ is an eigenstate of $H_{\rm lev}$. For the Dirac
continuum, $H(\omega)$ commutes with $G(i\omega)$ at each frequency,
so that $\Tr\{[H,X]\,G\}=\Tr\{X\,[G,H]\}=0$ by the cyclic property of
the trace. Only grand-spin scalars contribute to these expectation
values, since the grand spin $\bm{K}$ is conserved and the level has
$K=0$. Terms linear in $\gamma^0\gamma^3$ or $p^3$ therefore vanish,
and the products of two such components are replaced by their scalar
parts, $(p^3)^2\to\bm{p}^2/3$,
$\gamma^0\gamma^3p^3\to\gamma^0\bm{\gamma}\cdot\bm{p}/3$,
$\tau^3\gamma^0\gamma^3\gamma_5\to\bm{\Sigma}\cdot\bm{\tau}/3$, and
$\tau^3p^3\to\bm{\tau}\cdot\bm{p}/3$.

\subsubsection{Baryon number}
Since $\int_{-\infty}^{\infty}dx\,\delta(k^+-xM_N)=1/M_N$, the
integral of the vertex~\eqref{eq:vertexV} over $x$ is given by the
derivative of the inverse propagator as
\begin{align}
M_N\!\int_{-\infty}^{\infty}\!dx\,\Gamma(x) = \frac{\partial
  G^{-1}}{\partial E} -\frac{\partial G^{-1}}{\partial p^3}
= 1-\frac{\partial H}{\partial E}+i\,[x^3,G^{-1}] ,
\label{eq:intGamma}
\end{align}
where the derivative with respect to $p^3$ acts on the quark momentum
but not on $U^{\gamma_5}$. This derivative is equal to the commutator
of $G^{-1}$ with the coordinate $x^3$,
$\partial G^{-1}/\partial p^3=-i\,[x^3,G^{-1}]$, since
$[x^3,p^3]=i$ and $x^3$ commutes with $U^{\gamma_5}$. The first two
terms are equal to $\partial G^{-1}/\partial E$, the vertex of the
conserved quark number at zero momentum transfer according to the Ward
identity. The last term is $i\,[H,x^3]$, the expectation value of
which vanishes by Eq.~\eqref{eq:commutator}. The sum rule thus reduces
to the expectation value of $\partial G^{-1}/\partial E$, i.e., to the
baryon number of the nucleon computed in Ref.~\cite{Choi:2025xha}. The
level, in which the integrated vertex is $1+\gamma^0\gamma^3$,
contributes unity by the normalization of $|{\rm lev}\rangle$.

For the Dirac continuum, $\Tr\{(\partial G^{-1}/\partial E)\,G\}$ is
the derivative of $\ln\det G^{-1}$ with respect to $E=i\omega$. Its
contribution is thus expressed as
\begin{align}
\int_{-\infty}^{\infty}\!\frac{d\omega}{2\pi}\left[\Tr \Big
  \{\frac{\partial G^{-1}}{\partial E}\,G\Big\}-(U\to 1)\right] 
=\frac{1}{2\pi i}\int_{-\infty}^{\infty}\!d\omega\;
  \frac{\partial}{\partial\omega} 
\ln\frac{\det G^{-1}(i\omega)}{\det G_0^{-1}(i\omega)} .
\label{eq:levelcount}
\end{align}
The determinant is the product of the factors $i\omega-E_n(\omega)$,
where $E_n(\omega)$ are the eigenvalues of $H(\omega)$. Each factor
crosses the real axis only at $\omega=0$, so that its phase changes by
$-\pi\,{\rm sign}\,E_n(0)$ between $\omega=-\infty$ and $\infty$.
Equation~\eqref{eq:levelcount} is therefore equal to
$-\frac12\sum_n{\rm sign}\,E_n(0)-(U\to1)$, which is the difference
between the numbers of negative eigenvalues of $H(0)$ in the pion mean
field and in the vacuum, as for the energy-independent Hamiltonian of
the $\chi$QSM~\cite{Diakonov:1987ty, Christov:1995vm,
  Diakonov:1997sj}. This difference vanishes, since no eigenvalue of
$H(0)$ crosses zero when the pion mean field is turned on. The
discrete level of $H(0)$, in particular, has a positive energy. The
Dirac continuum thus does not contribute to the integral, and we
obtain the baryon-number sum rule
\begin{align}
\int_{-\infty}^{\infty}\!dx\,[u(x)+d(x)] = \Nc,
\label{eq:baryon}
\end{align}
with the whole baryon number carried by the level quarks, as in the
$\chi$QSM~\cite{Diakonov:1996sr, Diakonov:1997vc}.

\subsubsection{Momentum} 
The integral of the delta function with the weight $x$ is
$\int_{-\infty}^{\infty}dx\,x\,\delta(k^+-xM_N)=k^+/M_N^2$. The first
moment of the vertex~\eqref{eq:vertexV} is therefore linear in $k^+$
in the local vertex and quadratic in the additional terms, since the
delta function in these terms is on the same side of $U^{\gamma_5}$ as
$k^+F'$. Only its grand-spin scalar part contributes to the
expectation value, so that we can make the following replacement
\begin{align}
M_N^2\!\int_{-\infty}^{\infty}\!dx\,x\,\Gamma(x) \;\to\; E\,
  \frac{\partial G^{-1}}{\partial E} + \frac{1}{3}\,\mathcal{D} , 
\label{eq:firstmom}
\end{align}
where the operator $\mathcal{D}$ is defined as
\begin{align}
\mathcal{D} = \gamma^0\bm{\gamma}\cdot\bm{p} + 2M\left(
  \bm{p}^2F'\,\gamma^0U^{\gamma_5}F 
+ F\gamma^0U^{\gamma_5}\,F'\bm{p}^2\right) .
\label{eq:Dop}
\end{align}
It describes the change of the Hamiltonian under a dilatation of the
quark momenta, $\bm{p}\to\lambda\bm{p}$, at a fixed pion mean field,
$\mathcal{D}=dH/d\lambda|_{\lambda=1}$. The first term of
Eq.~\eqref{eq:firstmom} yields the energy $\Elev$ for the level and
$\Econt/\Nc$ for the Dirac continuum, respectively, with $\Econt$ of
Eq.~\eqref{eq:mass}.

The expectation value of $\mathcal{D}$ follows from
Eq.~\eqref{eq:commutator} with the generator of the dilatation,
$X=\Lambda=\bm{x}\cdot\nabla+\frac{3}{2}$, which rescales the pion
mean field as well. The operator $\Lambda$ satisfies the commutation relations
$[\bm{p},\Lambda]=\bm{p}$, $[F,\Lambda]=2\bm{p}^2F'$, and
$[U^{\gamma_5},\Lambda]=-r\,\partial_rU^{\gamma_5}$. The commutator of
the Hamiltonian with $\Lambda$ is then given by
\begin{align}
[H,\Lambda] = \mathcal{D} - M\,F\,\big(r\,\partial_r\,
  \gamma^0U^{\gamma_5}\big)\,F , 
\label{eq:dilatation}
\end{align}
so that $\langle\mathcal{D}\rangle=M\langle
F(r\partial_r\gamma^0U^{\gamma_5})F\rangle$. The operator on the
right-hand side is the derivative of the Hamiltonian with respect to a
dilatation of the profile function, $P(r)\to P(\lambda r)$, at
$\lambda=1$. Its expectation value therefore gives the derivative of the
energy, $d\Elev/d\lambda$ for the level and
$(1/\Nc)\,d\Econt/d\lambda$ for the Dirac continuum,
respectively. Since the classical mass is $M_{\rm
  cl}=\Nc\Elev+\Econt$, the first moment of the unpolarized
distribution is obtained as 
\begin{align}
M_N\!\int_{-\infty}^{\infty}\!dx\,x\,[u(x)+d(x)] = \Nc\,\Elev + \Econt
  + \frac{1}{3}\,\frac{dM_{\rm cl}}{d\lambda}\bigg|_{\lambda=1} . 
\label{eq:momentum}
\end{align}
The last term vanishes for the self-consistent pion mean field, which
minimizes $M_{\rm cl}$. The right-hand side is then equal to $M_N$, so
that the quarks and antiquarks carry the whole momentum of the
nucleon, $\int_{-\infty}^{\infty}dx\,x\,[u(x)+d(x)]=1$, as it should
be in a theory without explicit gluons. The momentum sum rule thus
requires the self-consistent profile function, as in the
$\chi$QSM~\cite{Diakonov:1996sr}.

The last term of Eq.~\eqref{eq:momentum} vanishes only in the sum of
the contributions of the level and of the Dirac continuum. In the
present theory, these contributions amount to $+0.36\,M_N$ and 
$-0.36\,M_N$, respectively. The level quarks thus carry $82\,\%$ of
the momentum of the nucleon, whereas their energy $\Nc\Elev$ is
$46\,\%$ of the nucleon mass. In the $\chi$QSM, the corresponding
values are $74\,\%$ and $43\,\%$, respectively. The momentum sum rule
is therefore a sensitive test of the self-consistency of the pion mean
field. As mentioned above, it also depends on the position of the
delta function in the additional terms, since $k^+$ does not commute
with $U^{\gamma_5}$. Equation~\eqref{eq:firstmom} follows only for the
position chosen in Eq.~\eqref{eq:vertexV}.

\subsubsection{Bjorken sum rule} 
The vertex~\eqref{eq:vertexA} integrated over $x$ is the vertex of the
isovector axial-vector current. The nucleon matrix element of this
current yields the isovector axial-vector coupling constant $g_A^{(3)}$ in the
leading order of the $1/\Nc$ expansion. The integral of the polarized
distribution therefore leads to the Bjorken sum
rule~\cite{Bjorken:1966jh}: 
\begin{align}
\int_{-\infty}^{\infty}\!dx\,[\Delta u(x)-\Delta d(x)] = g_A^{(3)} .
\label{eq:bjorken}
\end{align}

The grand-spin scalar part of the integrated vertex follows from the
replacement
\begin{align}
M_N\!\int_{-\infty}^{\infty}\!dx\,\Gamma_5(x)\;\to\;\frac{1}{3}
  \Big[\bm{\Sigma}\cdot\bm{\tau}+2M\left(F'\gamma_5\,
  \bm{\tau}\cdot\bm{p}\,   
\gamma^0U^{\gamma_5}F+F\gamma^0U^{\gamma_5}\,
  \gamma_5\,\bm{\tau}\cdot\bm{p}\,F'\right)\Big] .
\label{eq:intGamma5}
\end{align}
The operator in the brackets arises from the commutator of the
Hamiltonian with the generator of an axial rotation,
$B=i\gamma_5\,\bm{\tau}\cdot\bm{x}$. The kinetic term and the form
factors satisfy the commutation relations $[\gamma^0 \bm{\gamma} \cdot
\bm{p},B]=\bm{\Sigma}\cdot\bm{\tau}$ and $[F,B]= 2F' \gamma_5\,
\bm{\tau} \cdot\bm{p}$, respectively. The remaining terms of $[H,B]$
contain the current quark mass and the commutator of 
$\gamma^0U^{\gamma_5}$ with $B$. Equation~\eqref{eq:commutator} with
$X=B$ therefore results in the axial Ward identity in the pion mean field
\begin{align}
g_A^{(3)} = \frac{\Nc}{9}\Big[\,2m\,
  \big\langle\gamma^0i\gamma_5\,\bm{\tau}\cdot\bm{x}\big\rangle 
+ M\big\langle F\,[\gamma^0U^{\gamma_5},B]\,F\big\rangle\Big] .
\label{eq:axialward}
\end{align}
The second term of Eq.~\eqref{eq:axialward} corresponds to the
equation of motion of the profile function weighted with $r$ and
therefore vanishes for the self-consistent pion mean field. The
axial-vector coupling constant is then given by the current quark mass
times the $r$-moment of the pseudoscalar density, as required by the
partial conservation of the axial-vector current.  

The first term of Eq.~\eqref{eq:axialward} remains finite when the
current quark mass tends to zero. The profile function decreases as
$A/r^2$ at large distances up to $r\sim 1/m_\pi$, so that the
$r$-moment of the pseudoscalar density is proportional to
$A/m_\pi^2$. Since $m_\pi^2$ is proportional to $m$, this dependence
cancels the factor $m$ in the first term. In this limit, the Ward
identity becomes the Goldberger--Treiman
relation~\cite{Goldberger:1958tr, Adkins:1983ya}
\begin{align}
g_A^{(3)} = \frac{8\pi}{3}\,F_\pi^2A .
\label{eq:gt}
\end{align}
In the large $\Nc$ limit, the direct calculation of the integral in
Eq.~\eqref{eq:bjorken} gives $g_A^{(3)}=0.8737$ in the present theory,
which agrees with the value $0.8734$ of the right-hand side of
Eq.~\eqref{eq:gt} for $A=0.470\fm^2$.

% ======================================
\section{Computation of the distribution functions}
\label{sec:method}

In this section, we describe the computation of the two contributions
to the distributions in Eq.~\eqref{eq:levelcont}. The contribution of
the bound-state level is obtained from its wave function in momentum
space. The Dirac continuum requires a method different from that of
the $\chi$QSM. We write the integral over the Euclidean frequency at a
fixed plus component of the quark momentum and expand the quark
propagator around the vacuum in powers of $U^{\gamma_5}-1$. The term
of first order vanishes, the term of second order is computed exactly
in momentum space, and the terms of higher order are evaluated in a
finite basis.

\subsection{Contribution of the bound-state level}

The bound-state level has the grand spin and the parity $K^P=0^+$.
Its wave function therefore contains two radial functions, $h(r)$ and
$j(r)$, and is written in the standard representation of the Dirac
matrices as~\cite{Diakonov:1987ty, Diakonov:1996sr}
\begin{align}
\Phi_{\rm lev}(\bm{x}) = \frac{1}{\sqrt{4\pi}}
\begin{pmatrix} h(r)\,\chi \\[0.5ex] -i\,j(r)\,(\bm{n} \cdot
  \bm{\sigma})\, \chi \end{pmatrix} ,
\hspace{2em} \bm{n}=\frac{\bm{x}}{r} ,
\label{eq:lev_wf}
\end{align}
where $\chi$ denotes the spin--isospin state with $K=0$, defined by
$(\bm{\sigma}+\bm{\tau})\chi=0$ with $\chi^\dagger\chi=1$.
The radial functions $h(r)$ and $j(r)$ are normalized as
\begin{align}
\int_0^\infty\! dr\,r^2\left[ h^2(r)+j^2(r)\right] = 1 .
\end{align}
The eigenvalue equation~\eqref{eq:level} leads to the coupled
equations for the radial functions
\begin{align}
\begin{pmatrix}
m+M\cos P(r) & -\dfrac{\partial}{\partial r}-\dfrac{2}{r}+M\sin P(r) \\[1.5ex]
\dfrac{\partial}{\partial r}+M\sin P(r) & -m-M\cos P(r)
\end{pmatrix}
\begin{pmatrix} h(r) \\[0.5ex] j(r) \end{pmatrix}
= \Elev \begin{pmatrix} h(r) \\[0.5ex] j(r) \end{pmatrix} .
\label{eq:lev_radial_eq}
\end{align}
These equations coincide with those of Ref.~\cite{Diakonov:1996sr} for
$m=0$, apart from the opposite sign of the profile function used
there. The Fourier transforms of the radial functions are defined as
\begin{align}
h(p) = \int_0^\infty\! dr\,r^2\,h(r)\,R_{p0}(r) , \hspace{2em}
j(p) = \int_0^\infty\! dr\,r^2\,j(r)\,R_{p1}(r) ,
\label{eq:lev_radial}
\end{align}
where $R_{pl}(r)=\sqrt{p/r}\,J_{l+\frac12}(pr)$. The functions $h(p)$
and $j(p)$ satisfy the normalization condition $\int_0^\infty dp
\,[h^2(p)  +j^2(p)] = 1$. The wave function in momentum space is then  
expressed as 
\begin{align}
\Phi_{\rm lev}(\bm{p}) = \int\! d^3x\; e^{-i\bm{p}\cdot\bm{x}}\,
  \Phi_{\rm lev}(\bm{x}) = \frac{\sqrt{2}\,\pi}{p} 
\begin{pmatrix} h(p)\,\chi \\[0.5ex] -\,j(p)\,(\hat{\bm{p}} \cdot
  \bm{\sigma})\, \chi
\end{pmatrix} .
\label{eq:lev_wf_p}
\end{align}
The delta function in the local vertex fixes the longitudinal momentum
of the quark. We denote by $p_\parallel$ the value of $p^3$ that it
selects. Since $k^+=\Elev+p^3$ for the level, this value is
$p_\parallel=xM_N-\Elev$. The contributions of the level to the
two distributions are then given by
\begin{align}
[u+d]_{\rm lev}(x) &= \Nc\,M_N\int_{|p_\parallel|}^\infty\!\frac{dp}{2p}
\left\{ h^2(p)+j^2(p)-2\,\frac{p_\parallel}{p}\,h(p)\,j(p)\right\} ,
\label{eq:lev_unpol} \\
[\Delta u-\Delta d]_{\rm lev}(x) &= \frac{1}{3}\,\Nc\,M_N
                                   \int_{|p_\parallel|}^\infty \!\frac{dp}{2p}
\left\{ h^2(p)+\left[\frac{2p_\parallel^2}{p^2}-1\right]j^2(p)-2\,
                                   \frac{p_\parallel}{p}\,
                                   h(p)\,j(p)\right\} .
\label{eq:lev_pol}
\end{align}
These expressions have the same form as those of the
$\chi$QSM~\cite{Diakonov:1996sr}, since the level is computed with
$F\equiv 1$. The integral of the unpolarized contribution over $x$
gives $\Nc$ by the normalization of the radial functions, in agreement
with the baryon-number sum rule~\eqref{eq:baryon}.

The wave function of the level decreases as $\exp(-\kappa r)$ at large
distances, where $\kappa=\sqrt{(m+M)^2-\Elev^2}$. The values of
$\kappa$ are $325\MeV$ and $313\MeV$ in the present theory and in the 
$\chi$QSM, respectively. Since the corresponding range,
$1/\kappa\simeq 0.6\fm$, is much smaller than the radius of the box,
the boundary does not affect the level. The Fourier
transform~\eqref{eq:lev_radial} of the solution in the box 
is then a smooth function of the momentum at all $p$, including the
values between the discrete momenta of the basis. The distributions of
the level thus require no smearing in $x$, which is a significant
advantage of the present method. In the earlier calculations with the
states in a box~\cite{Diakonov:1997vc}, a smearing had to be
introduced to remove the discreteness of the distributions. It changes
their shape, as will be discussed in Section~\ref{sec:comparison}. 

\subsection{Contribution of the Dirac continuum}

In the $\chi$QSM, the Dirac continuum was computed as a sum over the
eigenstates of the Hamiltonian in a box~\cite{Diakonov:1997vc}, which
required an extrapolation in the energy cutoff in addition to the
smearing in $x$. This method cannot be applied to the present theory,
since an energy-dependent Hamiltonian has no single set of
eigenstates. We therefore evaluate the trace of the propagator in
Eq.~\eqref{eq:levelcont} as an integral over the Euclidean frequency,
without decomposing it into eigenstates. 

\subsubsection{Representation at fixed $k^+$}
The contribution of the Dirac continuum in Eq.~\eqref{eq:levelcont} is
written as
\begin{align}
f_{\rm cont}(x) = \mathcal{N}\!\int_{-\infty}^{\infty}\!\frac{d\omega}{2\pi}\;
\left[ \Tr\left\{ \Gamma(x)\,G(i\omega)\right\} - (U\to 1)\right] ,
\label{eq:cont_start}
\end{align}
where the trace is evaluated in momentum space. The delta function in
the vertices~\eqref{eq:vertexV} and \eqref{eq:vertexA} fixes
$k^+=i\omega+p^3$ at $xM_N$. Since $k^+$ is complex on the Euclidean
axis, this condition cannot be fulfilled with a real longitudinal
momentum. We therefore shift the longitudinal momentum in all
propagators and form factors as $p^3\to p^3-i\omega$. The shifted
momentum and virtuality are given by
\begin{align}
\tilde{\bm{p}} = (\bm{p}_\perp,\,p^3-i\omega) , \hspace{2em} 
\tilde k^2 = \tilde{\bm{p}}^{\,2}+\omega^2 =
  \bm{p}_\perp^2+(p^3)^2-2i\omega\,p^3 .
\label{eq:virtuality}
\end{align}
Since the shift is the same for all quark momenta, it is a translation
of the integration variable and leaves the matrix elements of
$U^{\gamma_5}$ unchanged. After the shift, the plus component of the
quark momentum at the vertex is real, $k^+=p^3$. The form factors are
needed at the virtuality $\tilde k^2$, the real part of which is
positive, and are analytic in this region. The propagator in the
vacuum is diagonal in the momentum and reads
\begin{align}
G_0(i\omega) = \frac{1}{i\omega-\gamma^0\bm{\gamma} \cdot \bm{p} -
  \gamma^0\mu(k)} 
= -\,\frac{i\omega+\gamma^0\bm{\gamma}\cdot\bm{p} + \gamma^0
  \mu(k)}{k^2+\mu^2(k)}, 
\label{eq:G0}
\end{align}
with $\mu(k) \equiv m+MF^2(k)$ and $k^2=\bm{p}^2+\omega^2$. It has no
singularities after the shift, since $\tilde k^2+\mu^2(\tilde k)$ has
no zeros.

We denote the shifted quantities by a tilde. The contribution of the
Dirac continuum then takes the form 
\begin{align}
f_{\rm cont}(x) = \frac{\mathcal{N}}{\pi}\int_0^\infty\! d\omega\;{\rm
  Re}\,T_\Gamma(xM_N,\omega) , 
\label{eq:cont_shifted}
\end{align}
where the trace at a fixed longitudinal momentum $p_\parallel$ is
defined as
\begin{align}
T_\Gamma(p_\parallel,\omega) = \Tr\left\{ \Gamma\,
  \delta(p^3-p_\parallel)\,\tilde G(i\omega)\right\} - (U\to 1) .
\label{eq:TGamma}
\end{align}
Here $\tilde G$ denotes the propagator with the shifted momentum, and
$\Gamma$ is the vertex without the delta function at
$k^+=p_\parallel$. Since $k^+=p^3$ after the shift, the delta
function selects $p_\parallel=xM_N$ for the Dirac continuum. The shifted propagator in
the vacuum, $\tilde G_0$, is given by Eq.~\eqref{eq:G0} with
$\bm{p}\to\tilde{\bm{p}}$ and $k\to\tilde k$. The integral over the
negative frequencies is expressed by that over the positive ones with
the relation
$T_\Gamma(p_\parallel,-\omega)=T_\Gamma^*(p_\parallel,\omega)$. In
terms of the minus component of the quark momentum, $k^-=k^0-k^3$, the 
integral over the frequency runs along the line 
${\rm Re}\,k^-=-xM_N$. The shift does not change the moments of the
distributions in $x$.

As shown in Section~\ref{sec:dist}, this representation reduces to the
average of the sum over the occupied levels and minus the sum over the
non-occupied ones for an energy-independent Hamiltonian. In the
$\chi$QSM, the two sums agree or differ depending on the distribution
and on the regularization. With a sharp energy cutoff, they differ by
a finite term for $u+d$~\cite{Diakonov:1997vc} and for
$\Delta u-\Delta d$~\cite{Goeke:2000wv}, which the Pauli--Villars
subtraction removes. They agree for $\Delta u+\Delta d$, which is
suppressed in $1/\Nc$~\cite{Goeke:2000wv}.

\subsubsection{Expansion around the vacuum}
We separate the pion mean field from the vacuum by writing
$\gamma^0U^{\gamma_5}=\gamma^0+\Delta W$ with
$\Delta W=\gamma^0(U^{\gamma_5}-1)$, which is a local function of the
coordinate. In the chiral limit, $\Delta W$ decreases as a power of
$r$ at large distances. Its pseudoscalar and scalar parts, which are
proportional to $\sin P$ and $\cos P-1$, behave as $A/r^2$ and
$-A^2/(2r^4)$, respectively. The Hamiltonian then becomes
$H = H_0 + MF\,\Delta W\,F$, where
$H_0 = \gamma^0\bm{\gamma} \cdot \bm{p} + \gamma^0\mu$ is the
Hamiltonian in the vacuum. The difference between the shifted
propagators in the pion mean field and in the vacuum is written as
\begin{align}
\tilde G-\tilde G_0 = \tilde G_0\,F\,\mathcal{T}\,F\,\tilde G_0 ,
\label{eq:expansion}
\end{align}
where the operators $\mathcal{T}$ and $D$ are defined as
\begin{align}
\mathcal{T} = \left(1-M\Delta W\,D\right)^{-1}M\Delta W
= \sum_{n=1}^{\infty} M\Delta W\left(D\,M\Delta W\right)^{n-1} ,
\hspace{2em} D=F\,\tilde G_0\,F .
\label{eq:Tseries}
\end{align}

We insert Eq.~\eqref{eq:expansion} into the trace $T_\Gamma$ and treat
the terms of the vertices separately. The local vertex can be placed
between the two vacuum propagators $\tilde G_0$ of
Eq.~\eqref{eq:expansion} by the cyclic property of the trace. Since
$F$ and $\tilde G_0$ are diagonal in the momentum, it combines with
them into an operator that is also diagonal in the momentum. In the
additional terms of the vertices, we again separate
$\gamma^0U^{\gamma_5}=\gamma^0+\Delta W$. The part with $\gamma^0$ is
the additional term of the vertex in the vacuum, which is diagonal in
the momentum and is treated in the same way as the local vertex. This
part is absent in $\Gamma_5$, since $\gamma^0$ anticommutes with
$\gamma_5$. The part with $\Delta W$ is rewritten with the relations
$M\Delta W F\tilde G=\mathcal{T}F\tilde G_0$ and
$\tilde GF\Delta WM=\tilde G_0F\mathcal{T}$, which follow from
Eq.~\eqref{eq:expansion}. The whole trace then takes the form
\begin{align}
T_\Gamma(p_\parallel,\omega) = \Tr\left\{ \mathcal{E}_\Gamma\;
  \delta(p^3-p_\parallel)\; \mathcal{T}\right\} , 
\label{eq:slice}
\end{align}
where the operators $\mathcal{E}_\Gamma$ are diagonal in the momentum
and are given by
\begin{align}
\mathcal{E}_{u+d} &= F^2\,\tilde G_0\,(1+\gamma^0\gamma^3)\, \tilde
                    G_0 
+ 4\,p_\parallel\,FF'\left[ M F^2\,\tilde G_0\,\gamma^0\,\tilde G_0
                    + \tilde G_0\right] , 
\label{eq:E_unpol} \\
\mathcal{E}_{\Delta u-\Delta d} &= F^2\,\tilde G_0\,(1 + \gamma^0
                                  \gamma^3)\gamma_5\tau^3\,\tilde G_0 
+ 2\,p_\parallel\,FF'\left[ \tilde G_0\,\gamma_5+\gamma_5\,\tilde
                                  G_0\right]\tau^3 .
\label{eq:E_pol}
\end{align}
Here $F=F(\tilde k)$ and $F'=dF/dk^2$ are evaluated at
$k^2=\tilde k^2$, and $k^+=p_\parallel$. The first and second terms of
both expressions arise from the local vertex and from the additional
terms, respectively.

\subsubsection{Terms of first and second order}
The series for $\mathcal{T}$ in Eq.~\eqref{eq:Tseries} yields the
expansion of the trace~\eqref{eq:slice} in powers of $\Delta W$,
$T_\Gamma=\sum_{n=1}^{\infty}T_\Gamma^{(n)}$, where $T_\Gamma^{(n)}$
contains $n$ factors of $\Delta W$. The term of first order involves
only the integral of $\Delta W$ over the whole space,
$\int\!d^3x\,\Delta W = \gamma^0 \! \int \!d^3x \, [\cos P(r)-1]$,
since the operator $\mathcal{E}_\Gamma$ is diagonal in momentum space.
This integral contains no isospin matrix, whereas
$\mathcal{E}_{\Delta u-\Delta d}$ is proportional to $\tau^3$. The
trace over isospin therefore vanishes for $\Delta u-\Delta d$. For
$u+d$, Eqs.~\eqref{eq:G0} and \eqref{eq:E_unpol} lead to the trace
over the Dirac indices
\begin{align}
\tr\left[ \mathcal{E}_{u+d}\,\gamma^0\right] = -8\,p_\parallel\;\frac{d}{dk^2}
\left[ \frac{\mu(k)\,F^2(k)}{k^2+\mu^2(k)}\right]_{k^2=\tilde k^2} .
\label{eq:first_order}
\end{align}
Equation~\eqref{eq:first_order} is a consequence of the Ward identity.
Since the vertex~\eqref{eq:vertexV} is the derivative of the inverse
propagator, its trace with the propagator in the vacuum equals
$-4p_\parallel\,d\ln(k^2+\mu^2)/dk^2$. The term of first order
corresponds to the variation of this expression under a change of the
dynamical quark mass, $M\to M+\delta M$. The virtuality $\tilde k^2$
in Eq.~\eqref{eq:virtuality} is a linear function of $\omega$ at fixed
$\bm{p}_\perp$ and $p^3=p_\parallel$. The integral of
Eq.~\eqref{eq:first_order} over the frequency is therefore that of a
total derivative and vanishes for $x\neq 0$. A contribution
concentrated at $x=0$ is absent as well, since the moments of the term
of first order with respect to $x$ vanish. Without the shift, each
moment is proportional to the average of a positive power of $k^+$
over the directions of the Euclidean four-momentum, which is zero. The
expansion thus starts at second order.

The term of second order is given by
\begin{align}
T_\Gamma^{(2)}(p_\parallel,\omega) = \Tr\left\{ \mathcal{E}_\Gamma\;
  \delta(p^3-p_\parallel)\; M\Delta W\,D\,M\Delta W\right\} .
\label{eq:order2}
\end{align}
We compute it exactly in momentum space for all frequencies, which
requires only the Fourier transform of $\Delta W$. For the pion mean
field~\eqref{eq:hedgehog}, this Fourier transform is determined by the
two functions
\begin{align}
C(q) &= 4\pi\!\int_0^\infty\! dr\,r^2\,j_0(qr)\,[\cos P(r)-1] , \nonumber\\
S(q) &= 4\pi\!\int_0^\infty\! dr\,r^2\,j_1(qr)\,\sin P(r) .
\label{eq:CS}
\end{align}
The functions $C$ and $S$ multiply $\gamma^0$ and
$\gamma^0\gamma_5\,\bm{\tau}\cdot\hat{\bm{q}}$, respectively, where
$\bm{q}$ is the momentum variable of the Fourier transform and
$\hat{\bm{q}}=\bm{q}/q$. The explicit expression of $T_\Gamma^{(2)}$
is presented in Appendix~\ref{app:second}, where the integrals over
the frequency and the transverse momentum are also performed
analytically for a constant dynamical quark mass.

\subsubsection{Terms of higher order}
We sum the terms of third and higher orders in the remainder
\begin{align}
\mathcal{T}^{(\ge 3)} = \mathcal{T}-M\Delta W-M\Delta W\,D\,M\Delta W
= M\Delta W\left[ (1-X)^{-1}X-X\right] ,
\label{eq:remainder}
\end{align}
where $X = D\,M\Delta W$. Each term of the remainder begins and ends
with a factor $\Delta W$. Its matrix elements in coordinate space,
$\langle\bm{x}|\mathcal{T}^{(\ge 3)}|\bm{y}\rangle$, therefore contain
$\Delta W(\bm{x})$ and $\Delta W(\bm{y})$, both of which decrease at
large distances. The remainder can thus be computed in a finite basis
of free spherical waves in a sphere. This sphere has to cover only the
range of the pion mean field, so that its radius $R_s$ can be smaller
than that of the box in Section~\ref{sec:model}.
In the chiral limit, the pion mean field decreases only as a power of
the distance. The results change only slightly when $R_s$ is
increased, so that the value used below is sufficient also in this
case. The basis states are 
defined as
\begin{align}
\langle\bm{x}|a\rangle = N_{l,i}\;j_l(k_ir)\;\mathcal{Y}_a(\bm{n}) ,
  \hspace{2em} j_l(k_iR_s)=0 , \hspace{2em} 
k_i\le k_{\rm max} ,
\label{eq:basis}
\end{align}
where $N_{l,i}$ are the normalization constants and $\mathcal{Y}_a$
denote the spin--isospin spherical harmonics with the grand spin
$K\le K_{\rm max}$. The index $a$ stands for all quantum numbers of a
state. The shift of the momentum along the third axis is invariant
only under the rotations about this axis, so that the operator $X$
conserves $K_3$ but not $K$. Its matrix in this basis is thus block
diagonal in $K_3$. We invert the matrix of $1-X$ in
Eq.~\eqref{eq:remainder} numerically. The contribution of the
remainder to the trace~\eqref{eq:slice} is written in terms of its
matrix elements $\mathcal{T}^{(\ge 3)}_{ab}$ as
\begin{align}
T_\Gamma^{(\ge 3)}(p_\parallel,\omega) = \sum_{a,b}\,\mathcal{T}^{(\ge 3)}_{ab}
\int\!\frac{d^3p}{(2\pi)^3}\;\delta(p^3-p_\parallel)\;
\phi_b^\dagger(\bm{p})\,\mathcal{E}_\Gamma(\bm{p})\,\phi_a(\bm{p}) ,
\label{eq:rem_trace}
\end{align}
where $\phi_a(\bm{p})$ denote the wave functions of the basis states
in momentum space, which are known analytically.

We use $R_s=4.5\fm$, $k_{\rm max}=2.5\GeV$, and $K_{\rm max}=10$. The
remainder is included for the frequencies up to $\omega=3\GeV$. An
extension of this range to $7.7\GeV$ changes the distributions by less
than $10^{-3}$ of their maxima. The term of second order is integrated
up to $\omega=100\GeV$. In the present theory, the terms of higher
order converge rapidly with the cutoff $k_{\rm max}$. They amount
to $9\,\%$ and $14\,\%$ of the contribution of the Dirac continuum to
the momentum sum rule and to the axial-vector coupling constant,
respectively. In the $\chi$QSM, the corresponding fractions of the
Dirac continuum are $-28\,\%$ and $-37\,\%$, respectively. The dependence of these terms on $k_{\rm max}$ is removed by
an extrapolation, as will be discussed in Section~\ref{sec:comparison}. 

Charge conjugation relates the distributions of the quarks to those of
the antiquarks. It replaces $U$ by its transpose, which reverses the
sign of the second isospin component of the pion field. The term of
second order contains the profile function only in the combinations
$C^2$ and $S^2$ for $u+d$ and in $\hat q^3\,CS$ for
$\Delta u-\Delta d$, as will be shown in Appendix~\ref{app:second}.
The latter involves only the third isospin component of the pion
field, since the vertex of $\Delta u-\Delta d$ is proportional to
$\tau^3$. These combinations are invariant under the reflection of the
second isospin component. The term of second order therefore
contributes equally to quarks and antiquarks, so that it is odd in $x$
for $u+d$ and even for $\Delta u-\Delta d$ according to
Eq.~\eqref{eq:antiquarks}. A difference between quarks and antiquarks
in the Dirac continuum arises only from the terms of higher order.

\section{Numerical results and discussions}
\label{sec:results}

In this section, we present the numerical results for the isoscalar
unpolarized and the isovector polarized distributions at the low
normalization point. Each result of the present theory is compared
with that of the $\chi$QSM, since the difference between them shows
the effect of the momentum dependence of the dynamical quark mass.
We then examine the sum rules of Section~\ref{sec:sumrules}
numerically, test the positivity bounds in the large $\Nc$ limit, and
compare the present method with that of Ref.~\cite{Diakonov:1997vc}. 

\subsection{Isoscalar unpolarized distribution}

\begin{figure}[htp]
\centering
\includegraphics[width=7.6cm]{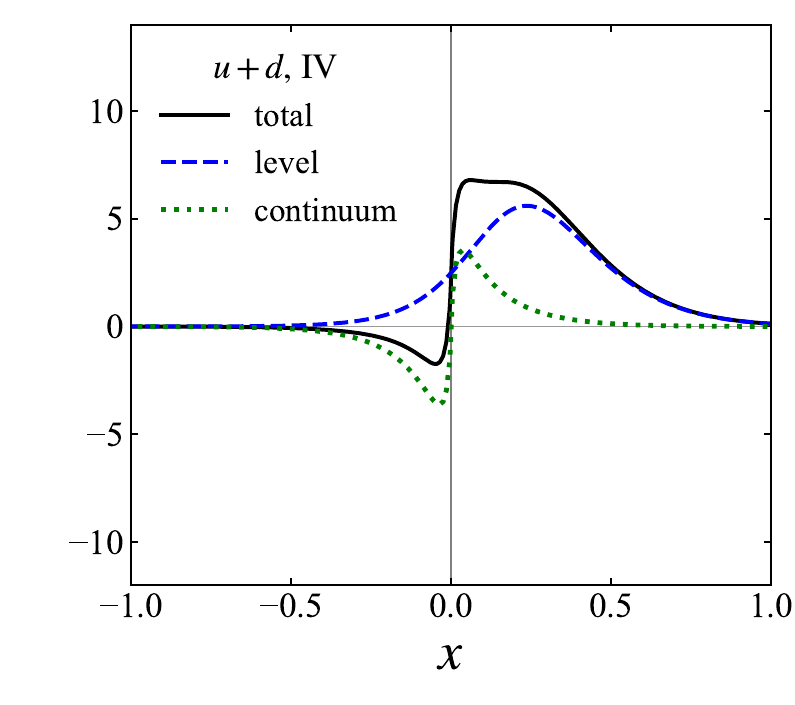}
\includegraphics[width=7.6cm]{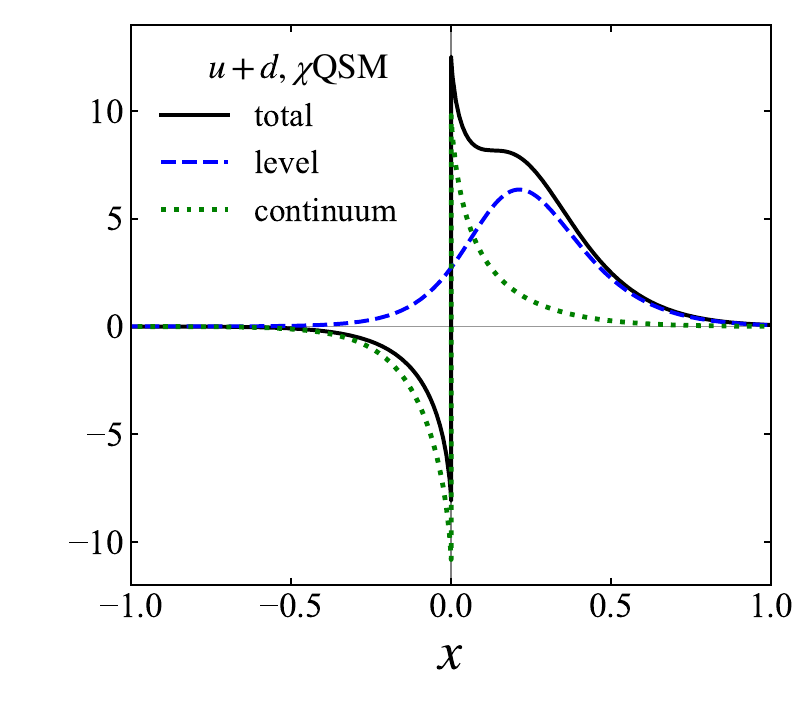}
\caption{Results for the isoscalar unpolarized distribution
  $u(x)+d(x)$ at the low normalization point. The left and right
  panels show those of the present theory from the instanton vacuum
  and of the $\chi$QSM with $M=350\MeV$, respectively. The solid
  curves represent the total distributions, whereas the dashed and
  dotted ones depict the contributions of the bound-state level and of
  the Dirac continuum, respectively. The results at negative $x$ are
  related to the antiquark distributions by Eq.~\eqref{eq:antiquarks}.}
\label{fig:unpol}
\end{figure}
Figure~\ref{fig:unpol} shows the results for the isoscalar unpolarized
distribution $u(x)+d(x)$ in the range $-1<x<1$. Those of the present
theory and of the $\chi$QSM are drawn in the left and right panels,
respectively, together with the contributions of the bound-state level
and of the Dirac continuum. Equation~\eqref{eq:antiquarks} implies
that the results at negative $x$ give the antiquark distribution with
a minus sign. The contribution of the bound-state level is positive at
all $x$, so that the level quarks contribute negatively to the
antiquark distribution. The contribution of the Dirac continuum to
$u(x)+d(x)$ is negative at negative $x$, and its magnitude exceeds the
contribution of the level. The antiquark distribution thus becomes
positive, as was stressed in Ref.~\cite{Diakonov:1997vc}. In the
present theory, the number of antiquarks is given by 
\begin{align}
\int_0^\infty\!dx\,[\ub(x)+\db(x)] = -0.331+0.628=0.297 ,
\label{eq:nqbar}
\end{align}
where the first and second numbers are the contributions of the level
and of the Dirac continuum, respectively. For comparison, the
corresponding values of the $\chi$QSM are obtained 
as $-0.321+1.033=0.712$. The level of the present theory is computed
with a constant dynamical quark mass, so that its contribution to the
number of antiquarks is nearly the same as in the $\chi$QSM. The
difference therefore arises from the Dirac continuum. In the present
theory, it requires no regularization because of the
momentum-dependent dynamical quark mass. It contributes about $40\,\%$
less than in the $\chi$QSM, in which the Pauli--Villars regularization
is employed. The reduction originates from the momentum-dependent
dynamical quark mass, which suppresses the coupling of the pion mean
field to quarks of large virtuality. Since this coupling remains
constant in the $\chi$QSM, the Dirac continuum seems overestimated. At 
very small $x$, the Dirac continuum of the present theory does not
compensate the negative contribution of the level, so that $\ub+\db$
is negative in the narrow region $x<0.009$. This negative value
arises, since the momentum dependence of the dynamical quark mass is
taken into account in the Dirac continuum but is turned off for the
level quarks. In the $\chi$QSM, the dynamical quark mass is constant
in both contributions, so that the antiquark distribution remains positive
at small $x$.

The contribution of the Dirac continuum in Fig.~\ref{fig:unpol} is
nearly odd in $x$. Its main part arises from the term of second order,
which is exactly odd for $u+d$, as shown in
Section~\ref{sec:method}. This term vanishes linearly in $x$ at $x\to
0$, since the dynamical quark mass depends on the momentum. The Dirac
continuum at $x=0$ thus consists only of the terms of higher order,
which are about $1\,\%$ of its maximum at $x\simeq 0.04$. The Dirac
continuum of the $\chi$QSM, in contrast, is discontinuous at $x=0$. 

The different behavior of the two theories at small $x$ is a
consequence of the large virtualities of the quarks in this region.
The plus component of the quark momentum at the vertex, $k^+=xM_N$, is
small at small $x$. The virtuality of this quark,
$k^2=\bm{p}_\perp^2-k^+k^-$, therefore remains of the order of
$\bm{p}_\perp^2+M^2$ up to a large minus component,
$k^-\simeq(\bm{p}_\perp^2+M^2)/(xM_N)$. The integral over the
frequency at the vertex correspondingly extends to
$\omega\sim(\bm{p}_\perp^2+M^2)/(2xM_N)$, as follows from
Eq.~\eqref{eq:virtuality}. The pion mean field is static, so that the
operator $\Delta W$ changes the momentum of the quark by $\bm{q}$ but
not its energy. The components $k^+=k^0+k^3$ and $k^-=k^0-k^3$ thus
change by $q^3$ and $-q^3$, respectively. The propagator $D$ in the
term of second order~\eqref{eq:order2} describes the quark between the
two factors $M\Delta W$. This quark has the plus component $xM_N+q^3$
and nearly the same minus component as the quark at the vertex. Only
the momenta with $|q^3|>|x|M_N$ contribute, as will be shown in
Appendix~\ref{app:second}. The virtuality of this quark is therefore
of the order of $|q^3|(\bm{p}_\perp^2+M^2)/(xM_N)$, which grows as
$1/x$.

The form factors in $D$ are evaluated at this virtuality. Since the
form factor~\eqref{eq:formfactor} decreases as the inverse third power
of the momentum, the coupling of the pion mean field to this quark is
suppressed. The term of second order therefore vanishes at $x\to 0$.
The coupling does not decrease in the $\chi$QSM, in which the behavior
at small $x$ is determined by the regularization. The precise form of
the suppression at very small $x$ depends on the form factor at
virtualities far above $\rho^{-2}$, where the effective theory is not
expected to be accurate, and on the pion mean field at large distances.
The latter enters through the tail $A/r^2$ of the profile function
described in Section~\ref{sec:model}. The number of antiquarks in
Eq.~\eqref{eq:nqbar} receives a contribution from this region and is
therefore more sensitive to the tail than the integrals weighted with
$x$. The antiquarks at small $x$ are, however, mostly generated
by the QCD evolution at higher normalization points.

\begin{figure}[htp]
\centering
\includegraphics[width=0.42\textwidth]{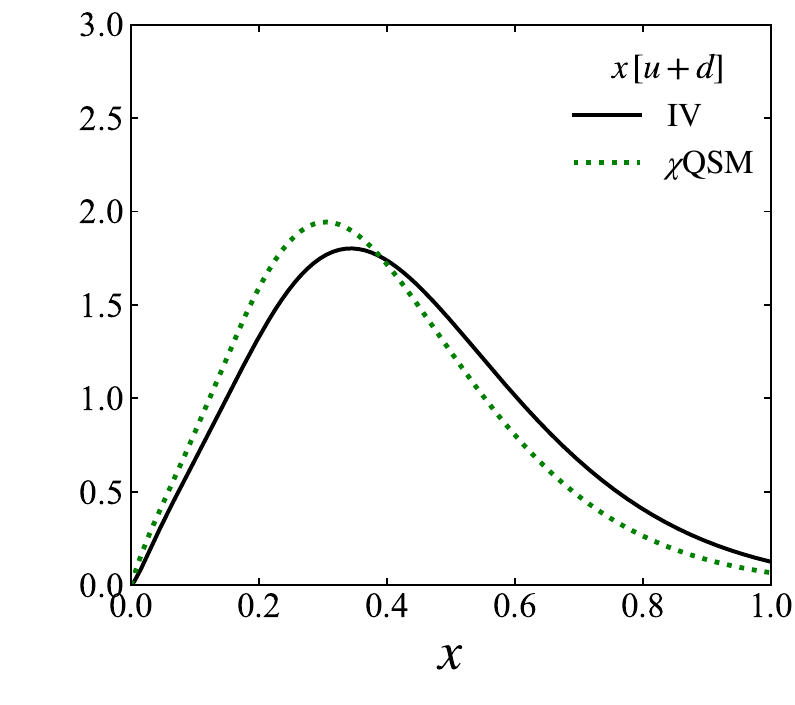}
\includegraphics[width=0.42\textwidth]{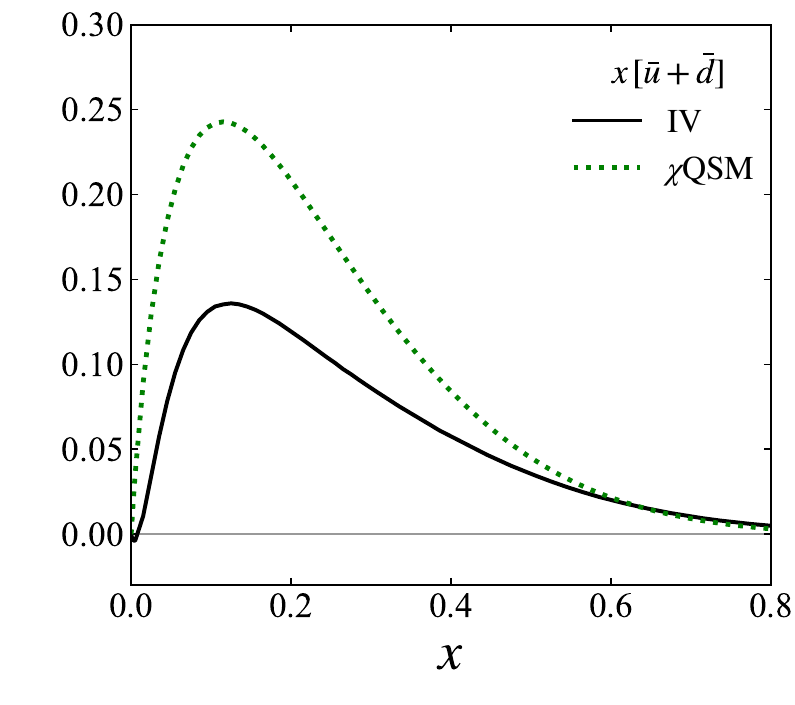}
\caption{Results for the isoscalar unpolarized distributions
  multiplied by $x$ at the low normalization point. The left and right
  panels show the quark distribution $x[u(x)+d(x)]$ and the antiquark
  distribution $x[\ub(x)+\db(x)]$, respectively. The solid curves
  depict the results of the present theory from the instanton vacuum,
  whereas the dotted ones represent those of the $\chi$QSM.}
\label{fig:xunpol}
\end{figure}
Figure~\ref{fig:xunpol} depicts the results for $x[u(x)+d(x)]$ and
$x[\ub(x)+\db(x)]$. The antiquark distribution $x[\ub+\db]$ reaches
its maximum at $x\simeq0.12$ in both theories. The antiquarks carry
$5\,\%$ and $8\,\%$ of the nucleon momentum in the present theory and
in the $\chi$QSM, respectively. The quark distribution of the present
theory extends to larger $x$ than that of the $\chi$QSM, since the
level quarks contribute over a wider range of $x$. Its maximum is
accordingly shifted from $x\simeq0.31$ in the $\chi$QSM to
$x\simeq0.34$.

The distributions are not restricted to $x<1$ in the large $\Nc$
limit, as mentioned in Section~\ref{sec:distdef}. They decrease as
$\exp(-{\rm const}\cdot\Nc x)$ at $x\gg1/\Nc$~\cite{Diakonov:1996sr}
and are therefore small at $x\simeq 1$ for $\Nc=3$. The quark
distribution $u+d$ of the $\chi$QSM drops from $0.33$ at $x=0.8$ to
$0.07$ at $x=1$. The region $x>1$ contributes only $7\times 10^{-3}$
to its integral over all $x$, which is equal to three. The quark
distribution of the present theory decreases more slowly, from $0.51$
at $x=0.8$ to $0.13$ at $x=1$, so that the region $x>1$ contributes
$0.015$.

Large values of $x$ indicate large momenta of the level quarks. At
$x=1$, only the momenta above $M_N-\Elev$ contribute to
Eq.~\eqref{eq:lev_unpol}, i.e., those above $0.84\GeV$ and $0.93\GeV$
in the present theory and in the $\chi$QSM, respectively. The two
thresholds differ from each other, since the nucleon mass is smaller
in the present theory, $M_N=992\MeV$ compared with $1090\MeV$, whereas
$\Elev$ is nearly the same. At the same plus component of the
momentum, $k^+=xM_N$, the level quarks of the present theory
contribute only $3$--$9\,\%$ more per unit $k^+$ for
$k^+=0.5$--$1\GeV$. The quark distribution therefore decreases more
slowly in $x$ mainly because of the smaller nucleon mass. The Dirac
continuum, in contrast, decreases faster than in the $\chi$QSM, since
the coupling of the pion mean field to quarks of large virtuality is
suppressed. It contributes $0.011$ at $x=0.8$ and $1.4\times10^{-3}$
at $x=1$ to $u+d$, whereas the $\chi$QSM gives $0.031$ and
$5.2\times10^{-3}$, respectively. The antiquark distribution remains
small at large $x$ in both theories. It reaches only $6\times 10^{-3}$
and $4\times10^{-3}$ at $x=0.8$ in the present theory and in the
$\chi$QSM, respectively.

\subsection{Isovector polarized distribution}

\begin{figure}[htp]
\centering
\includegraphics[width=7.6cm]{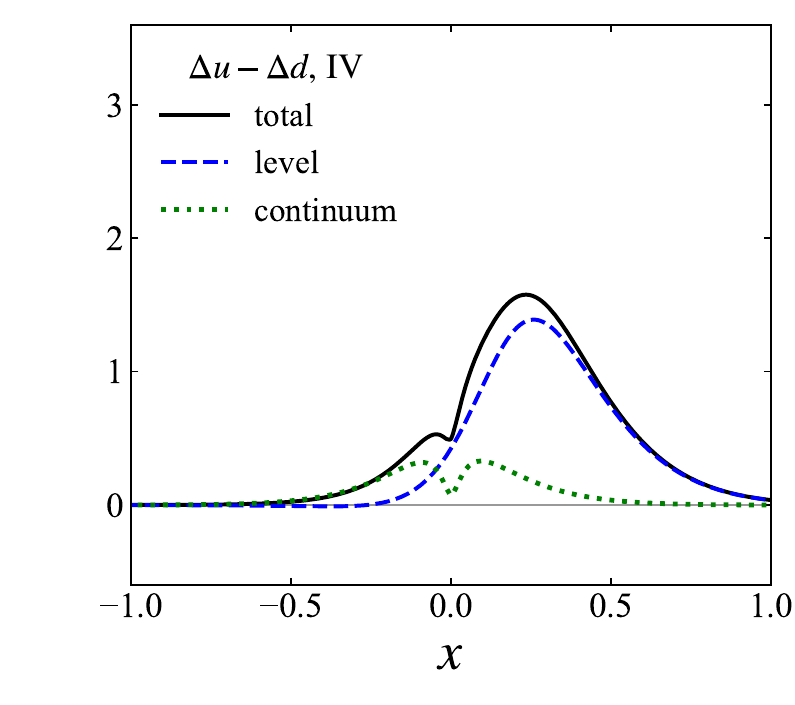}
\includegraphics[width=7.6cm]{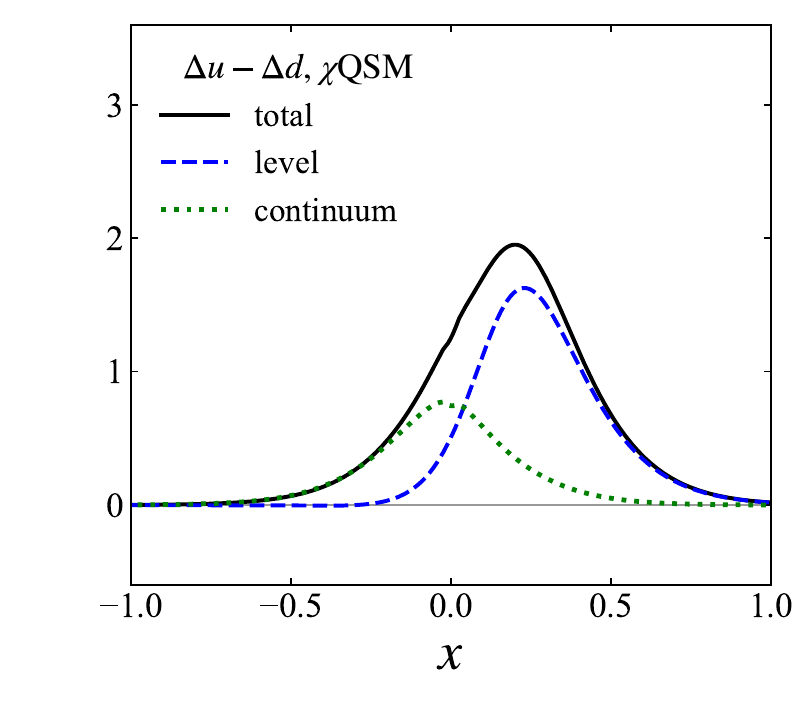}
\caption{Results for the isovector polarized distribution
  $\Delta u(x)-\Delta d(x)$ at the low normalization point. The panels
  and the curves have the same meaning as in Fig.~\ref{fig:unpol}. The
  results at negative $x$ are related to $\Dub(x)-\Ddb(x)$ by
  Eq.~\eqref{eq:antiquarks}. Since the terms of higher order of the
  $\chi$QSM have not converged with the cutoff $k_{\rm max}$ of the
  basis at $|x|<0.015$, the Dirac continuum is interpolated in this
  region by a cubic polynomial, which matches its values and slopes at
  $x=\pm0.015$. The same interpolation is employed in
  Figs.~\ref{fig:xpol} and \ref{fig:inequality}.}
\label{fig:pol}
\end{figure}

The results for the isovector polarized distribution $\Delta
u(x)-\Delta d(x)$ are drawn in Fig.~\ref{fig:pol}. Both the
bound-state level and the Dirac continuum contribute positively at
negative $x$, so that $\Dub(x)-\Ddb(x)>0$. The Dirac continuum yields
nearly the same values at $x$ and $-x$, since it is dominated by the
term of second order, which is exactly even for $\Delta u-\Delta
d$. It is suppressed at small $x$ in the present theory for the same
reason as in the unpolarized distribution, so that it decreases from
its maximum of $0.33$ at $x\simeq 0.1$ to $0.07$ at $x\to0$. The Dirac
continuum of the $\chi$QSM, in contrast, grows toward $x=0$, where it
reaches about $0.7$.

The isovector axial-vector coupling constant in
Eq.~\eqref{eq:bjorken} is obtained in the present theory as
\begin{align} 
g_A^{(3)} = 0.874 ,
\end{align}
to which the level and the Dirac continuum contribute $0.694$ and
$0.180$, respectively. Note that this is the result in the large $\Nc$
limit. The $\chi$QSM yields the corresponding value
$1.099=0.725+0.374$ in the same limit. The level quarks contribute
nearly equally to $g_A^{(3)}$ in the two theories, whereas the Dirac
continuum contributes only about half as much as that of the
$\chi$QSM. These values cannot be compared with the experimental value
$g_A^{(3)}=1.275$~\cite{ParticleDataGroup:2026aaa}, since the
correction of the next order in the $1/\Nc$ expansion is
sizable~\cite{Christov:1995vm, Wakamatsu:1998rx}. We find that this
correction raises $g_A^{(3)}$ to $1.24$ in the present effective
chiral theory from the instanton vacuum, in agreement with the
experimental value within $3\,\%$, whereas it leads to $1.44$ in the
$\chi$QSM, which overestimates the data by about 
$13\,\%$. The corrections are of similar size in the two theories, so
that the difference between the two results arises already in the
large $\Nc$ limit, i.e., mainly from the Dirac continuum. This
comparison is consistent with the overestimate of the Dirac 
continuum in the $\chi$QSM, as mentioned in the previous subsection. 

\begin{figure}[htp]
\centering
\includegraphics[width=0.42\textwidth]{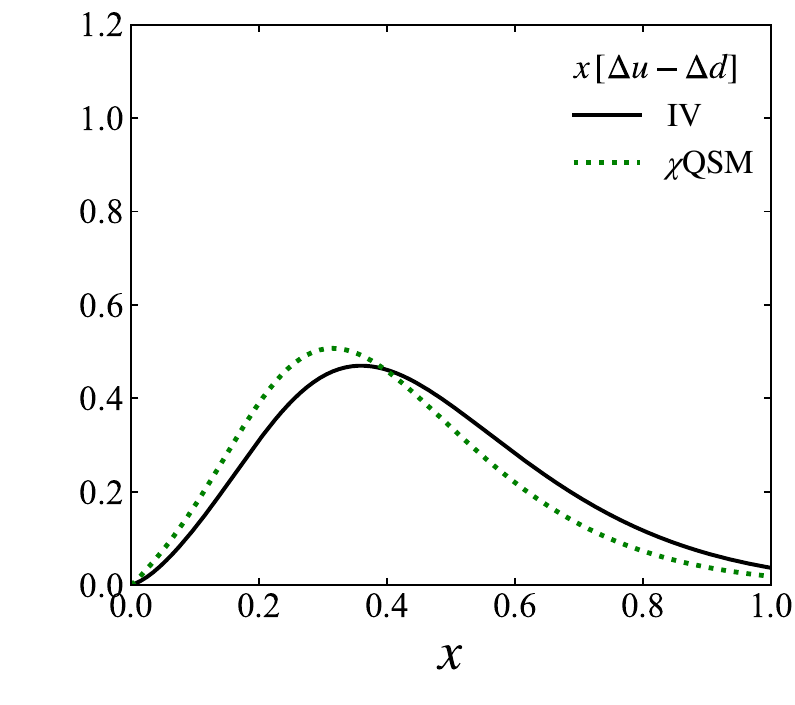}
\includegraphics[width=0.42\textwidth]{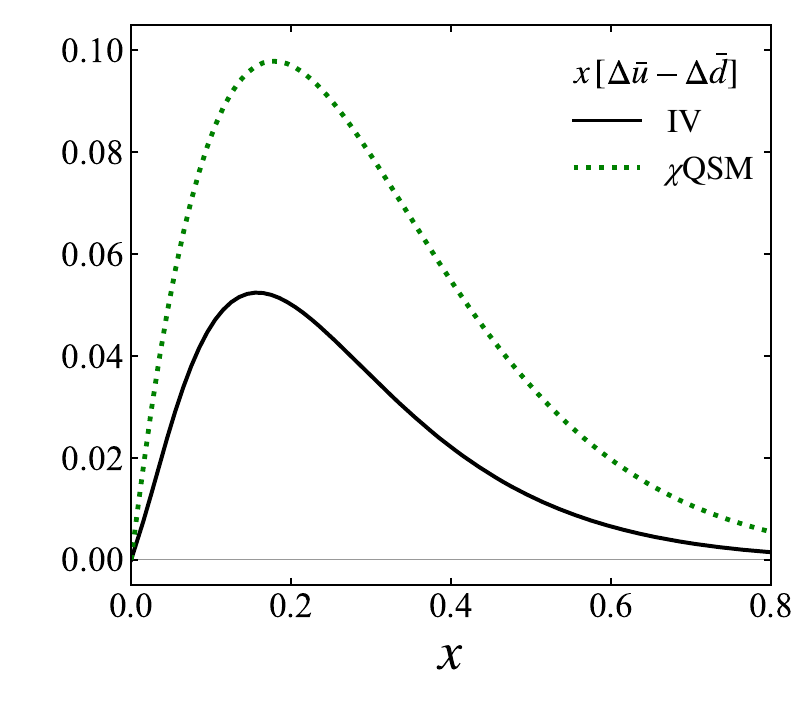}
\caption{Results for the isovector polarized distributions multiplied
  by $x$ at the low normalization point. The left and right panels
  show the quark distribution $x[\Delta u(x)-\Delta d(x)]$ and the
  antiquark distribution $x[\Dub(x)-\Ddb(x)]$, respectively. The
  curves have the same meaning as in Fig.~\ref{fig:xunpol}.}
\label{fig:xpol}
\end{figure}
Figure~\ref{fig:xpol} displays the results for
$x[\Delta u(x)-\Delta d(x)]$ and $x[\Dub(x)-\Ddb(x)]$. The quark
distribution of the present theory reaches its maximum at
$x\simeq0.36$, whereas that of the $\chi$QSM does so at
$x\simeq0.32$. It falls below the latter at small $x$, since the Dirac
continuum is suppressed in this region. The integral of the polarized
antiquark distribution is given by
\begin{align}
\int_0^\infty\!dx\,[\Dub(x)-\Ddb(x)] = 0.119 ,
\end{align}
of which $0.031$ and $0.087$ arise from the level and from the Dirac
continuum, respectively. This value reaches only about half of the
value $0.243$ of the $\chi$QSM. The difference arises again from the
Dirac continuum, which contributes $0.087$ to this integral and
$0.628$ to the number of antiquarks in Eq.~\eqref{eq:nqbar}, whereas
it yields $0.204$ and $1.033$ in the $\chi$QSM, respectively. The
momentum-dependent dynamical quark mass thus reduces these values to
$43\,\%$ for the polarized antiquarks and to $61\,\%$ for the number
of antiquarks. The ratio of its polarized to its unpolarized part
accordingly decreases from $0.20$ to $0.14$.

\subsection{Sum rules}

\begin{table}[htp]
  \caption{Integrals of the distributions over $x$ at the low
  normalization point, obtained in the large $\Nc$ limit and in the
  chiral limit. The integration includes the small parts at $|x|>1$.
  The isovector axial-vector coupling constant $g_A^{(3)}$ is the
  integral of $\Delta u-\Delta d$ over all $x$ in
  Eq.~\eqref{eq:bjorken}. The rows labeled level and continuum list
  the contributions of the bound-state level and of the Dirac
  continuum, respectively. The columns IV and $\chi$QSM contain the
  results of the present theory from the instanton vacuum and of the
  $\chi$QSM with $M=350\MeV$, respectively.}
\label{tab:sumrules}
\centering
\renewcommand{\arraystretch}{1.2}\setlength{\tabcolsep}{9pt}
\begin{tabular}{lcc}
\hline\hline
 & IV & $\chi$QSM \\
\hline
$\int_{-\infty}^{\infty}dx\,(u+d)$ & $3.000$ & $3.000$ \\
$\int_{-\infty}^{\infty}dx\,x(u+d)$ & $1.000$ & $1.000$ \\
\quad level, continuum & $0.818$, $0.181$ & $0.736$, $0.264$ \\
$g_A^{(3)}$ & $0.874$ & $1.099$ \\
\quad level, continuum & $0.694$, $0.180$ & $0.725$, $0.374$ \\
\hline
$\int_0^\infty dx\,(\ub+\db)$ & $0.297$ & $0.712$ \\
\quad level, continuum & $-0.331$, $0.628$ & $-0.321$, $1.033$ \\
$\int_0^\infty dx\,x(\ub+\db)$ & $0.048$ & $0.080$ \\
$\int_0^\infty dx\,(\Dub-\Ddb)$ & $0.119$ & $0.243$ \\
\quad level, continuum & $0.031$, $0.087$ & $0.039$, $0.204$ \\
\hline\hline
\end{tabular}
\end{table}
Table~\ref{tab:sumrules} lists the results for the integrals of the
distributions over $x$. Both theories satisfy the baryon-number sum
rule~\eqref{eq:baryon} exactly. The integral of $\Delta u-\Delta d$
reproduces the right-hand side of the Goldberger--Treiman
relation~\eqref{eq:gt}, evaluated with the profile function, to an
accuracy of $4\times10^{-4}$. The momentum sum
rule~\eqref{eq:momentum} holds to $2\times10^{-4}$ for the
self-consistent profile functions. The remaining deviation is within the precision of the numerical
method, which includes the treatment of the profile function at large
distances. This sum rule
requires both the additional terms of the vertex~\eqref{eq:vertexV}
and the self-consistent profile function, as shown in
Section~\ref{sec:sumrules}. The numerical result therefore verifies
these terms and confirms that the profile function minimizes the
classical mass, even though the momentum dependence of the dynamical
quark mass is turned off for the level quarks. The Dirac continuum
carries $18\,\%$ and $26\,\%$ of the momentum of the nucleon in the
present theory and in the $\chi$QSM, respectively.

\subsection{Positivity bounds in QCD and in the large $\Nc$ limit}

The distributions of quarks with a given helicity are positive, which
implies the positivity condition $|\Delta q(x)|\le q(x)$ for each
flavor. The transversity distributions $\delta q(x)$ satisfy the
Soffer inequality, $q(x) + \Delta q(x) \ge 2\, |\delta
q(x)|$~\cite{Soffer:1994ww}. We combine the positivity conditions for
$u$ and $d$ with the triangle inequality, $|\Delta u-\Delta
d|\le|\Delta u|+|\Delta d|$, and obtain the inequalities for the
quarks and the antiquarks 
\begin{align}
|\Delta u(x)-\Delta d(x)| \le u(x)+d(x) , \hspace{2em}
  |\Dub(x)-\Ddb(x)| \le \ub(x)+\db(x) . 
\label{eq:inequality}
\end{align}
The distributions $u-d$ and $\Delta u+\Delta d$ vanish in the leading
order of the $1/\Nc$ expansion, so that $u=d=\frac12(u+d)$ and
$\Delta u=-\Delta d=\frac12(\Delta u-\Delta d)$. The same relations
hold for the antiquarks. Each of the positivity conditions for $u$ and
$d$ then reduces to Eq.~\eqref{eq:inequality}~\cite{Diakonov:1996sr}. 
Equation~\eqref{eq:inequality} is therefore the complete positivity
condition in this order. Similarly, the Soffer inequalities for $u$
and $d$ combine into $u+d-|\Delta u-\Delta d|\ge2\,|\delta
u-\delta d|$~\cite{Pobylitsa:1996rs}.

Stronger bounds follow from the mean-field description of the nucleon
in the large $\Nc$ limit~\cite{Pobylitsa:2000tt}. The twist-2
distributions $u+d$, $\Delta u-\Delta d$, and $\delta u-\delta d$ are
given by the traces of the same density matrix of the quarks with the
matrices $1$, $-\frac13\gamma_5\tau^3$, and
$\frac13\gamma_5\gamma^1\tau^1$, respectively, where the factor
$\frac13$ arises from the projection onto the nucleon state. Since the
density matrix is positive and the mean field has the spin-flavor
symmetry, the distributions satisfy the bounds
\begin{align}
|\Delta u(x)-\Delta d(x)| \le \tfrac13\,[u(x)+d(x)] , \hspace{2em}
  |\Dub(x)-\Ddb(x)| \le \tfrac13\,[\ub(x)+\db(x)] .
\label{eq:inequality3}
\end{align}
The Soffer inequality takes the form $\frac13\,[u(x)+d(x)]
+[\Delta u(x)-\Delta d(x)] \ge2\,| \delta u(x)-\delta d(x)|$ in this
limit. These bounds hold for both the quarks and the antiquarks and
are preserved by the one-loop evolution in the large $\Nc$
limit~\cite{Pobylitsa:2000tt}. They apply to the leading order of the
$1/\Nc$ expansion, in which the present distributions are computed.

\begin{figure}[htp]
\centering
\includegraphics[width=7.6cm]{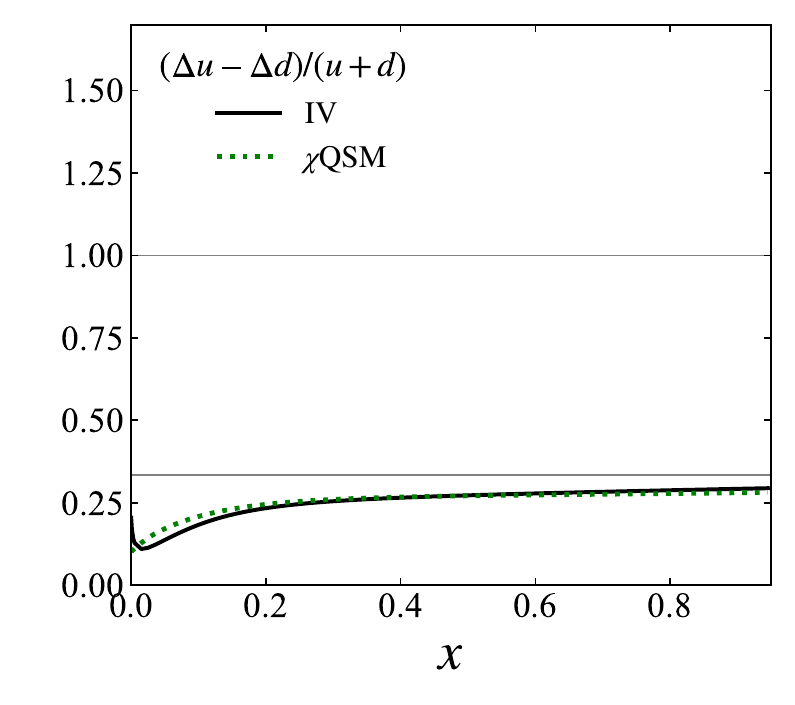}
\includegraphics[width=7.6cm]{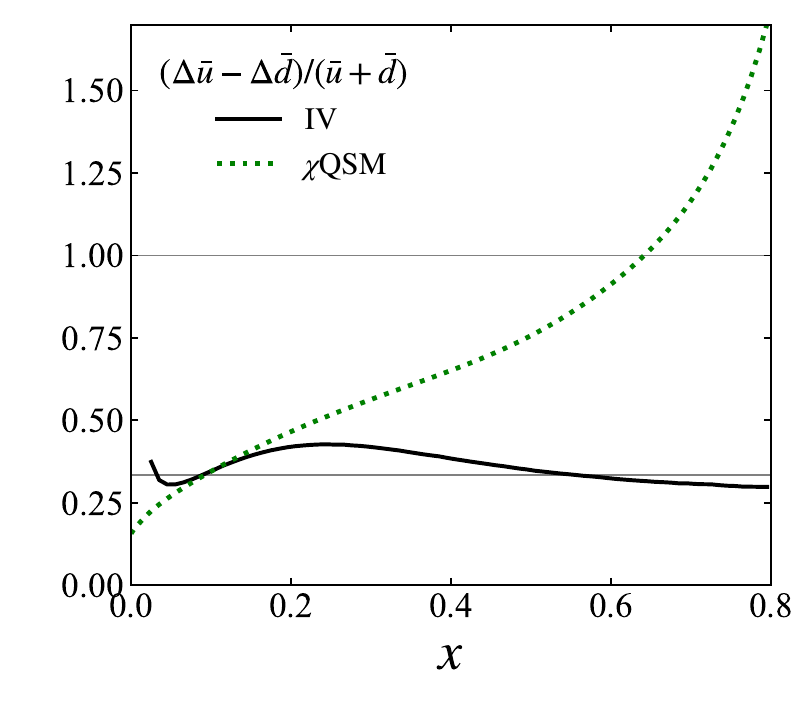}
\caption{Results for the ratio of the isovector polarized distribution
  to the isoscalar unpolarized one at the low normalization point. The
  left and right panels show the ratios for the quarks and for the
  antiquarks, respectively. The solid curves depict the results of the
  present theory from the instanton vacuum, whereas the dotted ones
  represent those of the $\chi$QSM. The horizontal lines indicate the
  upper bounds of unity and $\frac13$ required by the
  inequalities~\eqref{eq:inequality} and \eqref{eq:inequality3},
  respectively. The solid curve for the antiquarks is drawn only in
  the range $0.02<x<0.8$, and its behavior at smaller $x$ is discussed
  in the text.}
\label{fig:inequality}
\end{figure}

In the $\chi$QSM, each quark level satisfies these bounds separately,
since
$|\tau^3(1 + \gamma^0 \gamma^3)\gamma_5|\le1
+ \gamma^0 \gamma^3$ as matrices. The ultraviolet regularization,
however, can violate them~\cite{Pobylitsa:1996rs,
  Schweitzer:2001sr}. The Dirac continuum 
of the present theory is not given by the trace of a positive density
matrix with the matrices $1$ and $-\frac13\gamma_5\tau^3$, since its
vertices~\eqref{eq:vertexV} and \eqref{eq:vertexA} contain the
additional terms. The bounds therefore do not follow from the
construction of the distributions, in contrast to the sum rules. They
hold, however, in QCD in the large $\Nc$ limit and thus provide a
non-trivial test of the results. We do not consider the transversity
distributions in this work. Figure~\ref{fig:inequality} illustrates
the results for the ratios $[\Delta u-\Delta d]/[u+d]$ and
$[\Dub-\Ddb]/[\ub+\db]$.

The quark distributions satisfy both inequalities, since their ratio
does not exceed $0.29$ in either case. The antiquark distribution
$\ub+\db$ of the present theory becomes negative for $x<0.009$, where
the inequality~\eqref{eq:inequality} is violated. The ratio slightly
exceeds the bound~\eqref{eq:inequality3} for $x<0.03$ and for
$0.09<x<0.56$, whereas it remains just below the bound between these
two regions. This excess originates from the level quarks, which
contribute negatively to $\ub+\db$ and positively to $\Dub-\Ddb$. The
Dirac continuum does not compensate them sufficiently at small and
intermediate $x$. Both bounds are satisfied at larger $x$, where the
Dirac continuum dominates and the ratio remains nearly constant at
$0.30$--$0.33$ for $0.56<x<0.8$. The $\chi$QSM violates the
bound~\eqref{eq:inequality3} for $x\gtrsim0.1$ and the
inequality~\eqref{eq:inequality} for $x>0.64$, where the ratio reaches
$1.8$ at $x=0.8$. The Pauli--Villars subtraction causes this
violation, since it is applied to the two distributions in different
ways, whereas each quark level satisfies the bound separately. The
result depends on the form of the subtraction. We apply it only to the
C-even part of $u+d$, as in Ref.~\cite{Weiss:1997rt}. If it is applied
to the whole distribution, the ratio lies in the range $0.30$--$0.49$
in the chiral limit. The antiquarks of the $\chi$QSM were found to
nearly saturate the bound~\eqref{eq:inequality3} in
Ref.~\cite{Schweitzer:2001sr}.

\subsection{Comparison with the method of Ref.~\cite{Diakonov:1997vc}} 
\label{sec:comparison}

The distributions of the $\chi$QSM were previously computed with a
different method~\cite{Diakonov:1997vc, Weiss:1997rt}. We apply this
method to the pion mean field of the $\chi$QSM obtained in
Section~\ref{sec:model} and compare its results with those of the
present method. The earlier method evaluates the distributions as the
sums in Eqs.~\eqref{eq:local_unpol} and \eqref{eq:local} over the
eigenstates of the Hamiltonian in a spherical box, which are obtained
in the basis of Kahana and Ripka~\cite{Kahana:1984be}. Since both
methods evaluate the same distributions, as shown in
Section~\ref{sec:dist}, the differences between their results arise
from the following four steps of the earlier method. Each step
involves a choice that is not fixed by the model.

\begin{figure}[htp]
\centering
\includegraphics[width=8.cm]{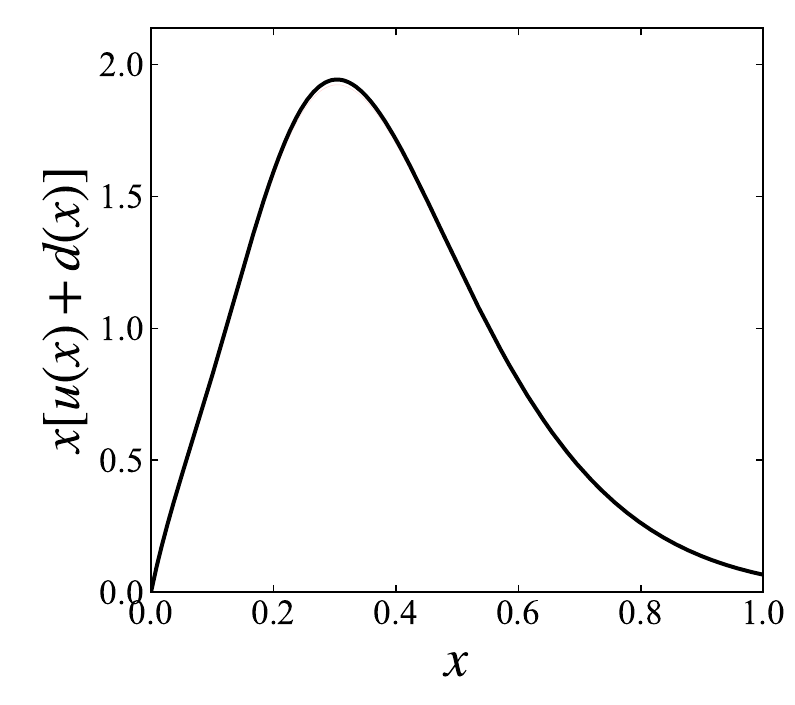}
\includegraphics[width=8.cm]{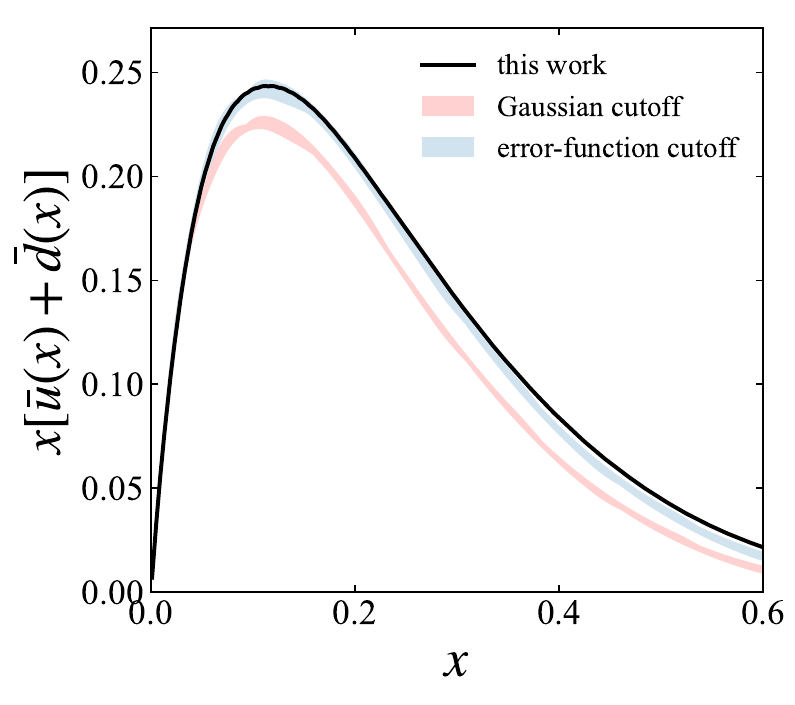}\\
\includegraphics[width=8.cm]{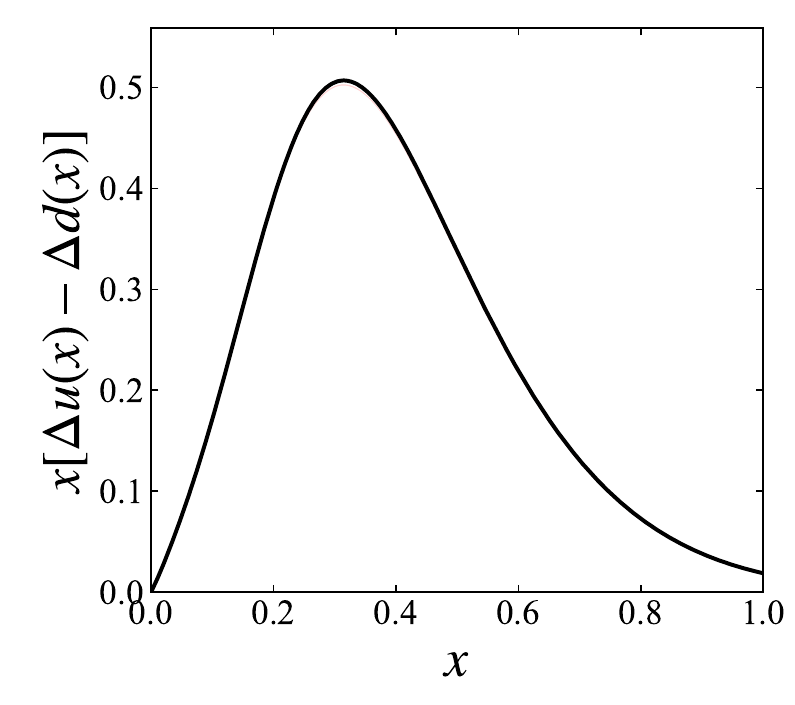}
\includegraphics[width=8.cm]{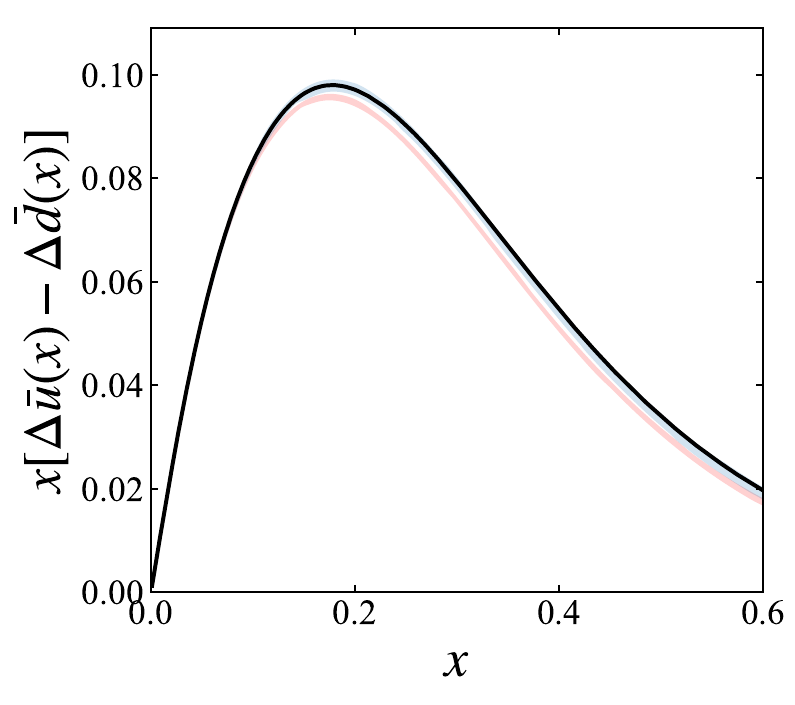}
\caption{Results for the distributions of the $\chi$QSM in the chiral
  limit, obtained with two methods for the pion mean field in the box
  of Section~\ref{sec:model}. The bands represent the results of the
  method of Ref.~\cite{Diakonov:1997vc}, whereas the solid curves
  depict those of the present method. The left panels show the quark
  distributions $x[u(x)+d(x)]$ in the upper row and
  $x[\Delta u(x)-\Delta d(x)]$ in the lower row. The right panels show
  the corresponding antiquark distributions, $x[\ub(x)+\db(x)]$ and
  $x[\Dub(x)-\Ddb(x)]$. The bands cover the ranges of the results of
  the steps (i)--(iv) with the cutoff of $12\GeV$ on the momenta of
  the basis. The red and blue bands correspond to the energy cutoff of
  a Gaussian form and of an error-function form, respectively, which
  is extrapolated from $E_{\rm max}=4$--$10M$. The width of the
  smearing is $\gamma=0.1$, and the deconvolution is performed with
  $c=4$--$7$.}
\label{fig:lmcmp}
\end{figure}

\begin{itemize}
\item[(i)] We sum the quark distributions over the occupied states and
  the antiquark distributions over the non-occupied states. Each sum
  is thus used only in the region of $x$ where the vacuum does not
  contribute, so that no vacuum subtraction is needed. The sums over
  the Dirac continuum include the Pauli--Villars subtraction.
  Reference~\cite{Diakonov:1997vc} applies it to the whole
  distribution, in which case the two sums are equivalent at all $x$.
  In a finite box, however, each sum exhibits structures caused by the
  discrete states in the other region, where the vacuum has to be
  subtracted. They appear near $|x|\simeq0.3$ and disappear only in
  larger boxes~\cite{Ossmann:2005bbo}. Reference~\cite{Weiss:1997rt}
  and this work subtract the regulator only from the C-even part of
  $u+d$. The two sums differ in this case by a finite term, which
  remains when the cutoff on the states is removed. In this limit, it
  is given by~\cite{Diakonov:1997vc}
  \begin{align}
  A(x)=\frac{\Nc M_N M^2}{2\pi^2}\int\!\frac{d^3q}{(2\pi)^3}\,
    \big[C^2(q)+S^2(q)\big] \ln\frac{|xM_N+q^3|}{|xM_N|} ,
  \label{eq:anomaly}
  \end{align}
  where $C$ and $S$ are defined in Eq.~\eqref{eq:CS}. This term is of
  second order in $\Delta W$, even in $x$, and proportional to $M^2$.
  It cancels with the same term of the regulator only if both are
  evaluated in the same representation, as in the subtraction applied
  to the whole distribution. Each sum therefore agrees with our result
  in the region of $x$ where it is used and differs from it by
  $\pm A(x)$ in the other region. The subtraction is applied to the
  whole of $\Delta u-\Delta d$, for which the two sums are equivalent.
  Each state is weighted with an energy cutoff $R(E_n)$, so that the
  sums do not depend on the truncation of the basis. This cutoff is a
  smooth function such as $\exp(-E_n^2/E_{\rm max}^2)$ or a step
  function at $|E_n|=E_{\rm max}$ smoothed by an error function. The
  sums are computed for several values of $E_{\rm max}$.

\item[(ii)] Since the momenta of the basis are discrete in the box,
  the sums over the states are discontinuous functions of
  $x$~\cite{Diakonov:1997vc}. They are therefore smeared in $x$ with
  the Gaussian $\exp(-x^2/\gamma^2)/(\sqrt{\pi}\,\gamma)$ of the width
  $\gamma=0.1$~\cite{Diakonov:1997vc}. The smearing changes the
  distributions in two ways. First, it replaces the discontinuity of
  $u+d$ at $x=0$ by a continuous change over a region of the width of
  order $\gamma$. The positive values at $x>0$ are thereby carried
  over to negative $x$, so that the smeared antiquark distribution
  becomes negative in this region and violates the positivity. Second,
  it changes a distribution $f(x)$ in the regions where it is smooth
  by $(\gamma^2/4)\,f''(x)$ to leading order in $\gamma$. It therefore
  lowers the maxima and raises the tails. Both changes remain in the
  results unless the smearing is removed, as will be done in step (iv).

\item[(iii)] The energy cutoff is removed from the smeared sums by a
  fit in inverse powers of $E_{\rm max}$ at each $x$. Since the sums
  with the energy cutoff approach their limit slowly, the
  extrapolation depends on the form of $R(E_n)$. The sums with the
  Gaussian cutoff approach the limit even more slowly than the inverse
  powers employed in the fit.

\item[(iv)] Since the distribution $u+d$ is discontinuous at $x=0$,
  the smearing near $x=0$ is removed by a deconvolution. The Fourier
  transform of the smeared distribution is divided by that of the
  Gaussian up to the argument $t_c=c/\gamma$ and is continued beyond
  $t_c$ by the transform of a step function at $x=0$. The smearing
  multiplies the transform by the same Gaussian, so that the result
  depends on $\gamma$ and $c$ only in the combination $t_c$, which
  determines the resolution in $x$. A larger $c$ thus has the same
  effect as a smaller $\gamma$. Reference~\cite{Diakonov:1997vc} takes
  $c\simeq1$, for which the resolution is not better than that of the
  smearing. The result oscillates about the exact distribution in this
  case, and the antiquark distribution becomes negative at larger $x$
  for most values of $c$ near unity. A finer resolution reduces the
  oscillation but is limited by the box. The momenta of the states in
  a box of radius $D$ are spaced by $\pi/D$, which corresponds to
  $\pi/(DM_N)$ in $x$. The deconvolution therefore reproduces the
  structures of the discrete states for $t_c\gtrsim2DM_N$. It also
  amplifies small errors of the smeared input by factors up to
  $e^{c^2/4}$ at a fixed $\gamma$. The values $c=4$--$7$ satisfy both
  limits for our sums. We use these values in Fig.~\ref{fig:lmcmp} and
  apply the deconvolution at all $x$, which extends the procedure of
  Ref.~\cite{Diakonov:1997vc}. Even if the smeared distribution is
  known exactly, the deconvolution underestimates the discontinuity of
  $u+d$ at $x=0$. The term of second order approaches its limiting
  values at $x\to0^\pm$ as $b\,x\ln|x|$ with $b>0$, as will be shown
  in Appendix~\ref{app:second}. The magnitude of $u+d$ therefore
  decreases with an infinite slope on both sides of $x=0$, whereas the
  continuation beyond $t_c$ assumes a step function. The resulting
  deficit is $\pi b/t_c$ in the leading order and thus decreases only
  as $1/t_c$, so that it cannot be removed within the two limits on
  $c$. It is confined to the region $|x|\lesssim1/t_c$, where the
  antiquark distribution obtained by this procedure is too small. The distribution
  $\Delta u-\Delta d$ is deconvolved with the same values of $c$ at
  all $x$ but without the step function, since it is continuous at
  $x=0$. Its term of second order contains no term $x\ln|x|$, so that
  this limitation does not arise. 
\end{itemize}

The four steps are carried out in the box of Section~\ref{sec:model}
with $x=k^+/M_N$ and the nucleon mass of Table~\ref{tab:meanfield}.
Our implementation reproduces the distributions of
Ref.~\cite{Diakonov:1997vc} within $10\,\%$ as well as its value of
$g_A^{(3)}$, when the profile function and the parameters of that work
are employed. Figure~\ref{fig:lmcmp} compares the results of the
earlier method with those of the present one. The remaining difference
arises mainly from the form of the energy cutoff. The bands of the
Gaussian cutoff lie mostly below our results for the antiquarks,
whereas those of the error-function cutoff approach them much more
closely. The unpolarized and polarized quark distributions agree
closely with ours.

The present method requires none of these steps. It computes the
distributions at each value of $x$, so that neither a smearing nor a
deconvolution is needed. The discontinuity of $u+d$ at $x=0$ in the
$\chi$QSM is thus obtained without a deconvolution. The integral over
the frequency at fixed $k^+$ corresponds to the average of the sums
over the occupied and the non-occupied states, in which $A(x)$
cancels. The term $A(x)$ arises in each of these sums from the term of
second order in $\Delta W$, which we compute exactly. Since this term
is odd in $x$, a choice of the representation is not required, and the
result does not depend on the Pauli--Villars subtraction for the
removal of $A(x)$. The effective chiral theory from the instanton
vacuum requires no such subtraction. The integral over the frequency
converges without an energy cutoff. The term of second order is
obtained in a closed form for a constant dynamical quark mass, as will
be shown in Appendix~\ref{app:second}. The only truncation concerns
the basis for the terms of higher order and is removed by an
extrapolation in $1/k_{\rm max}^2$. The first moment of $u+d$ then
agrees with the sum over the eigenstates in the box within the
accuracy of this extrapolation.

\section{Summary and conclusions}
\label{sec:summary}

In the present work, we investigated the isoscalar unpolarized and the
isovector polarized quark distributions of the nucleon in the large
$\Nc$ limit within the effective chiral theory from the instanton
vacuum. The dynamical quark mass depends on the quark momentum in this
theory, so that no regularization is required. We compared the results
with those of the $\chi$QSM, in which the dynamical quark mass is
constant and the Pauli--Villars regularization is employed. Since the
bound-state level is computed with a constant dynamical quark mass in
both cases, the comparison shows the effect of the momentum dependence
on the Dirac continuum.

We first derived the expressions for the distributions with the
momentum-dependent dynamical quark mass. The Hamiltonian of the Dirac
continuum depends on the energy, and the vertices of the twist-2
operators contain additional terms with the derivative of the form
factor, which are fixed by the Ward identities. These terms ensure the
baryon-number sum rule, the momentum sum rule, and the Bjorken sum
rule. The momentum sum rule requires in addition the self-consistent
pion mean field, and the axial Ward identity turns into the
Goldberger--Treiman relation in the chiral limit. The numerical
results satisfy these relations within $4\times10^{-4}$.

We then developed a method to compute the Dirac continuum as an
integral over the Euclidean frequency at a fixed plus component of the
quark momentum, $k^+=k^0+k^3$. The quark propagator is expanded around
the vacuum in powers of $\Delta W=\gamma^0(U^{\gamma_5}-1)$, which
contains all orders of the pion field. The term of first order
vanishes, the term of second order is evaluated exactly in momentum
space, and the terms of higher order are summed in a finite basis. The
distributions of the level quarks follow from their wave function in
momentum space. This method requires neither an energy cutoff nor a
smearing in $x$. It also avoids the ambiguities of the method of
Ref.~\cite{Diakonov:1997vc} in the $\chi$QSM, for which the quark
distributions of the two methods agree closely.

The momentum-dependent dynamical quark mass suppresses the coupling of
the pion mean field to quarks of large virtuality. Since the
virtuality grows as $1/x$ at small $x$, the term of second order in
the Dirac continuum vanishes at $x\to0$, whereas the Dirac continuum
of the $\chi$QSM is discontinuous at $x=0$ and depends on the
regularization. The Dirac continuum contributes to the number of
antiquarks and to the integral of the polarized antiquark distribution
by only $61\,\%$ and $43\,\%$ of the values in the $\chi$QSM,
respectively. The number of antiquarks thus decreases from $0.712$ to
$0.297$, and the integral of $\Dub-\Ddb$ from $0.243$ to $0.119$.
Since the coupling remains constant in the $\chi$QSM, the Dirac
continuum seems overestimated in this model.

The level quarks contribute to the antiquark distributions nearly
equally in both cases. Since the momentum dependence of the dynamical
quark mass is turned off for the level quarks, the Dirac continuum
does not compensate their negative contribution to $\ub+\db$ in the
narrow region $x<0.009$. The ratio of the polarized to the unpolarized
antiquark distribution slightly exceeds the bound of one third in the
large $\Nc$ limit for $x<0.03$ and for $0.09<x<0.56$ and satisfies it
at larger $x$. The $\chi$QSM violates this bound for $x\gtrsim0.1$ and
even the inequality $|\Dub-\Ddb|\le\ub+\db$ for $x>0.64$, which is
caused by the Pauli--Villars subtraction.

The quark distribution is broader than that of the $\chi$QSM and
extends further beyond $x=1$, mainly because of the smaller nucleon
mass. The level quarks and the Dirac continuum carry $82\,\%$ and
$18\,\%$ of the nucleon momentum, respectively, whereas the
corresponding fractions in the $\chi$QSM are $74\,\%$ and $26\,\%$.

The isovector axial-vector coupling constant in the large $\Nc$ limit
is obtained as $g_A^{(3)}=0.874$, whereas the $\chi$QSM yields
$1.099$. The difference arises mainly from the Dirac continuum. The
correction of the next order in the $1/\Nc$ expansion raises these
values to $1.24$ and $1.44$, respectively. The result of the effective
chiral theory from the instanton vacuum thus agrees with the
experimental value $1.275$ within $3\,\%$, whereas the $\chi$QSM
overestimates it by about $13\,\%$. This correction will be discussed
in a separate paper.

The present method can be applied to the distributions that appear
first in the next-to-leading order of the $1/\Nc$ expansion, such as
the flavor asymmetry of the unpolarized antiquarks,
$\db(x)-\ub(x)$. Their terms of first order in the angular velocity
involve the quark propagator at a single frequency. The correction of
the same order to $\Delta u(x)-\Delta d(x)$ arises from the commutator
of the collective operators and involves the quark propagator at two
frequencies, which requires an extension of the representation at
fixed $k^+$. A comparison with the global analyses of the parton
distributions requires these corrections, the physical pion mass, and
the QCD evolution of the distributions. The corresponding
investigation is under way.

\begin{acknowledgments}
The authors are grateful to Y. Choi and J.-Y. Kim for fruitful
discussions. The present work was supported by the National Research
Foundation of Korea (NRF) grants funded by the Korea government
(MSIT), No.~RS-2023-00210298 (H.-D.S.) and No.~RS-2025-00513982
(H.-Ch.K. and H.-J.L.). 
\end{acknowledgments}

\appendix

\section{Term of second order in $\Delta W$}
\label{app:second}

We present the explicit expression of the term of second order in
$\Delta W=\gamma^0(U^{\gamma_5}-1)$ in the
expansion~\eqref{eq:expansion}, which provides the main part of the
Dirac continuum. The Fourier transform of $\Delta W$,
$\Delta\widetilde W(\bm{q})$, is determined by the functions $C(q)$
and $S(q)$ of Eq.~\eqref{eq:CS}. The trace~\eqref{eq:order2} at a
given frequency is written in momentum space as
\begin{align}
T_\Gamma^{(2)}(p_\parallel,\omega) = M^2\!\int\!\frac{d^2p_\perp}{(2\pi)^3}\int\!\frac{d^3q}{(2\pi)^3}\;
\tr\left[ \mathcal{E}_\Gamma(\bm{p})\,\Delta\widetilde W(-\bm{q})\,D(\bm{p}+\bm{q})\,
\Delta\widetilde W(\bm{q})\right]_{p^3=p_\parallel} ,
\label{eq:second}
\end{align}
where $p_\parallel=xM_N$. The operator $D=F\tilde G_0F$ is evaluated
at the momentum $\bm{p}+\bm{q}$, and all propagators and form factors
contain the shifted momentum of Eq.~\eqref{eq:virtuality}. The trace
over isospin leaves the combinations $C^2+S^2$ and $C^2-S^2$ in the
isoscalar unpolarized distribution and the combination
$\hat q^3\,C\,S$ in the isovector polarized one. Only the momenta with
$|q^3|>|x|M_N$ and with $q^3$ of the sign opposite to that of $x$
contribute to Eq.~\eqref{eq:second}. The singularities of the
integrand lie in one half-plane of the complex frequency for all other
momenta, so that the integral over the frequency vanishes. The
integrals in Eq.~\eqref{eq:second} and that over the frequency are
computed numerically. The integrals over the frequency and the
transverse momentum can be performed analytically for a constant
dynamical quark mass with the Pauli--Villars subtraction. The
contributions of the term of second order to the two distributions are
then given by
\begin{align}
u(x)+d(x) &= {\rm sign}(x)\,\frac{M_N}{2\pi^2}\int_{|x|M_N}^\infty\!dq\,q^2\int_{|x|M_N/q}^1\!d\zeta\,
\big[C^2(q)\,W_\sigma+S^2(q)\,W_\pi\big] , \nonumber\\
\Delta u(x)-\Delta d(x) &= -\frac{M_N}{3\pi^2}\int_{|x|M_N}^\infty\!dq\,q^2\,C(q)\,S(q)\int_{|x|M_N/q}^1\!d\zeta\;\zeta\,W_A ,
\label{eq:closed}
\end{align}
where $\zeta=|q^3|/q$ and $\xi=|x|M_N/|q^3|$. The kernels are defined
as $W_i=(\Nc M^2/4\pi^2)\,K_i$ with
\begin{align}
K_\sigma = L+(1-2\xi)^2R , \hspace{1.5em} K_\pi = L+R , \hspace{1.5em} K_A = L-(1-2\xi)R ,
\end{align}
where $L=\ln[(M_{\rm PV}^2+a)/(M^2+a)]$,
$R=M^2/(M^2+a)-M_{\rm PV}^2/(M_{\rm PV}^2+a)$, and $a=\xi(1-\xi)q^2$.
We employ these expressions for the $\chi$QSM.

The behavior of $u+d$ at small $x$ follows from
Eq.~\eqref{eq:closed}. The kernels at $\xi=0$ are
$W_\sigma=W_\pi=F_\pi^2$ for all $q$, which yields the discontinuity
at $x=0$. Their derivatives with respect to $\xi$ at $\xi=0$ coincide
and are given by
\begin{align}
\frac{\partial W_\sigma}{\partial\xi}\bigg|_{\xi=0}
= \frac{\partial W_\pi}{\partial\xi}\bigg|_{\xi=0}
= -\frac{\Nc}{2\pi^2}\left(1-\frac{M^2}{M_{\rm PV}^2}\right) q^2 .
\label{eq:slope}
\end{align}
Since $\xi=|x|M_N/(q\zeta)$, the integral of this term over $\zeta$
from $|x|M_N/q$ to unity is logarithmic in $|x|$. The distribution at
small $x$ thus takes the form
\begin{align}
u(x)+d(x) = {\rm sign}(x)\,\frac{F_\pi^2M_N}{2\pi^2}
\int_0^\infty\!dq\,q^2\,\big[C^2(q)+S^2(q)\big] + b\,x\ln|x| + O(x) ,
\label{eq:smallx}
\end{align}
where the coefficient of the logarithmic term is
\begin{align}
b = \frac{\Nc M_N^2}{4\pi^4}\left(1-\frac{M^2}{M_{\rm PV}^2}\right)
\int_0^\infty\!dq\,q^3\,\big[C^2(q)+S^2(q)\big] .
\label{eq:bcoef}
\end{align}
Since $b$ is positive, the magnitude of $u+d$ decreases with an
infinite slope on both sides of $x=0$. The kernel $W_A$ has a vanishing
derivative at $\xi=0$, so that the term of second order in
$\Delta u-\Delta d$ contains no term $x\ln|x|$.

Equation~\eqref{eq:second} is exact in the momentum of the pion mean
field and of second order in the amplitude of $\Delta W$, whereas the
gradient expansion is of leading order in the momentum and of all
orders in the amplitude. For a constant dynamical quark mass, the
expansion of the propagator in the derivatives of the pion mean field
yields the interpolation formula of Ref.~\cite{Diakonov:1996sr} at
second order. This formula agrees with Eq.~\eqref{eq:second} to second
order in the pion field and contains only the chirally invariant
combination
$C^2+S^2=\frac12\tr[\widetilde U(\bm{q})\widetilde U^\dagger(\bm{q})]$,
where $\widetilde U$ denotes the Fourier transform of $U-1$. Both
expressions reduce at small momenta of the pion mean field and fixed
$\xi$ to the leading term of the gradient
expansion~\cite{Diakonov:1996sr}, which is given by
\begin{align}
u(x)+d(x)={\rm
  sign}(x)\,F_\pi^2M_N\!\int\!\frac{d^3q}{(2\pi)^3}\;\theta(|q^3|-|x|M_N)\, 
\big[C^2(q)+S^2(q)\big] .
\label{eq:gradient}
\end{align}
The kernel of Eq.~\eqref{eq:gradient} does not depend on $\xi$. This
form follows from Eq.~\eqref{eq:closed} for $q\to0$, where
$W_\sigma=W_\pi=F_\pi^2$. With the momentum-dependent dynamical quark
mass, the kernels of Eq.~\eqref{eq:second} depend on $\xi$ and vanish
for $\xi\to0$, i.e., when the plus component of the quark momentum is
small compared with $|q^3|$. This property causes the suppression of
the Dirac continuum at small $x$ discussed in
Section~\ref{sec:results}.

\bibliography{refs}

@article{NewMuon:1991hlj,
    author = "Amaudruz, P. and others",
    collaboration = "New Muon",
    title = "{The Gottfried sum from the ratio F2(n) / F2(p)}",
    reportNumber = "CERN-PPE-91-05",
    doi = "10.1103/PhysRevLett.66.2712",
    journal = "Phys. Rev. Lett.",
    volume = "66",
    pages = "2712--2715",
    year = "1991"
}

@article{NuSea:2001idv,
    author = "Towell, R. S. and others",
    collaboration = "NuSea",
    title = "{Improved measurement of the anti-d / anti-u asymmetry in the nucleon sea}",
    eprint = "hep-ex/0103030",
    archivePrefix = "arXiv",
    reportNumber = "FERMILAB-PUB-01-487-E",
    doi = "10.1103/PhysRevD.64.052002",
    journal = "Phys. Rev. D",
    volume = "64",
    pages = "052002",
    year = "2001"
}

@article{SeaQuest:2021zxb,
    author = "Dove, J. and others",
    collaboration = "SeaQuest",
    title = "{The asymmetry of antimatter in the proton}",
    eprint = "2103.04024",
    archivePrefix = "arXiv",
    primaryClass = "hep-ph",
    reportNumber = "FERMILAB-PUB-21-073-E",
    doi = "10.1038/s41586-021-03282-z",
    journal = "Nature",
    volume = "590",
    number = "7847",
    pages = "561--565",
    year = "2021",
    note = "[Erratum: \href{https://doi.org/10.1038/s41586-022-04707-z}{Nature \textbf{604}, E26 (2022)}]"
}

@article{HERMES:2004zsh,
    author = "Airapetian, A. and others",
    collaboration = "HERMES",
    title = "{Quark helicity distributions in the nucleon for up, down, and strange quarks from semi-inclusive deep-inelastic scattering}",
    eprint = "hep-ex/0407032",
    archivePrefix = "arXiv",
    reportNumber = "DESY-04-107",
    doi = "10.1103/PhysRevD.71.012003",
    journal = "Phys. Rev. D",
    volume = "71",
    pages = "012003",
    year = "2005"
}

@article{COMPASS:2010hwr,
    author = "Alekseev, M. G. and others",
    collaboration = "COMPASS",
    title = "{Quark helicity distributions from longitudinal spin asymmetries in muon-proton and muon-deuteron scattering}",
    eprint = "1007.4061",
    archivePrefix = "arXiv",
    primaryClass = "hep-ex",
    reportNumber = "CERN-PH-EP-2010-023",
    doi = "10.1016/j.physletb.2010.08.034",
    journal = "Phys. Lett. B",
    volume = "693",
    pages = "227--235",
    year = "2010"
}

@article{STAR:2014afm,
    author = "Adamczyk, L. and others",
    collaboration = "STAR",
    title = "{Measurement of longitudinal spin asymmetries for weak boson production in polarized proton-proton collisions at RHIC}",
    eprint = "1404.6880",
    archivePrefix = "arXiv",
    primaryClass = "nucl-ex",
    doi = "10.1103/PhysRevLett.113.072301",
    journal = "Phys. Rev. Lett.",
    volume = "113",
    pages = "072301",
    year = "2014"
}

@article{STAR:2018fty,
    author = "Adam, Jaroslav and others",
    collaboration = "STAR",
    title = "{Measurement of the longitudinal spin asymmetries for weak boson production in proton-proton collisions at $\sqrt{s}$ = 510 GeV}",
    eprint = "1812.04817",
    archivePrefix = "arXiv",
    primaryClass = "hep-ex",
    doi = "10.1103/PhysRevD.99.051102",
    journal = "Phys. Rev. D",
    volume = "99",
    number = "5",
    pages = "051102",
    year = "2019"
}

@article{Diakonov:1987ty,
    author = "Diakonov, Dmitri and Petrov, V. Yu. and Pobylitsa, P. V.",
    title = "{A Chiral Theory of Nucleons}",
    reportNumber = "LENINGRAD-87-1297",
    doi = "10.1016/0550-3213(88)90443-9",
    journal = "Nucl. Phys. B",
    volume = "306",
    pages = "809",
    year = "1988"
}

@article{Christov:1995vm,
    author = "Christov, Chr. V. and Blotz, A. and Kim, Hyun-{\relax Ch}ul and Pobylitsa, P. and Watabe, T. and Meissner, T. and Ruiz Arriola, E. and Goeke, K.",
    title = "{Baryons as nontopological chiral solitons}",
    eprint = "hep-ph/9604441",
    archivePrefix = "arXiv",
    reportNumber = "RUB-TPII-32-95",
    doi = "10.1016/0146-6410(96)00057-9",
    journal = "Prog. Part. Nucl. Phys.",
    volume = "37",
    pages = "91--191",
    year = "1996"
}

@article{Diakonov:1996sr,
    author = "Diakonov, Dmitri and Petrov, V. and Pobylitsa, P. and Polyakov, Maxim V. and Weiss, C.",
    title = "{Nucleon parton distributions at low normalization point in the large N(c) limit}",
    eprint = "hep-ph/9606314",
    archivePrefix = "arXiv",
    reportNumber = "RUB-TPII-9-96",
    doi = "10.1016/S0550-3213(96)00486-5",
    journal = "Nucl. Phys. B",
    volume = "480",
    pages = "341--380",
    year = "1996"
}

@article{Diakonov:1997vc,
    author = "Diakonov, Dmitri and Petrov, V. Yu. and Pobylitsa, P. V. and Polyakov, Maxim V. and Weiss, C.",
    title = "{Unpolarized and polarized quark distributions in the large N(c) limit}",
    eprint = "hep-ph/9703420",
    archivePrefix = "arXiv",
    reportNumber = "NORDITA-97-24-P, RUB-TPII-3-97",
    doi = "10.1103/PhysRevD.56.4069",
    journal = "Phys. Rev. D",
    volume = "56",
    pages = "4069--4083",
    year = "1997"
}

@misc{Weiss:1997rt,
    author = "Weiss, C. and Goeke, K.",
    title = "{Selfconsistent calculation of parton distributions at low normalization point in the chiral quark soliton model}",
    eprint = "hep-ph/9712447",
    archivePrefix = "arXiv",
    reportNumber = "RUB-TPII-12-97",
    month = "12",
    year = "1997"
}

@article{Pobylitsa:1998tk,
    author = "Pobylitsa, P. V. and Polyakov, Maxim V. and Goeke, K. and Watabe, T. and Weiss, C.",
    title = "{Isovector unpolarized quark distribution in the nucleon in the large N(c) limit}",
    eprint = "hep-ph/9804436",
    archivePrefix = "arXiv",
    reportNumber = "RUB-TPII-4-98",
    doi = "10.1103/PhysRevD.59.034024",
    journal = "Phys. Rev. D",
    volume = "59",
    pages = "034024",
    year = "1999"
}

@article{Wakamatsu:1998rx,
    author = "Wakamatsu, M. and Kubota, T.",
    title = "{Chiral symmetry and the nucleon spin structure functions}",
    eprint = "hep-ph/9809443",
    archivePrefix = "arXiv",
    doi = "10.1103/PhysRevD.60.034020",
    journal = "Phys. Rev. D",
    volume = "60",
    pages = "034020",
    year = "1999"
}

@inproceedings{Dressler:1998zi,
    author = "Dressler, B. and Goeke, K. and Pobylitsa, P. V. and Polyakov, Maxim V. and Watabe, T. and Weiss, C.",
    title = "{Flavor asymmetry of polarized and unpolarized sea quark distributions in the large N(c) limit}",
    booktitle = "{11th International Conference on Problems of Quantum Field Theory}",
    eprint = "hep-ph/9809487",
    archivePrefix = "arXiv",
    reportNumber = "RUB-TPII-15-98",
    month = "7",
    year = "1998"
}

@article{Dressler:1999zg,
    author = "Dressler, B. and Goeke, K. and Polyakov, Maxim V. and Weiss, C.",
    title = "{Flavor asymmetry of polarized anti-quark distributions and semiinclusive DIS}",
    eprint = "hep-ph/9909541",
    archivePrefix = "arXiv",
    reportNumber = "RUB-TPII-12-99",
    doi = "10.1007/s100520050741",
    journal = "Eur. Phys. J. C",
    volume = "14",
    pages = "147--157",
    year = "2000"
}

@article{Goeke:2000wv,
    author = "Goeke, K. and Pobylitsa, P. V. and Polyakov, Maxim V. and Schweitzer, P. and Urbano, D.",
    title = "{Quark distribution functions in the chiral quark soliton model: Cancellation of quantum anomalies}",
    eprint = "hep-ph/0001272",
    archivePrefix = "arXiv",
    reportNumber = "RUB-TPII-18-99",
    journal = "Acta Phys. Polon. B",
    volume = "32",
    pages = "1201--1224",
    year = "2001"
}

@article{Kahana:1984be,
    author = "Kahana, S. and Ripka, G.",
    title = "{Baryon Density of Quarks Coupled to a Chiral Field}",
    doi = "10.1016/0375-9474(84)90692-4",
    journal = "Nucl. Phys. A",
    volume = "429",
    pages = "462--476",
    year = "1984"
}

@article{tHooft:1976snw,
    author = "'t Hooft, Gerard",
    editor = "Shifman, Mikhail A.",
    title = "{Computation of the Quantum Effects Due to a Four-Dimensional Pseudoparticle}",
    reportNumber = "PRINT-76-0551 (HARVARD)",
    doi = "10.1103/PhysRevD.14.3432",
    journal = "Phys. Rev. D",
    volume = "14",
    pages = "3432--3450",
    year = "1976",
    note = "[Erratum: Phys.Rev.D 18, 2199 (1978)]"
}

@article{Diakonov:1983hh,
    author = "Diakonov, Dmitri and Petrov, V. Yu.",
    title = "{Instanton Based Vacuum from Feynman Variational Principle}",
    reportNumber = "LENINGRAD-83-900",
    doi = "10.1016/0550-3213(84)90432-2",
    journal = "Nucl. Phys. B",
    volume = "245",
    pages = "259--292",
    year = "1984"
}

@article{Diakonov:1985eg,
    author = "Diakonov, Dmitri and Petrov, V. Yu.",
    title = "{A Theory of Light Quarks in the Instanton Vacuum}",
    reportNumber = "LENINGRAD-85-1053",
    doi = "10.1016/0550-3213(86)90011-8",
    journal = "Nucl. Phys. B",
    volume = "272",
    pages = "457--489",
    year = "1986"
}

@article{Diakonov:1995qy,
    author = "Diakonov, Dmitri and Polyakov, Maxim V. and Weiss, C.",
    title = "{Hadronic matrix elements of gluon operators in the instanton vacuum}",
    eprint = "hep-ph/9510232",
    archivePrefix = "arXiv",
    reportNumber = "RUB-TPII-27-95, PNPI-TH-2076",
    doi = "10.1016/0550-3213(95)00675-3",
    journal = "Nucl. Phys. B",
    volume = "461",
    pages = "539--580",
    year = "1996"
}

@article{Schafer:1996wv,
    author = {Sch{\"a}fer, Thomas and Shuryak, Edward V.},
    title = "{Instantons in QCD}",
    eprint = "hep-ph/9610451",
    archivePrefix = "arXiv",
    reportNumber = "DOE-ER-40561-293, INT-96-00-150",
    doi = "10.1103/RevModPhys.70.323",
    journal = "Rev. Mod. Phys.",
    volume = "70",
    pages = "323--426",
    year = "1998"
}

@article{Shuryak:1981ff,
    author  = "Shuryak, Edward V.",
    title   = "{The Role of Instantons in Quantum Chromodynamics. 1. Physical Vacuum}",
    journal = "Nucl. Phys. B",
    volume  = "203",
    pages   = "93--115",
    year    = "1982"
}

@article{Diakonov:2002fq,
    author = "Diakonov, Dmitri",
    title = "{Instantons at work}",
    eprint = "hep-ph/0212026",
    archivePrefix = "arXiv",
    reportNumber = "NORDITA-2002-74-HE",
    doi = "10.1016/S0146-6410(03)90014-7",
    journal = "Prog. Part. Nucl. Phys.",
    volume = "51",
    pages = "173--222",
    year = "2003"
}

@article{Choi:2025xha,
    author = "Choi, Yongwoo and Kim, Hyun-{\relax Ch}ul",
    title = "{Nucleon and singly heavy baryons from the QCD instanton vacuum}",
    eprint = "2501.12114",
    archivePrefix = "arXiv",
    primaryClass = "hep-ph",
    reportNumber = "INHA-NTG-01/2025",
    doi = "10.1103/PhysRevD.111.074023",
    journal = "Phys. Rev. D",
    volume = "111",
    number = "7",
    pages = "074023",
    year = "2025"
}

@article{Lee:2026zgo,
    author = "Lee, Hui-Jae and Choi, Yongwoo and Kim, Hyun-{\relax Ch}ul",
    title = "{Electromagnetic form factors of the nucleon from the instanton vacuum}",
    eprint = "2605.25900",
    archivePrefix = "arXiv",
    primaryClass = "hep-ph",
    reportNumber = "INHA-NTG-03/2026",
    doi = "10.1103/mwlt-rbqh",
    journal = "Phys. Rev. D",
    volume = "114",
    number = "5",
    pages = "054006",
    year = "2026"
}

@article{Hou:2019efy,
    author = "Hou, Tie-Jiun and others",
    title = "{New CTEQ global analysis of quantum chromodynamics with high-precision data from the LHC}",
    eprint = "1912.10053",
    archivePrefix = "arXiv",
    primaryClass = "hep-ph",
    reportNumber = "MSUHEP-19-025, PITT-PACC-1911, SMU-HEP-19-03",
    doi = "10.1103/PhysRevD.103.014013",
    journal = "Phys. Rev. D",
    volume = "103",
    number = "1",
    pages = "014013",
    year = "2021"
}

@article{Bailey:2020ooq,
    author = "Bailey, S. and Cridge, T. and Harland-Lang, L. A. and Martin, A. D. and Thorne, R. S.",
    title = "{Parton distributions from LHC, HERA, Tevatron and fixed target data: MSHT20 PDFs}",
    eprint = "2012.04684",
    archivePrefix = "arXiv",
    primaryClass = "hep-ph",
    reportNumber = "IPPP/20/58",
    doi = "10.1140/epjc/s10052-021-09057-0",
    journal = "Eur. Phys. J. C",
    volume = "81",
    number = "4",
    pages = "341",
    year = "2021"
}

@article{NNPDF:2021njg,
    author = "Ball, Richard D. and others",
    collaboration = "NNPDF",
    title = "{The path to proton structure at 1{\%} accuracy}",
    eprint = "2109.02653",
    archivePrefix = "arXiv",
    primaryClass = "hep-ph",
    reportNumber = "Edinburgh 2021/12, Nikhef-2021-013, TIF-UNIMI-2021-11",
    doi = "10.1140/epjc/s10052-022-10328-7",
    journal = "Eur. Phys. J. C",
    volume = "82",
    number = "5",
    pages = "428",
    year = "2022"
}

@article{Cruz-Martinez:2025ahf,
    author = "Cruz-Martinez, Juan and Hasenack, Toon and Hekhorn, Felix and Magni, Giacomo and Nocera, Emanuele R. and Rabemananjara, Tanjona R. and Rojo, Juan and Sharma, Tanishq and van Seeventer, Gijs",
    title = "{NNPDFpol2.0: a global determination of polarised PDFs and their uncertainties at next-to-next-to-leading order}",
    eprint = "2503.11814",
    archivePrefix = "arXiv",
    primaryClass = "hep-ph",
    reportNumber = "CERN-TH-2025-054",
    doi = "10.1007/JHEP07(2025)168",
    journal = "JHEP",
    volume = "07",
    number = "2025",
    pages = "168",
    year = "2025"
}

@article{Cocuzza:2025qvf,
    author = "Cocuzza, C. and Hunt-Smith, N. T. and Melnitchouk, W. and Sato, N. and Thomas, A. W.",
    collaboration = "JAM Collaboration (Spin PDF Analysis Group)",
    title = "{Global QCD analysis of spin PDFs in the proton with high-x and lattice constraints}",
    eprint = "2506.13616",
    archivePrefix = "arXiv",
    primaryClass = "hep-ph",
    reportNumber = "JLAB-THY-25-4362, ADP-25-21/T1283",
    doi = "10.1103/6fn9-1wqb",
    journal = "Phys. Rev. D",
    volume = "112",
    number = "11",
    pages = "114017",
    year = "2025"
}

@article{Borsa:2024mss,
    author = "Borsa, Ignacio and Stratmann, Marco and Vogelsang, Werner and de Florian, Daniel and Sassot, Rodolfo",
    title = "{Next-to-Next-to-Leading Order Global Analysis of Polarized Parton Distribution Functions}",
    eprint = "2407.11635",
    archivePrefix = "arXiv",
    primaryClass = "hep-ph",
    doi = "10.1103/PhysRevLett.133.151901",
    journal = "Phys. Rev. Lett.",
    volume = "133",
    number = "15",
    pages = "151901",
    year = "2024"
}

@article{Son:2022aue,
    author = "Son, Hyeon-Dong and Kim, Hyun-{\relax Ch}ul",
    title = "{Twist-2 light-quark distribution functions in a singly heavy baryon in the large Nc limit}",
    eprint = "2208.10150",
    archivePrefix = "arXiv",
    primaryClass = "hep-ph",
    reportNumber = "INHA-NTG-10/2022",
    doi = "10.1093/ptep/ptad035",
    journal = "PTEP",
    volume = "2023",
    number = "3",
    pages = "033D02",
    year = "2023"
}

@article{Witten:1979kh,
    author = "Witten, Edward",
    title = "{Baryons in the 1/n Expansion}",
    reportNumber = "HUTP-79-A007",
    doi = "10.1016/0550-3213(79)90232-3",
    journal = "Nucl. Phys. B",
    volume = "160",
    pages = "57--115",
    year = "1979"
}

@article{Collins:1981uw,
    author = "Collins, John C. and Soper, Davison E.",
    title = "{Parton Distribution and Decay Functions}",
    reportNumber = "OITS-166",
    doi = "10.1016/0550-3213(82)90021-9",
    journal = "Nucl. Phys. B",
    volume = "194",
    pages = "445--492",
    year = "1982"
}

@article{Jaffe:1983hp,
    author = "Jaffe, R. L.",
    title = "{Parton Distribution Functions for Twist Four}",
    reportNumber = "MIT-CTP-1085",
    doi = "10.1016/0550-3213(83)90361-9",
    journal = "Nucl. Phys. B",
    volume = "229",
    pages = "205--230",
    year = "1983"
}

@article{Bjorken:1966jh,
    author = "Bjorken, J. D.",
    title = "{Applications of the Chiral U(6) x (6) Algebra of Current Densities}",
    reportNumber = "SLAC-PUB-0165",
    doi = "10.1103/PhysRev.148.1467",
    journal = "Phys. Rev.",
    volume = "148",
    pages = "1467--1478",
    year = "1966"
}

@article{Petrov:1998kf,
    author = "Petrov, V. Yu. and Pobylitsa, P. V. and Polyakov, Maxim V. and Bornig, I. and Goeke, K. and Weiss, C.",
    title = "{Off - forward quark distributions of the nucleon in the large N(c) limit}",
    eprint = "hep-ph/9710270",
    archivePrefix = "arXiv",
    reportNumber = "RUB-TPII-8-97",
    doi = "10.1103/PhysRevD.57.4325",
    journal = "Phys. Rev. D",
    volume = "57",
    pages = "4325--4333",
    year = "1998"
}

@article{Soffer:1994ww,
    author = "Soffer, Jacques",
    title = "{Positivity constraints for spin dependent parton distributions}",
    eprint = "hep-ph/9409254",
    archivePrefix = "arXiv",
    reportNumber = "CPT-94-P-3059",
    doi = "10.1103/PhysRevLett.74.1292",
    journal = "Phys. Rev. Lett.",
    volume = "74",
    pages = "1292--1294",
    year = "1995"
}

@article{Musakhanov:2001pc,
    author = "Musakhanov, M.",
    editor = "Cheon, I. T. and Choi, T. and Lee, S. H. and Hong, S. W.",
    title = "{Current mass dependence of the quark condensate and the constituent quark mass}",
    eprint = "hep-ph/0104163",
    archivePrefix = "arXiv",
    doi = "10.1063/1.1425522",
    journal = "AIP Conf. Proc.",
    volume = "594",
    number = "1",
    pages = "357",
    year = "2002"
}

@article{Musakhanov:2002vu,
    author = "Musakhanov, M.",
    editor = "Boffi, S. and Ciofi degli Atti, Claudio and Giannini, M.",
    title = "{Current mass dependence of the quark condensate in instanton vacuum}",
    doi = "10.1016/S0375-9474(01)01516-0",
    journal = "Nucl. Phys. A",
    volume = "699",
    pages = "340--343",
    year = "2002"
}

@article{Musakhanov:2002xa,
    author = "Musakhanov, M. M. and Kim, Hyun-{\relax Ch}ul",
    title = "{A Test of the instanton vacuum with low-energy theorems of the axial anomaly}",
    eprint = "hep-ph/0206233",
    archivePrefix = "arXiv",
    reportNumber = "PNU-NTG-02-2002",
    doi = "10.1016/j.physletb.2003.08.022",
    journal = "Phys. Lett. B",
    volume = "572",
    pages = "181--188",
    year = "2003"
}

@article{Kim:2004hd,
    author = "Kim, Hyun-{\relax Ch}ul and Musakhanov, M. and Siddikov, M.",
    title = "{Magnetic susceptibility of the QCD vacuum}",
    eprint = "hep-ph/0411181",
    archivePrefix = "arXiv",
    reportNumber = "PNU-NTG-06-2004",
    doi = "10.1016/j.physletb.2004.12.080",
    journal = "Phys. Lett. B",
    volume = "608",
    pages = "95--106",
    year = "2005"
}

@article{Pobylitsa:1996rs,
    author = "Pobylitsa, P. V. and Polyakov, Maxim V.",
    title = "{Transverse spin distribution function of nucleon in chiral theory}",
    eprint = "hep-ph/9608434",
    archivePrefix = "arXiv",
    reportNumber = "RUB-TPII-15-96",
    doi = "10.1016/S0370-2693(96)01288-9",
    journal = "Phys. Lett. B",
    volume = "389",
    pages = "350--357",
    year = "1996"
}

@article{Pobylitsa:2000tt,
    author = "Pobylitsa, P. V. and Polyakov, Maxim V.",
    title = "{New positivity bounds on parton distributions in multicolored QCD}",
    eprint = "hep-ph/0004094",
    archivePrefix = "arXiv",
    reportNumber = "RUB-TP2-07-00, RUB-TPII-07-00",
    doi = "10.1103/PhysRevD.62.097502",
    journal = "Phys. Rev. D",
    volume = "62",
    pages = "097502",
    year = "2000"
}

@article{Schweitzer:2001sr,
    author = "Schweitzer, P. and Urbano, D. and Polyakov, Maxim V. and Weiss, C. and Pobylitsa, P. V. and Goeke, K.",
    title = "{Transversity distributions in the nucleon in the large N(c) limit}",
    eprint = "hep-ph/0101300",
    archivePrefix = "arXiv",
    reportNumber = "RUB-TPII-15-00",
    doi = "10.1103/PhysRevD.64.034013",
    journal = "Phys. Rev. D",
    volume = "64",
    pages = "034013",
    year = "2001"
}

@article{Son:2022qro,
    author = "Son, Hyeon-Dong",
    title = "{Isovector helicity quark quasi-distributions inside a large-Nc nucleon}",
    eprint = "2203.17169",
    archivePrefix = "arXiv",
    primaryClass = "hep-ph",
    doi = "10.1016/j.physletb.2023.137741",
    journal = "Phys. Lett. B",
    volume = "838",
    pages = "137741",
    year = "2023"
}

@article{Son:2019ghf,
    author = "Son, Hyeon-Dong and Tandogan, Asli and Polyakov, Maxim V.",
    title = "{Nucleon quasi-parton distributions in the large $N_c$ limit}",
    eprint = "1911.01955",
    archivePrefix = "arXiv",
    primaryClass = "hep-ph",
    doi = "10.1016/j.physletb.2020.135665",
    journal = "Phys. Lett. B",
    volume = "808",
    pages = "135665",
    year = "2020"
}

@article{Musakhanov:1998wp,
    author = "Musakhanov, M.",
    title = "{Improved effective action for light quarks beyond chiral limit}",
    eprint = "hep-ph/9810295",
    archivePrefix = "arXiv",
    doi = "10.1007/s100529900017",
    journal = "Eur. Phys. J. C",
    volume = "9",
    pages = "235--243",
    year = "1999"
}

@article{Witten:1983tw,
    author = "Witten, Edward",
    title = "{Global Aspects of Current Algebra}",
    reportNumber = "PRINT-83-0262 (PRINCETON)",
    doi = "10.1016/0550-3213(83)90063-9",
    journal = "Nucl. Phys. B",
    volume = "223",
    pages = "422--432",
    year = "1983"
}

@article{Witten:1983tx,
    author = "Witten, Edward",
    title = "{Current Algebra, Baryons, and Quark Confinement}",
    reportNumber = "Print-83-0261 (PRINCETON)",
    doi = "10.1016/0550-3213(83)90064-0",
    journal = "Nucl. Phys. B",
    volume = "223",
    pages = "433--444",
    year = "1983"
}

@inproceedings{Diakonov:1997sj,
    author = "Diakonov, Dmitri",
    title = "{Chiral quark - soliton model}",
    booktitle = "{Advanced Summer School on Nonperturbative Quantum Field Physics}",
    eprint = "hep-ph/9802298",
    archivePrefix = "arXiv",
    reportNumber = "NORDITA-98-14",
    pages = "1--55",
    month = "6",
    year = "1997"
}

@article{Collins:1989gx,
    author = "Collins, John C. and Soper, Davison E. and Sterman, George F.",
    title = "{Factorization of Hard Processes in QCD}",
    eprint = "hep-ph/0409313",
    archivePrefix = "arXiv",
    reportNumber = "ITP-SB-89-31",
    doi = "10.1142/9789814503266_0001",
    journal = "Adv. Ser. Direct. High Energy Phys.",
    volume = "5",
    pages = "1--91",
    year = "1989"
}

@article{Gao:2017yyd,
    author = "Gao, Jun and Harland-Lang, Lucian and Rojo, Juan",
    title = "{The Structure of the Proton in the LHC Precision Era}",
    eprint = "1709.04922",
    archivePrefix = "arXiv",
    primaryClass = "hep-ph",
    doi = "10.1016/j.physrep.2018.03.002",
    journal = "Phys. Rept.",
    volume = "742",
    pages = "1--121",
    year = "2018"
}

@article{Ethier:2020way,
    author = "Ethier, Jacob J. and Nocera, Emanuele R.",
    title = "{Parton Distributions in Nucleons and Nuclei}",
    eprint = "2001.07722",
    archivePrefix = "arXiv",
    primaryClass = "hep-ph",
    reportNumber = "Nikhef/2020-003",
    doi = "10.1146/annurev-nucl-011720-042725",
    journal = "Ann. Rev. Nucl. Part. Sci.",
    volume = "70",
    pages = "43--76",
    year = "2020"
}

@article{Aidala:2012mv,
    author = "Aidala, Christine A. and Bass, Steven D. and Hasch, Delia and Mallot, Gerhard K.",
    title = "{The Spin Structure of the Nucleon}",
    eprint = "1209.2803",
    archivePrefix = "arXiv",
    primaryClass = "hep-ph",
    doi = "10.1103/RevModPhys.85.655",
    journal = "Rev. Mod. Phys.",
    volume = "85",
    pages = "655--691",
    year = "2013"
}

@article{Lin:2017snn,
    author = "Lin, Huey-Wen and others",
    title = "{Parton distributions and lattice QCD calculations: a community white paper}",
    eprint = "1711.07916",
    archivePrefix = "arXiv",
    primaryClass = "hep-ph",
    reportNumber = "DESY-17-185, IFJPAN-IV-2017-19, INT-PUB-17-042, JLAB-THY-17-2604, MSUHEP-17-017, OUTP-17-15P, SMU-HEP-17-08, NIKHEF-2017-047",
    doi = "10.1016/j.ppnp.2018.01.007",
    journal = "Prog. Part. Nucl. Phys.",
    volume = "100",
    pages = "107--160",
    year = "2018"
}

@article{Ji:2013dva,
    author = "Ji, Xiangdong",
    title = "{Parton Physics on a Euclidean Lattice}",
    eprint = "1305.1539",
    archivePrefix = "arXiv",
    primaryClass = "hep-ph",
    doi = "10.1103/PhysRevLett.110.262002",
    journal = "Phys. Rev. Lett.",
    volume = "110",
    pages = "262002",
    year = "2013"
}

@article{Ji:2014gla,
    author = "Ji, Xiangdong",
    title = "{Parton Physics from Large-Momentum Effective Field Theory}",
    eprint = "1404.6680",
    archivePrefix = "arXiv",
    primaryClass = "hep-ph",
    doi = "10.1007/s11433-014-5492-3",
    journal = "Sci. China Phys. Mech. Astron.",
    volume = "57",
    pages = "1407--1412",
    year = "2014"
}

@article{Ji:2020ect,
    author = "Ji, Xiangdong and Liu, Yu-Sheng and Liu, Yizhuang and Zhang, Jian-Hui and Zhao, Yong",
    title = "{Large-momentum effective theory}",
    eprint = "2004.03543",
    archivePrefix = "arXiv",
    primaryClass = "hep-ph",
    doi = "10.1103/RevModPhys.93.035005",
    journal = "Rev. Mod. Phys.",
    volume = "93",
    number = "3",
    pages = "035005",
    year = "2021"
}

@article{Radyushkin:2017cyf,
    author = "Radyushkin, A. V.",
    title = "{Quasi-parton distribution functions, momentum distributions, and pseudo-parton distribution functions}",
    eprint = "1705.01488",
    archivePrefix = "arXiv",
    primaryClass = "hep-ph",
    reportNumber = "JLAB-THY-17-2455",
    doi = "10.1103/PhysRevD.96.034025",
    journal = "Phys. Rev. D",
    volume = "96",
    number = "3",
    pages = "034025",
    year = "2017"
}

@article{Ma:2017pxb,
    author = "Ma, Yan-Qing and Qiu, Jian-Wei",
    title = "{Exploring Partonic Structure of Hadrons Using ab initio Lattice QCD Calculations}",
    eprint = "1709.03018",
    archivePrefix = "arXiv",
    primaryClass = "hep-ph",
    reportNumber = "JLAB-THY-17-2542",
    doi = "10.1103/PhysRevLett.120.022003",
    journal = "Phys. Rev. Lett.",
    volume = "120",
    number = "2",
    pages = "022003",
    year = "2018"
}

@article{Chai:2020nxw,
    author = "Chai, Yahui and others",
    title = "{Parton distribution functions of $\Delta^+$ on the lattice}",
    eprint = "2002.12044",
    archivePrefix = "arXiv",
    primaryClass = "hep-lat",
    doi = "10.1103/PhysRevD.102.014508",
    journal = "Phys. Rev. D",
    volume = "102",
    number = "1",
    pages = "014508",
    year = "2020"
}

@phdthesis{Ossmann:2005bbo,
    author = "Ossmann, Jens",
    title = "{Angular momentum structure of the nucleon in the chiral quark soliton model}",
    school = "Ruhr-Universit{\"a}t Bochum",
    year = "2005"
}

@article{Goldberger:1958tr,
    author = "Goldberger, M. L. and Treiman, S. B.",
    title = "{Decay of the pi meson}",
    doi = "10.1103/PhysRev.110.1178",
    journal = "Phys. Rev.",
    volume = "110",
    pages = "1178--1184",
    year = "1958"
}

@article{Adkins:1983ya,
    author = "Adkins, Gregory S. and Nappi, Chiara R. and Witten, Edward",
    title = "{Static Properties of Nucleons in the Skyrme Model}",
    reportNumber = "PRINT-83-0493 (IAS,PRINCETON)",
    doi = "10.1016/0550-3213(83)90559-X",
    journal = "Nucl. Phys. B",
    volume = "228",
    pages = "552",
    year = "1983"
}

@article{Diehl:2003ny,
    author = "Diehl, M.",
    title = "{Generalized parton distributions}",
    eprint = "hep-ph/0307382",
    archivePrefix = "arXiv",
    reportNumber = "DESY-THESIS-2003-018",
    doi = "10.1016/j.physrep.2003.08.002",
    journal = "Phys. Rept.",
    volume = "388",
    pages = "41--277",
    year = "2003"
}

@article{Goeke:2001tz,
    author = "Goeke, K. and Polyakov, Maxim V. and Vanderhaeghen, M.",
    title = "{Hard exclusive reactions and the structure of hadrons}",
    eprint = "hep-ph/0106012",
    archivePrefix = "arXiv",
    doi = "10.1016/S0146-6410(01)00158-2",
    journal = "Prog. Part. Nucl. Phys.",
    volume = "47",
    pages = "401--515",
    year = "2001"
}

@article{Penttinen:1999th,
    author = "Penttinen, M. and Polyakov, Maxim V. and Goeke, K.",
    title = "{Helicity skewed quark distributions of the nucleon and chiral symmetry}",
    eprint = "hep-ph/9909489",
    archivePrefix = "arXiv",
    reportNumber = "RUB-TPII-19-98",
    doi = "10.1103/PhysRevD.62.014024",
    journal = "Phys. Rev. D",
    volume = "62",
    pages = "014024",
    year = "2000"
}

@article{Schweitzer:2002nm,
    author = "Schweitzer, P. and Boffi, S. and Radici, M.",
    title = "{Polynomiality of unpolarized off forward distribution functions and the D term in the chiral quark soliton model}",
    eprint = "hep-ph/0207230",
    archivePrefix = "arXiv",
    doi = "10.1103/PhysRevD.66.114004",
    journal = "Phys. Rev. D",
    volume = "66",
    pages = "114004",
    year = "2002"
}

@article{Polyakov:1999gs,
    author = "Polyakov, Maxim V. and Weiss, C.",
    title = "{Skewed and double distributions in pion and nucleon}",
    eprint = "hep-ph/9902451",
    archivePrefix = "arXiv",
    reportNumber = "RUB-TPII-1-99",
    doi = "10.1103/PhysRevD.60.114017",
    journal = "Phys. Rev. D",
    volume = "60",
    pages = "114017",
    year = "1999"
}

@article{Ossmann:2004bp,
    author = "Ossmann, J. and Polyakov, M. V. and Schweitzer, P. and Urbano, D. and Goeke, K.",
    title = "{The Generalized parton distribution function (E**u + E**d)(x,xi,t) of the nucleon in the chiral quark soliton model}",
    eprint = "hep-ph/0411172",
    archivePrefix = "arXiv",
    reportNumber = "RUB-TPII-6-04",
    doi = "10.1103/PhysRevD.71.034011",
    journal = "Phys. Rev. D",
    volume = "71",
    pages = "034011",
    year = "2005"
}

@article{Wakamatsu:2005vk,
    author = "Wakamatsu, M. and Tsujimoto, H.",
    title = "{The Generalized parton distribution functions and the nucleon spin sum rules in the chiral quark soliton model}",
    eprint = "hep-ph/0502030",
    archivePrefix = "arXiv",
    reportNumber = "OU-HEP-518",
    doi = "10.1103/PhysRevD.71.074001",
    journal = "Phys. Rev. D",
    volume = "71",
    pages = "074001",
    year = "2005"
}

@article{Goeke:2007fp,
    author = "Goeke, K. and Grabis, J. and Ossmann, J. and Polyakov, M. V. and Schweitzer, P. and Silva, A. and Urbano, D.",
    title = "{Nucleon form-factors of the energy momentum tensor in the chiral quark-soliton model}",
    eprint = "hep-ph/0702030",
    archivePrefix = "arXiv",
    reportNumber = "RUB-TP2-05-2006",
    doi = "10.1103/PhysRevD.75.094021",
    journal = "Phys. Rev. D",
    volume = "75",
    pages = "094021",
    year = "2007"
}

@article{Schweitzer:2016jmd,
    author = "Schweitzer, P. and Weiss, C.",
    title = "{Spin-flavor structure of chiral-odd generalized parton distributions in the large- N$_c$ limit}",
    eprint = "1606.08388",
    archivePrefix = "arXiv",
    primaryClass = "hep-ph",
    reportNumber = "JLAB-THY-16-2278",
    doi = "10.1103/PhysRevC.94.045202",
    journal = "Phys. Rev. C",
    volume = "94",
    number = "4",
    pages = "045202",
    year = "2016"
}

@article{Kim:2024ibz,
    author = "Kim, June-Young and Weiss, Christian",
    title = "{Chiral-odd generalized parton distributions in the large-Nc limit of QCD: Spin-flavor structure, polynomiality, and sum rules}",
    eprint = "2411.17634",
    archivePrefix = "arXiv",
    primaryClass = "hep-ph",
    reportNumber = "JLAB-THY-24-4239",
    doi = "10.1103/PhysRevD.111.074007",
    journal = "Phys. Rev. D",
    volume = "111",
    number = "7",
    pages = "074007",
    year = "2025"
}

@article{Kim:2025mol,
    author = "Kim, June-Young",
    title = "{Chiral-odd generalized parton distributions in the large-Nc limit of QCD: Next-to-leading-order contributions}",
    eprint = "2506.21013",
    archivePrefix = "arXiv",
    primaryClass = "hep-ph",
    reportNumber = "JLAB-THY-25-4386",
    doi = "10.1103/qpzb-1skm",
    journal = "Phys. Rev. D",
    volume = "112",
    number = "7",
    pages = "074032",
    year = "2025"
}

@article{Kim:2024hhd,
    author = "Kim, June-Young and Semenov-Tian-Shansky, Kirill M. and Won, Ho-Yeon and Son, Sangyeong and Weiss, Christian",
    title = "{Complete definition of N{\textrightarrow}{\ensuremath{\Delta}} transition generalized parton distributions}",
    eprint = "2501.00185",
    archivePrefix = "arXiv",
    primaryClass = "hep-ph",
    reportNumber = "JLAB-THY-24-4253",
    doi = "10.1103/m4vj-bkqy",
    journal = "Phys. Rev. D",
    volume = "111",
    number = "11",
    pages = "114010",
    year = "2025"
}

@article{Frankfurt:1999xe,
    author = "Frankfurt, L. L. and Polyakov, Maxim V. and Strikman, M. and Vanderhaeghen, M.",
    title = "{Hard exclusive electroproduction of decuplet baryons in the large N(c) limit}",
    eprint = "hep-ph/9911381",
    archivePrefix = "arXiv",
    doi = "10.1103/PhysRevLett.84.2589",
    journal = "Phys. Rev. Lett.",
    volume = "84",
    pages = "2589--2592",
    year = "2000"
}

@article{Schweitzer:2003uy,
    author = "Schweitzer, P.",
    title = "{The Chirally odd twist three distribution function e**alpha(x) in the chiral quark soliton model}",
    eprint = "hep-ph/0303011",
    archivePrefix = "arXiv",
    doi = "10.1103/PhysRevD.67.114010",
    journal = "Phys. Rev. D",
    volume = "67",
    pages = "114010",
    year = "2003"
}

@article{Narayanan:2006rf,
    author = "Narayanan, R. and Neuberger, H.",
    title = "{Infinite N phase transitions in continuum Wilson loop operators}",
    eprint = "hep-th/0601210",
    archivePrefix = "arXiv",
    doi = "10.1088/1126-6708/2006/03/064",
    journal = "JHEP",
    volume = "03",
    number = "2006",
    pages = "064",
    year = "2006"
}

@article{Luscher:2010iy,
    author = {L{\"u}scher, Martin},
    title = "{Properties and uses of the Wilson flow in lattice QCD}",
    eprint = "1006.4518",
    archivePrefix = "arXiv",
    primaryClass = "hep-lat",
    reportNumber = "CERN-PH-TH-2010-143",
    doi = "10.1007/JHEP08(2010)071",
    journal = "JHEP",
    volume = "08",
    number = "2010",
    pages = "071",
    year = "2010",
    note = "[Erratum: JHEP 03, 092 (2014)]"
}

@article{Luscher:2013cpa,
    author = "L{\"u}scher, Martin",
    title = "{Chiral symmetry and the Yang--Mills gradient flow}",
    eprint = "1302.5246",
    archivePrefix = "arXiv",
    primaryClass = "hep-lat",
    reportNumber = "CERN-PH-TH-2013-023",
    doi = "10.1007/JHEP04(2013)123",
    journal = "JHEP",
    volume = "04",
    number = "2013",
    pages = "123",
    year = "2013"
}

@article{Shindler:2023xpd,
    author = "Shindler, Andrea",
    title = "{Moments of parton distribution functions of any order from lattice QCD}",
    eprint = "2311.18704",
    archivePrefix = "arXiv",
    primaryClass = "hep-lat",
    reportNumber = "TTK-23-31",
    doi = "10.1103/PhysRevD.110.L051503",
    journal = "Phys. Rev. D",
    volume = "110",
    number = "5",
    pages = "L051503",
    year = "2024"
}

@article{Harlander:2025qsa,
    author = "Harlander, Robert V. and Kohnen, Jonas T. and Shindler, Andrea",
    title = "{Short-flow-time expansion of non-singlet twist-two operators at next-to-next-to-leading order QCD}",
    eprint = "2511.17145",
    archivePrefix = "arXiv",
    primaryClass = "hep-ph",
    reportNumber = "TTK-25-41, P3H-25-094",
    doi = "10.1140/epjc/s10052-026-15659-3",
    journal = "Eur. Phys. J. C",
    volume = "86",
    number = "4",
    pages = "439",
    year = "2026"
}

@article{Francis:2025rya,
    author = "Francis, Anthony and others",
    title = "{Gradient Flow for Parton Distribution Functions: First Application to the Pion}",
    eprint = "2509.02472",
    archivePrefix = "arXiv",
    primaryClass = "hep-lat",
    doi = "10.1103/z3wr-zk8n",
    journal = "Phys. Rev. Lett.",
    volume = "136",
    number = "17",
    pages = "171903",
    year = "2026"
}

@article{Francis:2025pgf,
    author = "Francis, Anthony and Fritzsch, Patrick and Karur, Rohith and Kim, Jangho and Pederiva, Giovanni and Pefkou, Dimitra A. and Rago, Antonio and Shindler, Andrea and Walker-Loud, Andr{\'e} and Zafeiropoulos, Savvas",
    title = "{Moments of parton distribution functions of the pion from lattice QCD using gradient flow}",
    eprint = "2510.26738",
    archivePrefix = "arXiv",
    primaryClass = "hep-lat",
    doi = "10.1103/vw4v-nyvw",
    journal = "Phys. Rev. D",
    volume = "113",
    number = "7",
    pages = "074520",
    year = "2026"
}

@article{Edwards:2026ixr,
    author = "Edwards, Robert and Karpie, Joe and Maio, Lorenzo and Monahan, Christopher J. and Orginos, Kostas and Richards, David and Sturzu, Alexandru M. and Zafeiropoulos, Savvas",
    collaboration = "HadStruc",
    title = "{Accessing the gluon momentum fraction of nucleons through the gradient flow}",
    eprint = "2602.14260",
    archivePrefix = "arXiv",
    primaryClass = "hep-lat",
    doi = "10.1103/3cc3-mnbs",
    journal = "Phys. Rev. D",
    volume = "114",
    number = "1",
    pages = "014516",
    year = "2026"
}

@article{Lin:2025hka,
    author = "Lin, Huey-Wen",
    title = "{Mapping parton distributions of hadrons with lattice QCD}",
    eprint = "2506.05025",
    archivePrefix = "arXiv",
    primaryClass = "hep-lat",
    reportNumber = "MSUHEP-24-012",
    doi = "10.1016/j.ppnp.2025.104177",
    journal = "Prog. Part. Nucl. Phys.",
    volume = "144",
    pages = "104177",
    year = "2025"
}

@article{Zhao:2025oto,
    author = "Zhao, Yong",
    title = "{Improving the Precision of First-Principles Calculation of Parton Physics from Lattice Quantum Chromodynamics}",
    eprint = "2509.00247",
    archivePrefix = "arXiv",
    primaryClass = "hep-lat",
    doi = "10.34133/research.1181",
    journal = "Research",
    volume = "9",
    pages = "1181",
    year = "2026"
}

@misc{Constantinou:2026wii,
    author = "Constantinou, Martha and Cichy, Krzysztof",
    title = "{Parton distribution functions from lattice QCD}",
    eprint = "2608.00251",
    archivePrefix = "arXiv",
    primaryClass = "hep-lat",
    month = "7",
    year = "2026"
}

@article{Gao:2022uhg,
    author = "Gao, Xiang and Hanlon, Andrew D. and Holligan, Jack and Karthik, Nikhil and Mukherjee, Swagato and Petreczky, Peter and Syritsyn, Sergey and Zhao, Yong",
    title = "{Unpolarized proton PDF at NNLO from lattice QCD with physical quark masses}",
    eprint = "2212.12569",
    archivePrefix = "arXiv",
    primaryClass = "hep-lat",
    doi = "10.1103/PhysRevD.107.074509",
    journal = "Phys. Rev. D",
    volume = "107",
    number = "7",
    pages = "074509",
    year = "2023"
}

@article{Gao:2023ktu,
    author = "Gao, Xiang and Hanlon, Andrew D. and Mukherjee, Swagato and Petreczky, Peter and Shi, Qi and Syritsyn, Sergey and Zhao, Yong",
    title = "{Transversity PDFs of the proton from lattice QCD with physical quark masses}",
    eprint = "2310.19047",
    archivePrefix = "arXiv",
    primaryClass = "hep-lat",
    doi = "10.1103/PhysRevD.109.054506",
    journal = "Phys. Rev. D",
    volume = "109",
    number = "5",
    pages = "054506",
    year = "2024"
}

@article{Gao:2026wlz,
    author = "Gao, Xiang and Hanlon, Andrew D. and Mukherjee, Swagato and Petreczky, Peter and Shu, Hai-Tao and Yao, Fei and Zhang, Rui and Zhao, Yong",
    title = "{Proton isovector helicity PDF at NNLO and the twist-3 moment $\tilde{d}_2$ from lattice QCD at physical quark masses}",
    eprint = "2604.00143",
    archivePrefix = "arXiv",
    primaryClass = "hep-lat",
    reportNumber = "MIT-CTP/6027",
    doi = "10.1103/kb88-xmzh",
    journal = "Phys. Rev. D",
    volume = "114",
    number = "1",
    pages = "014505",
    year = "2026"
}

@misc{Gao:2026jkl,
    author = "Gao, Xiang and Hanlon, Andrew and He, Jinchen and Jiang, Xiangyu and Mukherjee, Swagato and Petreczky, Peter and Shi, Qi and Zhao, Yong",
    title = "{Unpolarized proton PDF with physical quark masses and large momenta}",
    eprint = "2611.12730",
    archivePrefix = "arXiv",
    primaryClass = "hep-lat",
    reportNumber = "FERMILAB-PUB-26-0796-T",
    month = "11",
    year = "2026"
}

@article{LatticeParton:2022xsd,
    author = "Yao, Fei and others",
    collaboration = "Lattice Parton",
    title = "{Nucleon Transversity Distribution in the Continuum and Physical Mass Limit from Lattice QCD}",
    eprint = "2208.08008",
    archivePrefix = "arXiv",
    primaryClass = "hep-lat",
    doi = "10.1103/PhysRevLett.131.261901",
    journal = "Phys. Rev. Lett.",
    volume = "131",
    number = "26",
    pages = "261901",
    year = "2023"
}

@article{Alexandrou:2021oih,
    author = "Alexandrou, Constantia and Constantinou, Martha and Hadjiyiannakou, Kyriakos and Jansen, Karl and Manigrasso, Floriano",
    title = "{Flavor decomposition of the nucleon unpolarized, helicity, and transversity parton distribution functions from lattice QCD simulations}",
    eprint = "2106.16065",
    archivePrefix = "arXiv",
    primaryClass = "hep-lat",
    doi = "10.1103/PhysRevD.104.054503",
    journal = "Phys. Rev. D",
    volume = "104",
    number = "5",
    pages = "054503",
    year = "2021"
}

@article{Lin:2020rxa,
    author = "Lin, Huey-Wen",
    title = "{Nucleon Tomography and Generalized Parton Distribution at Physical Pion Mass from Lattice QCD}",
    eprint = "2008.12474",
    archivePrefix = "arXiv",
    primaryClass = "hep-ph",
    reportNumber = "MSUHEP-20-014, MSUHEP-20-014",
    doi = "10.1103/PhysRevLett.127.182001",
    journal = "Phys. Rev. Lett.",
    volume = "127",
    number = "18",
    pages = "182001",
    year = "2021"
}

@article{Bhattacharya:2022aob,
    author = "Bhattacharya, Shohini and Cichy, Krzysztof and Constantinou, Martha and Dodson, Jack and Gao, Xiang and Metz, Andreas and Mukherjee, Swagato and Scapellato, Aurora and Steffens, Fernanda and Zhao, Yong",
    title = "{Generalized parton distributions from lattice QCD with asymmetric momentum transfer: Unpolarized quarks}",
    eprint = "2209.05373",
    archivePrefix = "arXiv",
    primaryClass = "hep-lat",
    doi = "10.1103/PhysRevD.106.114512",
    journal = "Phys. Rev. D",
    volume = "106",
    number = "11",
    pages = "114512",
    year = "2022"
}

@article{Holligan:2023jqh,
    author = "Holligan, Jack and Lin, Huey-Wen",
    title = "{Systematic improvement of $x$-dependent unpolarized nucleon generalized parton distributions in lattice-QCD calculation}",
    eprint = "2312.10829",
    archivePrefix = "arXiv",
    primaryClass = "hep-lat",
    reportNumber = "MSUHEP-23-033",
    doi = "10.1103/PhysRevD.110.034503",
    journal = "Phys. Rev. D",
    volume = "110",
    number = "3",
    pages = "034503",
    year = "2024"
}

@article{Chu:2025kew,
    author = "Chu, Min-Huan and Cola{\c{c}}o, Manuel and Bhattacharya, Shohini and Cichy, Krzysztof and Constantinou, Martha and Metz, Andreas and Steffens, Fernanda",
    title = "{Generalized parton distributions from lattice QCD with asymmetric momentum transfer: Unpolarized quarks at nonzero skewness}",
    eprint = "2508.17998",
    archivePrefix = "arXiv",
    primaryClass = "hep-lat",
    doi = "10.1103/ts5s-hvb1",
    journal = "Phys. Rev. D",
    volume = "112",
    number = "9",
    pages = "094510",
    year = "2025"
}

@article{Minamiguchi:2026qcb,
    author = "Minamiguchi, Josuke",
    title = "{Generalized parton distributions of the nucleon in the chiral quark soliton model: Sum over all quark states at nonzero skewness and momentum transfer}",
    eprint = "2609.37354",
    archivePrefix = "arXiv",
    primaryClass = "hep-ph",
    doi = "10.1103/8wrp-hkth",
    journal = "Phys. Rev. D",
    volume = "114",
    number = "9",
    pages = "094042",
    year = "2026"
}

@misc{Minamiguchi:2026bbs,
    author = "Minamiguchi, Josuke and Uji, Tomoya",
    title = "{Generalized parton distributions of the nucleon in the chiral quark soliton model II: Chiral anomaly mediation in the polarized GPDs}",
    eprint = "2611.07869",
    archivePrefix = "arXiv",
    primaryClass = "hep-ph",
    month = "11",
    year = "2026"
}

@article{Won:2022cyy,
    author = "Won, Ho-Yeon and Kim, June-Young and Kim, Hyun-{\relax Ch}ul",
    title = "{Gravitational form factors of the baryon octet with flavor SU(3) symmetry breaking}",
    eprint = "2210.03320",
    archivePrefix = "arXiv",
    primaryClass = "hep-ph",
    reportNumber = "INHA-NTG-11/2022",
    doi = "10.1103/PhysRevD.106.114009",
    journal = "Phys. Rev. D",
    volume = "106",
    number = "11",
    pages = "114009",
    year = "2022"
}

@article{Won:2023cyd,
    author = "Won, Ho-Yeon and Kim, Hyun-{\relax Ch}ul and Kim, June-Young",
    title = "{Flavor structure of the energy-momentum tensor form factors of the proton}",
    eprint = "2302.02974",
    archivePrefix = "arXiv",
    primaryClass = "hep-ph",
    reportNumber = "INHA-NTG-02/2023, JLAB-THY-23-3754",
    doi = "10.1016/j.physletb.2024.138489",
    journal = "Phys. Lett. B",
    volume = "850",
    pages = "138489",
    year = "2024"
}

@article{Won:2023ial,
    author = "Won, Ho-Yeon and Kim, Hyun-{\relax Ch}ul and Kim, June-Young",
    title = "{Role of strange quarks in the D-term and cosmological constant term of the proton}",
    eprint = "2307.00740",
    archivePrefix = "arXiv",
    primaryClass = "hep-ph",
    reportNumber = "INHA-NTG-04/2023, JLAB-THY-23-3882",
    doi = "10.1103/PhysRevD.108.094018",
    journal = "Phys. Rev. D",
    volume = "108",
    number = "9",
    pages = "094018",
    year = "2023"
}

@article{Won:2023zmf,
    author = "Won, Ho-Yeon and Kim, Hyun-{\relax Ch}ul and Kim, June-Young",
    title = "{Mechanical structure of the nucleon and the baryon octet: twist-2 case}",
    eprint = "2310.04670",
    archivePrefix = "arXiv",
    primaryClass = "hep-ph",
    reportNumber = "JLAB-THY-23-3938",
    doi = "10.1007/JHEP05(2024)173",
    journal = "JHEP",
    volume = "05",
    pages = "173",
    year = "2024"
}

@article{Kuraev:1977fs,
    author = "Kuraev, E. A. and Lipatov, L. N. and Fadin, Victor S.",
    title = "{The Pomeranchuk Singularity in Nonabelian Gauge Theories}",
    journal = "Sov. Phys. JETP",
    volume = "45",
    pages = "199--204",
    year = "1977"
}

@article{Balitsky:1978ic,
    author = "Balitsky, I. I. and Lipatov, L. N.",
    title = "{The Pomeranchuk Singularity in Quantum Chromodynamics}",
    journal = "Sov. J. Nucl. Phys.",
    volume = "28",
    pages = "822--829",
    year = "1978"
}

@article{Gribov:1983ivg,
    author = "Gribov, L. V. and Levin, E. M. and Ryskin, M. G.",
    title = "{Semihard Processes in QCD}",
    journal = "Phys. Rept.",
    volume = "100",
    pages = "1--150",
    year = "1983"
}

@article{H1:1993jmo,
    author = "Abt, I. and others",
    collaboration = "H1",
    title = "{Measurement of the proton structure function $F_2(x,Q^2)$ in the low-$x$ region at HERA}",
    journal = "Nucl. Phys. B",
    volume = "407",
    pages = "515--535",
    year = "1993"
}

@article{ZEUS:1993ppj,
    author = "Derrick, M. and others",
    collaboration = "ZEUS",
    title = "{Measurement of the proton structure function $F_2$ in $ep$ scattering at HERA}",
    doi = "10.1016/0370-2693(93)90347-K",
    journal = "Phys. Lett. B",
    volume = "316",
    pages = "412--426",
    year = "1993"
}

@article{ParticleDataGroup:2026aaa,
    author = "Takahashi, F. and others",
    collaboration = "Particle Data Group",
    title = "{Review of Particle Physics}",
    journal = "Int. J. Mod. Phys. A",
    volume = "41",
    pages = "2630011",
    year = "2026",
    doi = "10.1142/S0217751X26300115"
}

\end{document}